\documentclass[]{aa}

\usepackage{amsmath}
\usepackage{mathtools}
\usepackage{longtable}
\usepackage{xcolor,cancel}
\usepackage{graphicx}
\usepackage{txfonts}
\usepackage{lipsum}
\usepackage{subcaption}         
\usepackage{lscape}             
\usepackage{placeins}           
                                
\usepackage{xspace}
\usepackage{tablefootnote}
\newcommand{\rp}{\texttt{nss\_resolved\_pair}\xspace}
\newcommand{\rps}{\texttt{nss\_resolved\_pair\_supp}\xspace}
\newcommand{\tbo}{\texttt{nss\_two\_body\_orbit}\xspace}

\newcommand{\gaia}{\textit{Gaia}\xspace}
\newcommand\gdr[1]{\textit{Gaia}~DR#1\xspace}

\newcommand{\jk}{\texttt{JK}}
\newcommand{\op}{\texttt{OP}}
\newcommand{\ac}{\texttt{AC}}
\newcommand{\linear}{\texttt{LN}}
\newcommand{\opac}{\texttt{OA}}
\newcommand{\fx}{\texttt{FX}}
\newcommand{\da}{\texttt{DA}}
\newcommand{\djk}{\texttt{DJ}}
\newcommand{\deltabic}{\ensuremath{\Delta\,\mathrm{BIC}}}

\makeatletter
\newcount\strlen
\def\getstrlen#1{%
	\strlen=0
	\expandafter\count@chars#1\relax
}
\def\count@chars#1{%
	\ifx#1\relax
	\else
	\advance\strlen by 1
	\expandafter\count@chars
	\fi
}

\newcount\charcount
\newcount\groupmod
\newcommand{\num}[1]{%
	\begingroup
	\getstrlen{#1}%
	\groupmod=\strlen
	\divide\groupmod by 3
	\multiply\groupmod by 3
	\advance\groupmod by -\strlen
	\groupmod=-\groupmod
	\ifnum\groupmod=0
	\groupmod=3
	\fi
	\charcount=0
	\def\tempnum{}%
	\def\finalnum{}%
	\expandafter\group@print#1\relax
	\mbox{\finalnum}%
	\endgroup
}

\def\group@print#1{%
	\ifx#1\relax
	\else
	\advance\charcount by 1
	\edef\tempnum{\tempnum#1}%
	\ifnum\charcount=\groupmod
	\edef\finalnum{\finalnum\tempnum\space}%
	\def\tempnum{}%
	\groupmod=3
	\charcount=0
	\fi
	\expandafter\group@print
	\fi
}

\newcommand{\pushright}[1]{\ifmeasuring@#1\else\omit\hfill$\displaystyle{#1}$\fi\ignorespaces}
\newcommand{\pushleft}[1]{\ifmeasuring@#1\else\omit$\displaystyle{#1}$\hfill\fi\ignorespaces}

\makeatother

\begin{document}

   \title{Gaia DR4: Astrometric processing of resolved pairs}


%
%
%

   \author{K. Dsilva\inst{1,2}\corrauth{karan.dsilva@ulb.be}        
        \and A. Jorissen\inst{1,2}\email{alain.jorissen@ulb.be}
        \and 
        G. Sadowski\inst{1,2}
        \and C. Siopis\inst{1,2}\email{christos.siopis@ulb.be}
        \and J. Sahlmann\inst{3}
        \and J. Portell i Mora\inst{4,5,6}
        \and F. Arenou\inst{7,8}
        \and C. Babusiaux\inst{9}
        \and P. Gavras\inst{10}
        \and U. Bastian\inst{11}
        \and N. Leclerc\inst{7,8}
        \and B. Holl\inst{12,13}
        \and P. Panuzzo\inst{7,8}
        }
   \institute{Institut d’Astronomie et d’Astrophysique, Université libre de Bruxelles, CP 226, Boulevard du Triomphe, 1050 Brussels, Belgium
\and
Brussels Laboratory of the Universe (BLU), 
Université libre de Bruxelles, CP 226, Boulevard du Triomphe, 1050 Brussels, Belgium
\and
European Space Agency (ESA), European Space Astronomy Centre (ESAC), Camino Bajo del Castillo s/n, 28692 Villanueva de la
Ca\~{n}ada, Madrid, Spain
\and
DAPCOM Data Services, Vilabella, 5-7, 08500 Vic, Barcelona, Spain
\and
Institut de Ciències del Cosmos (ICCUB), Universitat de Barcelona (UB), Martí i Franquès 1, 08028 Barcelona, Spain
\and 
Institut d’Estudis Espacials de Catalunya (IEEC), c. Esteve Terradas 1, 08860 Castelldefels (Barcelona), Spain
\and
UNIDIA, Observatoire de Paris, Université PSL, CNRS, 5 Place Jules Janssen, 92190 Meudon, France
\and
LIRA, Observatoire de Paris, Université PSL, Sorbonne Université, Université Paris Cité, CY Cergy Paris Université, CNRS, 5
Place Jules Janssen, 92190 Meudon, France
\and
Univ. Grenoble Alpes, CNRS, IPAG, 38000 Grenoble, France
\and
Starion for European Space Agency (ESA), European Space Astronomy Centre (ESAC), Camino bajo del Castillo, s/n, 28692
Villanueva de la Cañada, 28692 Madrid, Spain
\and
Astronomisches Rechen-Institut, Zentrum für Astronomie der Universität Heidelberg, M\"onchhofstra\ss e 12–14, 69120 Heidelberg,
Germany
\and
Department of Astronomy, University of Geneva, Chemin Pegasi 51, 1290 Versoix, Switzerland
\and
Department of Astronomy, University of Geneva, Ch. d’Ecogia 16, 1290 Versoix, Switzerland
}

   \date{Received: --- / Accepted: ---}

  \abstract
{The fourth Gaia data release (\gdr{4}) includes, for the first time, the joint astrometric processing of resolved stellar pairs with angular separations of up to 4~arcsec as a dedicated data product.}
   {Close pairs violate the single-star assumption underlying the standard \gaia astrometric solutions. Our goal is to exploit this violation rather than discard it: by fitting both components of a pair simultaneously, the correlation between their solutions is treated exactly, and the physical association of the pair becomes a testable outcome of the fit rather than an assumption.}
   {Starting from an input list of 170.7 million candidate pairs, we tested six kinematic models of increasing complexity on each system, from fixed relative motion to differential acceleration and jerk, selecting the simplest statistically preferred model via the Bayesian Information Criterion supplemented by astrophysical plausibility checks. The joint fit brings consequences that single-star processing cannot have --- pair parallax uncertainties that are not on the Astrometric Global Iterative Solution (AGIS) error scale, strong correlations between reference-epoch positions and accelerations, and solutions whose curved motion is caused not by the resolved companion but by a hidden third body --- which we quantify and turn into user guidance and higher-multiplicity candidate lists.}
   {The resulting \rp{} and \rps{} tables publish 22.8 million physical pairs and the table \texttt{optical\_pairs} 9.9 million pairs, alongside validated quality diagnostics. A cross-match with the other non-single-star tables and with speckle imaging confirms a substantial population of candidate hierarchical triples (4.1\% of the published pairs). Known limitations of this first release, notably the independent processing of pairs sharing a common component, are documented.}
   {Joint two-star astrometry at the million-to-billion scale is new: \gdr{4} delivers, for the first time, astrometry in which binarity is part of the model rather than a nuisance. The acceleration-bearing subset enables dynamical masses, orbit reconstruction, tests of the mass--luminosity relation, and wide binaries as probes of the Galactic gravitational potential --- applications that the planned refinements for \gaia DR5 will extend to fully consistent hierarchical systems.}

\keywords{binaries: close -- binaries: visual -- Astrometry -- Catalogs -- Parallaxes -- Proper motions}
        
   \maketitle
\nolinenumbers


\setlength{\baselineskip}{12pt}


\section{Introduction}
The \gaia mission \citep{2016A&A...595A...1G} has been surveying the sky since mid-2014, providing astrometry, photometry and spectroscopy of unprecedented accuracy for nearly two billion sources. The \gdr{4} \citep[DR4,][]{DR4-DPACP-297} provides astrometric, photometric and spectroscopic solutions with a baseline of 66 months, double that of \gdr{3}. \gdr{3} provided the first systematic census of non-single stars \citep[NSS;][]{Arenou2023}, comprising $618\,709$ solutions with astrometric orbital elements or trend parameters \citep{Halbwachs2023}, as well as $186\,905$ spectroscopic binaries \citep{Gosset2025} and $87\,073$ modeled eclipsing systems \citep[Sect.~7.6 of][]{Pourbaix2022}. Multiplicity is not a marginal phenomenon in such a catalogue, since roughly half of solar-type stars are accompanied by at least one companion \citep{Raghavan2010, Duchene2013}. The multiplicity fraction rises towards more massive primaries \citep{Sana2012,Oudmaijer2014,Moe2017}, with triple systems being the norm for the most massive stars. The presence of one or more companions is one of the dominant causes of departures from the single-star model on which the astrometric processing is built, although other periodic perturbations arise from the scanning law \citep{Holl2023}. 

For \gdr{3}, the astrometric modelling of multiple systems in the NSS pipeline was limited to a single star: the presence of an unresolved companion was probed by fitting the motion of the photocentre with a Keplerian orbit or, depending on the timespan of the observations, with an acceleration or trend model \citep{Pourbaix2022,Halbwachs2023,Holl2023}. The two components of a resolved pair have therefore been treated as independent single stars, even though they could share the same observations, the same instrumental calibration and, if they form a physical system, the same parallax and proper motion. This has two consequences. First, the two solutions are correlated in a way that is not described by the published covariance matrices. Second, and more fundamentally, nothing in the processing establishes whether the two sources are physically bound or merely projected onto the same line of sight; the distinction has to be made a posteriori by the user, from the parallaxes and proper motions of the two components \citep{El-Badry2021,El-Badry-catalog2023,El-Badry2024}.

This paper describes the processing of resolved pairs developed for DR4, in which, for the first time, the astrometric parameters of both components of a pair are determined in a single simultaneous fit. The results of this processing can be found in the \rp{} and \rps{} tables. For brevity, the text often refers to the former only, but the same processing choices and output structure apply to both tables. The two components keep their independent sets of observations, even if some of them originate from the multiple peaks in the same transit, and the model with a common parallax is solved for the pair as a whole, so that the correlation between the two solutions is treated exactly and the association of the pair becomes a testable outcome of the fit rather than an assumption made beforehand. We stress that the chromaticity of the astrometric parameters is not modelled in the present processing: the published parameters are chromaticity-averaged quantities, and the correction of the chromaticity (as applied to the single-star solutions) is left for the next processing cycle. The mathematical formulations of the astrometric models are described in Section\,\ref{sec:astrometric_models}, and the formulation of the input list is explained in Section\,\ref{sec:input_list}. The statistical properties of the output are highlighted in Section\,\ref{sec:statistical_prop}. Processing such a large dataset in a homogeneous manner results in certain mathematical and astrophysical artifacts, which are discussed in Section\,\ref{sec:artifacts}. The effect of higher multiplicity on the results is described in Section\,\ref{sec:higher_mult}, with the conclusions in Section\,\ref{sec:conclusions}.

\section{Astrometric models}
\label{sec:astrometric_models}

The purpose of the resolved-pair processing is to determine, in a single simultaneous fit, the astrometric parameters of the two components of a pair. All models considered here (and listed in Sect.~\ref{ssec:astrometric_models_types}) are nested versions of one fundamental 17-parameter model, so that they can be compared with each other through model-selection criteria (Sect.~\ref{sec:solving_method}). The complete mathematical description, along with the definition of the parameters published in the \rp{} table, is given in Sect.~11.4.2 of the \gdr{4} documentation \citep{2026gdr4.reptE..11A}; in this Section, we only summarise the ingredients that are needed to understand the processing choices and the interpretation of the results, insisting on the properties of the published positions.

In the along-scan (AL) direction, the observable is the residual $w_i$ obtained by projecting the celestial local-plane coordinates $(a_i, d_i)$ of component $i$ ($i=1,2$) on the scan direction $\theta_i$:
\begin{equation}
\label{equ:resolved_AL_projection}
w_i = a_i \sin\theta_i + d_i \cos\theta_i .
\end{equation}
The celestial coordinates themselves are expanded as (with all quantities below being of the kind $\alpha_*$, i.e., $\alpha \, \cos \delta$)
\begin{equation}
\label{equ:resolved_fundamental}
a_i = \varpi f_{a,i} + a_{0,i} + \mu_{\alpha*,i}\,\Delta t
+ \frac{1}{2}\,\dot{\mu}_{\alpha*,i}\left(\Delta t^2 - T_A^2\right)
+ \frac{1}{6}\,\ddot{\mu}_{\alpha*,i}\left(\Delta t^2 - T_B^2\right)\,\Delta t ,
\end{equation}
with an analogous expression for $d_i$, where $\varpi$ is the parallax common to the two components, $f_{a,i}$ and $f_{d,i}$ are the parallactic factors of each component, $(a_{0,i}, d_{0,i})$ are the positional offsets with respect to the reference positions ($\alpha_{*,i}^{\mathrm{ref}}, \delta_{i}^{\mathrm{ref}}$) inherited from the Astrometric Global Iterative Solution (AGIS; \citealt{DR4-DPACP-208}), $\Delta t$ is the observing time counted from the reference epoch $t_0 = 2017.5$, $T_A$ and $T_B$ are parameters defined in Sect.~6.2 of \cite{DR4-DPACP-208} introduced to decouple the five usual astrometric parameters from the acceleration and jerk (more about this below). Normally, the position at the reference epoch can be computed by adding the positional offsets to the reference position. This does not work in the current scenario because of the presence of $T_A^2$ in Eq.\,\ref{equ:resolved_fundamental}. The true positional offsets at the reference epoch ($\Delta t=0$) are
\begin{equation}
\label{equ:resolved_reference_position}
a_{i,\Delta t=0} =  a_{0,i} - \frac{1}{2}\,\dot{\mu}_{\alpha*,i}T_A^2 
\end{equation}
with an analogous expression for $d_i$ (ignoring the parallactic contribution in both cases). The published fields \texttt{ra\_primary} and \texttt{dec\_primary} in the \rp{} table are derived from Eq.\,\ref{equ:resolved_reference_position}:
\begin{eqnarray}
\label{equ:ra_primary}   \texttt{ra\_primary} &=& \alpha_{i}^{\mathrm{ref}} + a_{i,\Delta t=0}\; /\; \mathrm{cos}( \texttt{dec\_primary})\\
    \texttt{dec\_primary} &=& \delta_{i}^{\mathrm{ref}} + d_{i,\Delta t=0}.
\label{equ:dec_primary}   
\end{eqnarray}

It is critical to clarify that the published fields \texttt{ra\_primary\_offset}, \texttt{dec\_primary\_offset} in the \rp{} table correspond to $a_{0,1}$ and $d_{0,1}$ respectively. Furthermore, rather than fitting the parameters of the secondary star directly, the model is reparametrised in terms of the differences between the secondary and the primary (differential positions, proper motions, accelerations, and jerks). 
The fields \texttt{ra\_diff} and \texttt{dec\_diff} are then used to calculate the position of the secondary component at the reference epoch. 
This directly constrains the components of the separation vector $\boldsymbol{\rho}$ of the pair at the reference epoch ($\Delta t = 0$):
\begin{align}
\label{equ:resolved_separation_refepoch}
\rho_{a} (\Delta t = 0) &= \left(\alpha^{\rm ref}_{*,2} - \alpha^{\rm ref}_{*,1}\right) + a_{0,2} - a_{0,1} - \frac{1}{2}\left(\dot{\mu}_{\alpha*,2} - \dot{\mu}_{\alpha*,1}\right) T_A^2,
\end{align}
and similarly for $\rho_d$.

The approach outlined above was adopted to derive the exact separation at the reference epoch, which is important for double-star studies (Fig.~\ref{fig:HD158614} in Sect.~\ref{sect:validation}),  but this comes at the expense of strong correlations linking the offset positions $a_{0,i}, d_{0,i}$ and the accelerations $\dot{\mu}_{\alpha*,i},\dot{\mu}_{\delta,i}$\footnote{It must be stressed that, even though the two terms in the right-hand side of Eq.~\ref{equ:resolved_reference_position} are strongly correlated, their difference is robust, as it will be illustrated in  Sect.~\ref{sec:correlations_offsets_accelerations} and Fig.~\ref{fig:cu4nss_resolved_accel_offset_da_post_proc}.}, as opposed to an average separation that would result from the other approach in use in the \texttt{nss\_acceleration\_astro} table, as described  in \cite{DR4-DPACP-216} and Sect.~25.10.1 of the \gdr{4} documentation \citep{2026gdr4.reptE..25H}. The latter approach uses the full potential of the $T_A, T_B$ formalism to decouple the five usual astrometric parameters from the acceleration and jerk terms, at the expense of neglecting the curvature of the $\rho = \rho(t)$ function displayed in Fig.~\ref{fig:HD158614}. This decoupling ensures that the position, parallax and proper motion are not altered by possibly inaccurate estimates for acceleration and jerk (see Sect.~\ref{sec:correlations_offsets_accelerations}). The above statement results from the following arguments:
 $T_A$ and $T_B$  are such that the acceleration and jerk terms vanish precisely at
the two epochs J2016.0 and J2019.0 (corresponding to $\Delta t = \pm T_A$), while the jerk
terms vanish precisely at the three epochs J2015.5, J2017.5 and
J2019.5 (corresponding to $\Delta t =0$ and  $\Delta t =\pm T_B$).
This permits the following strict interpretation of the model underlying the positions
and proper motions given in the table \texttt{nss\_acceleration\_astro}: in the latter table, the tabulated positions are the mid-points
between the fitted positions at J2016.0 and J2019.0, while the tabulated proper motion
is the mean annual motion between J2015.5 and J2019.5. These mean values are thus independent of the values derived for the acceleration and jerk terms.

On the contrary, in table \rp{}, the tabulated position is that given by Eqs.~\ref{equ:ra_primary} and \ref{equ:dec_primary}, which includes the $T_A^2$ term, but the components of the proper motion listed in  table \rp{} correspond to the ($\mu_{\alpha*,i}, \mu_{\delta,i}$) appearing in Eq.~\ref{equ:resolved_fundamental},  \textit{not corrected} by the $T_B^2$ term.

\subsection{Solution types}
\label{ssec:astrometric_models_types}

The published solution types are nested subsets of the fundamental model, each of them identified by an identifier in the \texttt{solution\_type} field:
\begin{itemize}
    \item \fx\ (\texttt{ResolvedPairFixed}, 7 parameters): common parallax and common proper motion; the relative motion is fixed in time.
    \item \linear\ (\texttt{ResolvedPairLinear}, 9 parameters): common parallax but different proper motions; the relative motion is linear in time.
    \item \op\ (\texttt{OpticalPair}, 10 parameters): two juxtaposed single stars with independent parallaxes and proper motions, i.e. identical to the global single-star solutions. These are considered optical (unrelated) pairs.
    \item \ac\ (\texttt{ResolvedPairAcceleration}, 13 parameters): common parallax, different proper motions and a constant acceleration for both components.
    \item \opac\ (\texttt{OpticalPairAcceleration}, 14 parameters): two juxtaposed single stars with significantly different parallaxes, one or both of which exhibit a significant acceleration.
    \item \jk\ (\texttt{ResolvedPairJerk}, 17 parameters): the fundamental model, with linearly varying acceleration (jerk).
\end{itemize}
Whenever the curvature cannot be attributed to the resolved-pair motion, as judged from the direction of the acceleration vectors of the two components (which should point at the CoM and hence at each other: see Sect.~11.4.3.5 of \gdr{4} documentation) \ac\ and \djk\ solutions are re-categorised as \da\ (\texttt{DiverseAcceleration}) and \djk\ (\texttt{DiverseJerk}), keeping the same number of parameters. These re-categorised solutions are candidates for hierarchical triple or quadruple systems (Sect.~\ref{sec:higher_mult}).

The models are fitted with the same solver as the secondary-source processing of the global astrometric solution (Sect.~\ref{sec:solving_method}), and the selection of the most appropriate solution type for a given pair is performed by a decision tree based on the Bayesian Information Criterion (BIC), described in Sect.~11.4.3.4 of the \gdr{4} documentation \citep{2026gdr4.reptE..11A} and summarised in Sect.~\ref{sec:solving_method}.

\section{Input list}
\label{sec:input_list}

\subsection{The selection criteria}\label{input_pair__selection_criteria}

The pair identification started from the list of 1\,220\,538\,959 astrometric  \texttt{source\_id}s obeying the criterion $\varpi > 0.1$~mas. Since the improvement in the fitted parallax is the main expected benefit of the resolved-pair processing, no additional criterion on the parallax-significance was applied.

In this large data set, 
pairs with separations
 $\rho < 4$ arcsec were searched, 
where the separation $\rho$ between two sources with equatorial coordinates $(\alpha_1,\delta_1)$ and $(\alpha_2,\delta_2)$ can be derived from the ``law of haversines'' as:
\begin{equation}
\label{equ:cu4nss_resolved_Haversine}
\sin^2\left(\frac{\rho}{2}\right) = \sin^2\left(\frac{\Delta\delta}{2}\right) + \cos{\delta_1} \cos{\delta_2} \sin^2\left(\frac{\Delta\alpha}{2}\right), 
\end{equation} 
where $\Delta\delta = \delta_1-\delta_2$ and $\Delta\alpha = \alpha_1-\alpha_2$. After denoting the brighter star as the primary, an additional criterion of $G_2 \leq 20$ was enforced. In this first attempt at processing resolved pairs, no further constraint was applied to limit the number of pairs to which a given \texttt{source\_id} may belong to, nor to avoid crowded regions. This information is provided by the Table~\texttt{nss\_multiplicity} 
and is illustrated in
Fig.~\ref{fig:cu4nss_resolved_skymaps_all}.
The detailed algorithm to perform the pair selection is described in Appendix~\ref{sec:algo-desc}.

\begin{figure}
\centering
\includegraphics[width=0.9 \columnwidth]{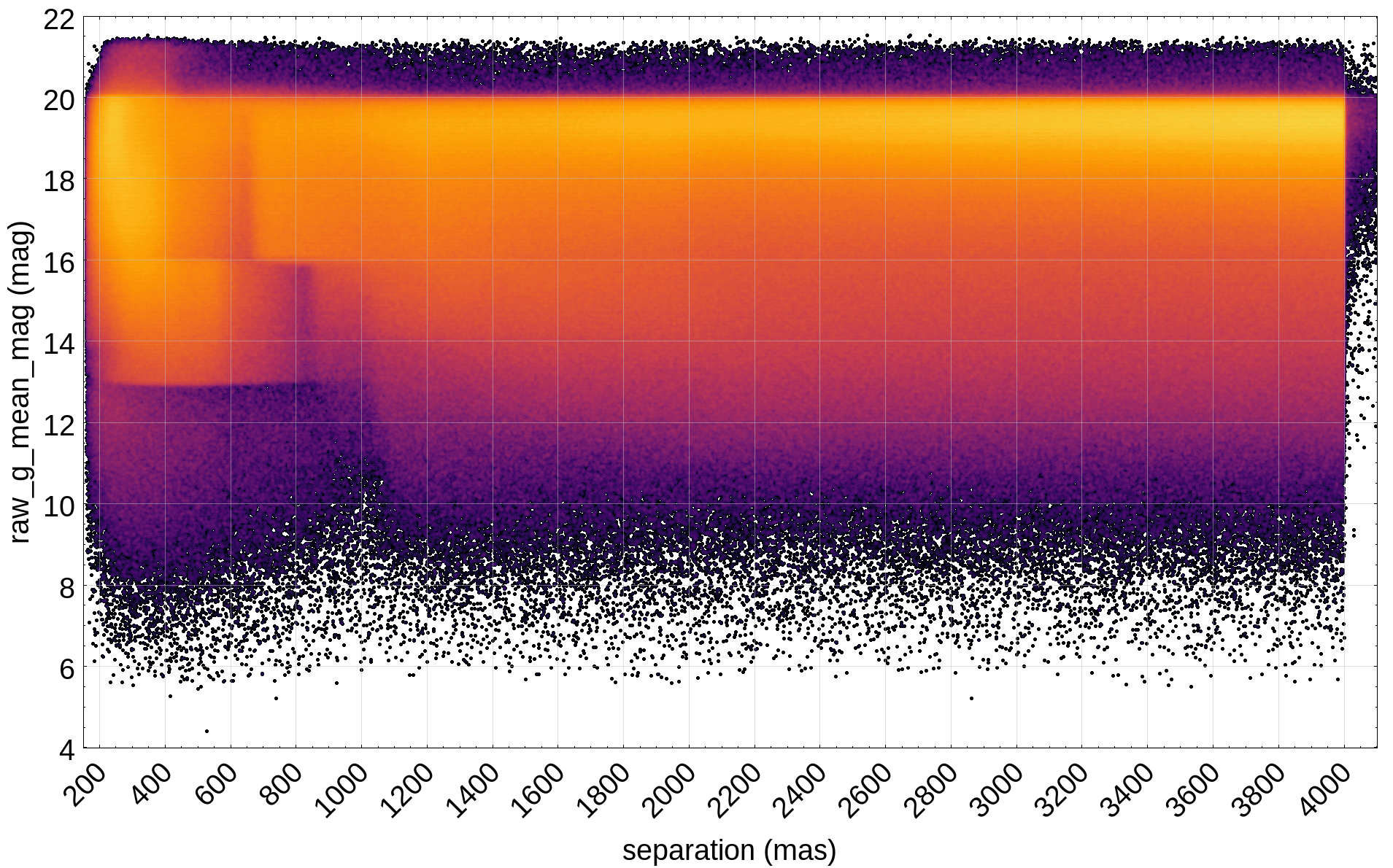} 
\includegraphics[width=0.9 \columnwidth]{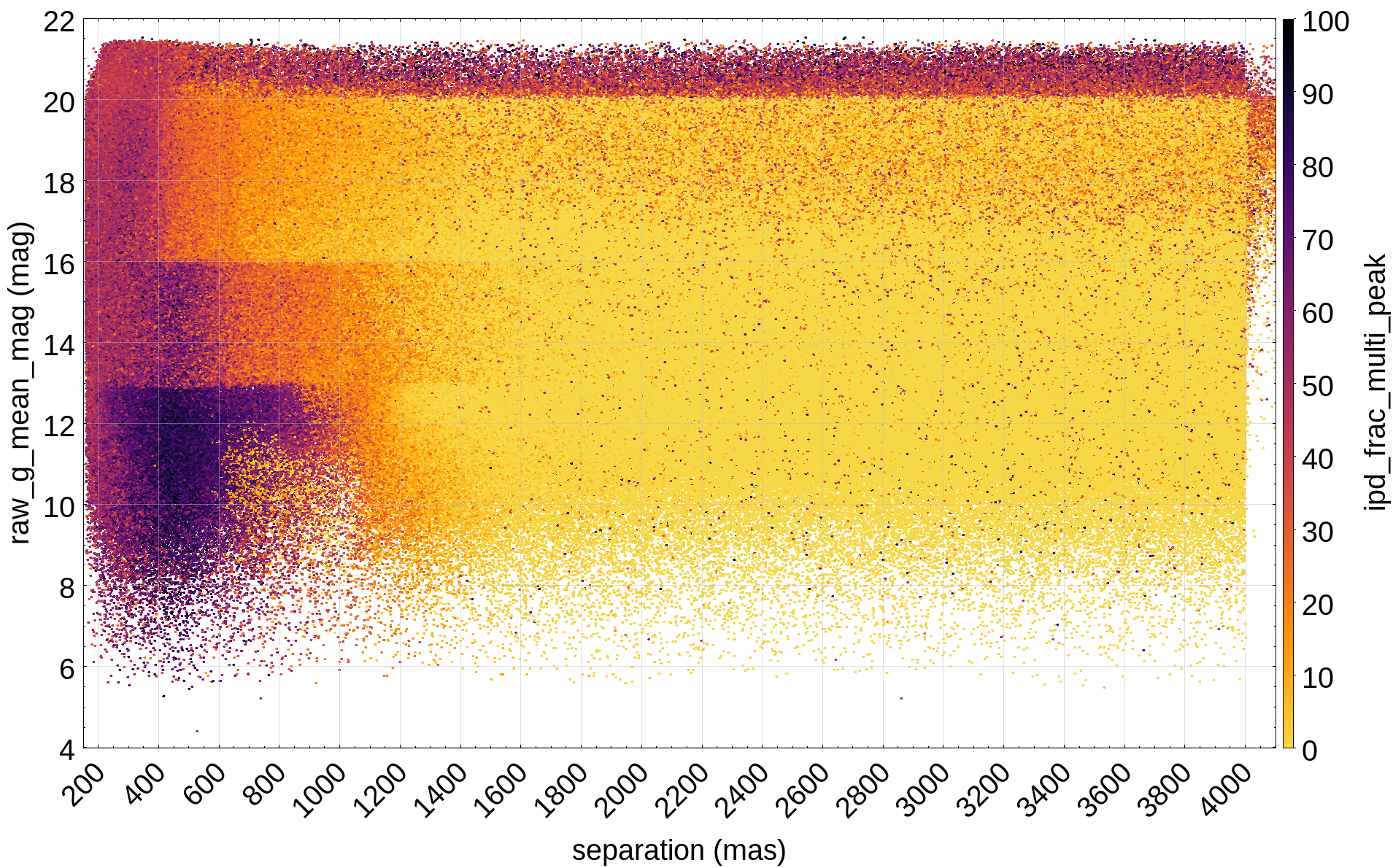} 
\caption{Separation on the sky (in mas) for the input pair list as a function of the IDU raw $G$ mean magnitude of the primary component, colour-coded as the point density (top panel) or as a function 
of \texttt{ipdFracMultiPeak} of the primary (bottom panel).
\label{fig:cu4nss_resolved_separation_flux} 
} 
\end{figure}

\subsection{Resulting list of pairs}
\label{ssect:list_of_pairs}

The criteria described in Sect.~\ref{input_pair__selection_criteria} yielded a set of 170\,697\,312 unique pairs.
Their distribution in separation on the sky as a function of IDU\footnote{IDU  stands for `Intermediate Data Updating'} raw $G_1$ magnitude is shown on the top panel of Fig.~\ref{fig:cu4nss_resolved_separation_flux}. The various features seen in that figure are related to instrumental properties in a way fully described in Appendix~\ref{sect:separation_instrumental_features}. The full input list is available in the archive table \texttt{nss\_multiplicity} as described in Sect.~\ref{ssec:multiplicity_table}.

\begin{figure*}
\centering
\includegraphics[width=0.95\textwidth]{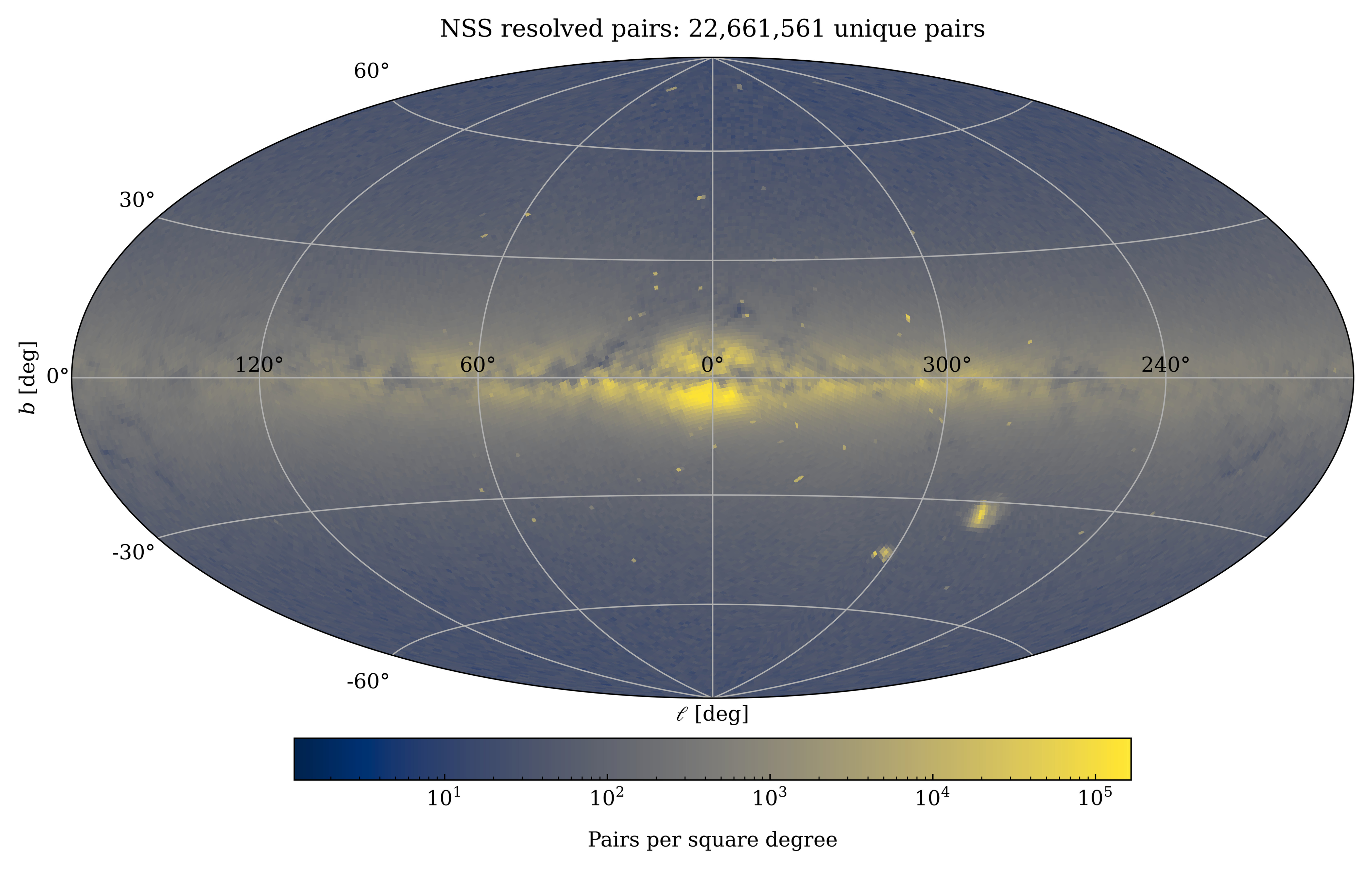}
    \caption[]{Combined sky density (HEALpix) of the resolved pairs in Galactic coordinates, for all types of solutions, in Mollweide projection (grey: density in logarithmic scale; coloured markers are density-independent). The distribution traces the Galactic disc and bulge, with prominent concentrations in the bulge, along the Galactic plane, and towards the Magellanic Clouds.}
\label{fig:cu4nss_resolved_skymaps_all}
\end{figure*}

After post-processing (see Sect.~11.4.3.6 in the \gdr{4} documentation; \citealt{2026gdr4.reptE..11A}), \num{22829105} pairs remain. Their distribution per solution type is shown in Fig.~11.20 of the \gdr{4} documentation, and
their distribution as a function of separation on the sky is shown in
Figs.~11.21 and 11.22.
Figure 11.15 of the documentation shows the distribution of pairs in the plane separation -- sum of \texttt{ipdFracMultiPeak} (defined in Table \texttt{gaia\_source}) on the two components. Its features are a direct consequence
of those observed in the bottom panel of Fig.~\ref{fig:cu4nss_resolved_separation_flux}.
In particular, all pairs with separations smaller than 500~mas have a large fraction of their transits flagged as multi-peaked (see Sect.~\ref{sec:solving_method} and Appendix~\ref{sect:separation_instrumental_features}), hence in Fig.~11.15, the sum of \texttt{ipdFracMultiPeak} on the two components reach 200 (\%).

\section{Astrometric processing pipeline}
\label{sec:solving_method}
\subsection{Transit processing}
\label{subsec:transit_processing}

The major problem with the processing of close resolved pairs is how to deal with blended and multiple transits. A detailed discussion of this issue has been presented in Sect.~3.1 of \citet{DR4-DPACP-234} and Sect.~11.4.3.1.2 of the \gdr{4} documentation \citep{2026gdr4.reptE..11A}, whereas the description of the pre-processing and of the solving method may be found in Sects.~11.4.3.2 and 11.4.3.3 of the same documentation. They will not be repeated here; in this Section, we only provide the minimal summary needed to follow the remainder of the paper.

The association of the peaks detected in a transit with the \texttt{source\_id}s of the pair components is performed upstream of the resolved-pair processing, and has not been re-examined here, although mismatches are known to exist (Sect.~11.4.3.1.2 of the \gdr{4} documentation). Since the astrometric processing operates in the along-scan direction only, the number of transits usable for the fainter component is often much smaller than for the primary, especially for separations in the range $500-700$~mas where the peaks are frequently blended. The resulting asymmetry between the two components, and its consequences on the solutions as a function of separation, are further discussed in Sect.~\ref{sec:statistical_prop} and in Appendix~\ref{sect:separation_instrumental_features}.

\subsection{Mathematical formalism of the BIC}
\label{ssec:bic_formalism}

For each pair, the six nested models of Sect.~\ref{ssec:astrometric_models_types} are compared through the Bayesian Information Criterion. The models are fitted by minimising a reduced chi-square $\hat\chi^2$ computed with an additional noise term (Eq.~11.32 in the \gdr{4} documentation, \citealp{2026gdr4.reptE..11A}; also \citealt{Holl2023_BIC}), from which the log-likelihood function is derived as
\begin{equation}
\ln \mathcal{L} = -\frac{1}{2}\, \hat\chi^2 - \ln \mathcal{L}_0 ,
\label{eq.likelihood}
\end{equation}
where
\begin{equation}
\ln \mathcal{L}_0 = \sum_{i,l} \ln \sqrt{2\pi\,\epsilon^2_{\mathrm{total},i,l}} ,
\label{equ:cu4nss_resolved_lnl0}
\end{equation}
$i$ and $l$ running over the components and the transits of the pair, respectively, and $\epsilon_{\mathrm{total},i,l}$ being the total per-observation uncertainty (the denominator of $\hat\chi^2$). Since $\ln\mathcal{L}_0$ is independent of the model parameters, the maximised log-likelihood differs from $-\hat\chi^2/2$ only by a pair-dependent constant, so that model comparisons based on $\hat\chi^2$ and on $\mathcal{L}$ are equivalent. The BIC is then defined as
\begin{equation}
  \label{equ:bic}
  \mathrm{BIC} = -2 \ln \mathcal{L} + k \ln n
\end{equation}
for a model with $k$ free parameters fitted to $n$ observations: the first term rewards the goodness of fit, while the second penalises model complexity, so that among competing models the one with the smallest BIC is preferred. A BIC difference $\deltabic \equiv \mathrm{BIC} - \mathrm{BIC}_{\min} \le 10$ between two nested models corresponds to decisive evidence in favour of the model with the smaller BIC according to Jeffreys' scale, while models separated by less than two units are statistically indistinguishable.  

The model selection relies on the BIC, which applies a penalty for additional parameters used when comparing the goodness-of-fits in order to compensate for the possibility of overfitting. However, there are a few assumptions that need to be highlighted. The first is that the observations are independent (i.e. not correlated with each other). Since the AL measurements per-CCD are correlated, a pre-processing of binning and outlier rejection was applied to the input. However, this was initially performed with a defective filter in the so-called `original run'; the corrected `supplementary run' and its consequences, most notably for bright pairs, are discussed in Sect.~\ref{sec:artifacts} and Appendix~\ref{sec:appendix_missing_bright_pairs}. The second assumption in the BIC formalism is that the number of observations is significantly greater than the number of parameters. However, binning reduces the number of observations by a factor of eight or nine, and so this assumption is not always true. The user is therefore advised to keep these in mind when interpreting the statistical results in the \rp{} table.

\subsection{Model solving and selection}
\label{subsec:model_selection}
The fits themselves are performed with the same solver as the secondary-source processing of the global astrometric solution \citep{DR4-DPACP-208}, using the epoch astrometry obtained after correction of the perspective acceleration and after CCD-binning per transit (with its associated transit unit-weight error). There has been no chromaticity correction included in the simultaneous astrometric processing of pair components, nor any parallax-bias correction \citep{DR4-DPACP-207}. Outliers are first identified through a Huber downweighting, and the final source update is performed with the surviving transits only (downweight factors set to 0 or 1), so that the number of observations actually used, and hence the number of degrees of freedom, are unambiguously defined. No solution is computed when the number of usable transits of either component is smaller than the number of parameters of the model (Sect.~\ref{sec:astrometric_models}). 

Ideally, the statistical comparison of models would be robust enough to select a best-fit model. Since this is not the case, a few filters were applied to the nested models in Sect.~\ref{sec:astrometric_models} to deem them eligible. These require (i) that the acceleration or jerk vectors be significant (at least $3\,\sigma$, accounting for the correlation between the two components of each vector) in the models where they are present; (ii) a parallax significance $\varpi/\sigma_\varpi \ge 20$ for the acceleration and jerk solutions, adopted for consistency with the processing of single-source acceleration solutions; and (iii), for the optical models, that the parallaxes of the two components be significantly different (at least $3\,\sigma$). Among the remaining solutions, those with $\deltabic \equiv \mathrm{BIC} - \mathrm{BIC}_{\min} \le 10$ are statistically equivalent according to Jeffreys' scale and are shortlisted; following the `simplest is best' principle, the model with the smallest number of parameters is selected within the shortlist.

The direction of the acceleration and jerk vectors is subsequently examined to decide whether the curved motion is caused by the gravitational influence of the resolved companion: genuine resolved-binary solutions require the acceleration vectors of the two components to point towards each other, and hence towards the centre of mass, within broad tolerance intervals accommodating eccentric orbits. Pairs failing this geometrical test are re-categorised from \ac\ to \da, or from \jk\ to \djk, marking them as candidates for higher multiplicity (Sect.~\ref{sec:higher_mult}); for these pairs, the published centre-of-mass quantities must be used with the corresponding caution.

\subsection{Post-processing}

Finally, a post-processing filter rejects poorly constrained solutions (e.g. unphysically large positional offsets, or separations outside the range allowed by the selection of the input list) and enforces astrophysical plausibility criteria, most notably an upper limit on the system mass implied by the relative orbital velocity for \linear\ solutions, and an upper limit on the physical acceleration for \da\ and \djk\ solutions. The exact sequence of post-processing filters is listed in Sect.~11.4.3.6 of the \gdr{4} documentation \citep{2026gdr4.reptE..11A}. The astrophysical criteria involved, whose derivation is not given in the \gdr{4} documentation, are fully justified in Appendix~\ref{sec:derivation_astrophysical_criteria} of the present paper.

The distribution of the number of pairs among the different model types is given in Table 11.1 and Fig.~11.20 of the \gdr{4} documentation. 

\begin{figure*}
\centering
\includegraphics[width=0.75\textwidth]{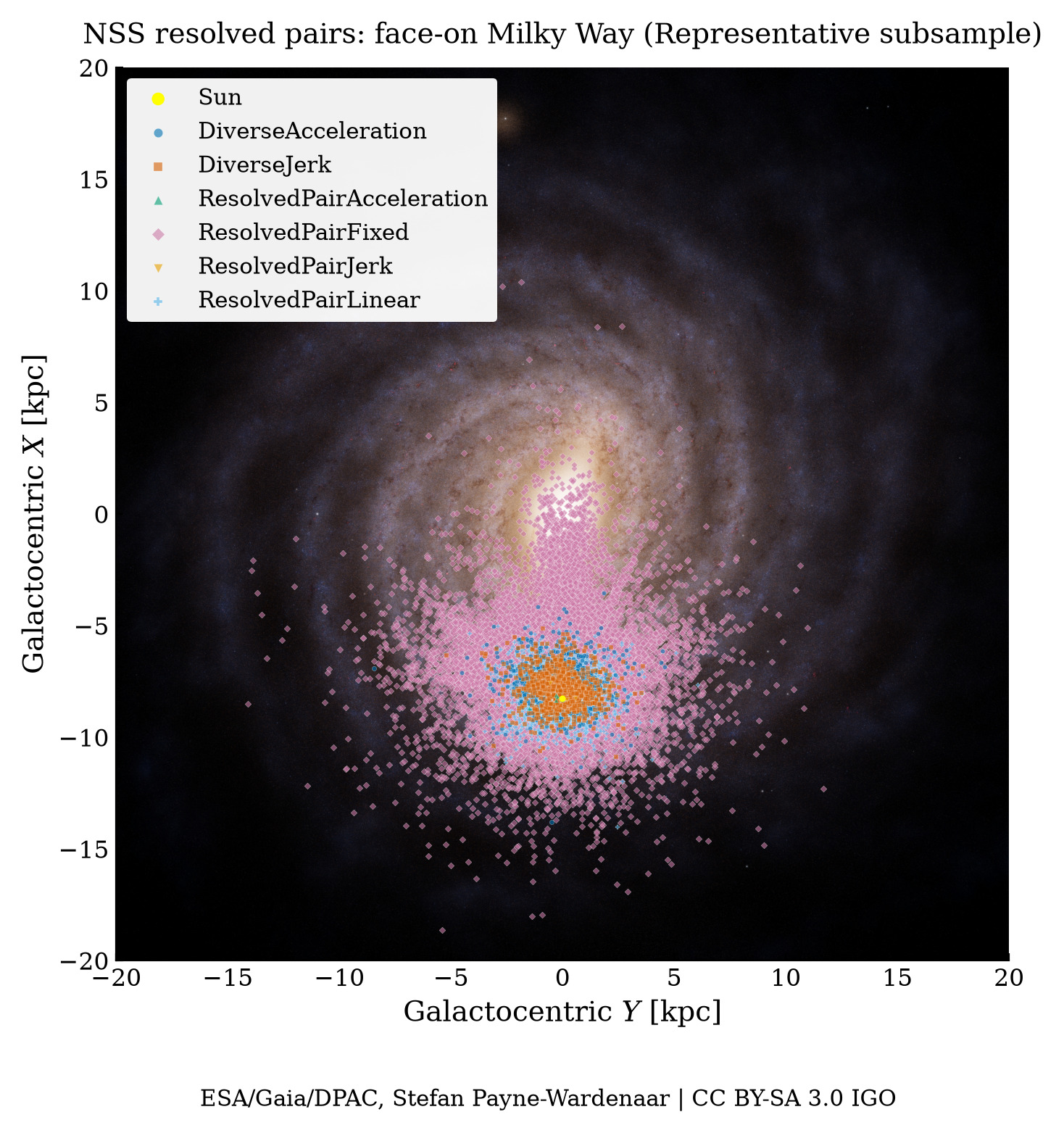}
    \caption[]{Location of the resolved pairs on the Galactic $(X,Y)$ plane (face-on view; 100,000 randomly sampled points with $\varpi / \sigma_\varpi\geq1$), for all post-processed solution types together. The Solar position is marked in yellow. The sample concentrates within a few kpc of the Sun, as expected from the magnitude and parallax limits of the input selection. The corresponding distributions for the individual solution types are shown in Fig.~\ref{fig:cu4nss_resolved_faceon_galaxy_model} (Appendix~\ref{sec:appendix_skymaps}).}
\label{fig:cu4nss_resolved_faceon_galaxy_all}
\end{figure*}

The combined sky density (HEALpix) of the post-processed pairs on the sky is shown in Fig.~\ref{fig:cu4nss_resolved_skymaps_all}, and their face-on Galactic distribution in Fig.~\ref{fig:cu4nss_resolved_faceon_galaxy_all}; the corresponding distributions separately for each solution type are shown in Appendix~\ref{sec:appendix_skymaps} (Figs.~\ref{fig:cu4nss_resolved_skymaps_model} and \ref{fig:cu4nss_resolved_faceon_galaxy_model}). \fx\ pairs are prominent in the bulge and the Magellanic Clouds, as opposed to \da\ and \djk\ pairs, as expected for models requiring a good parallax significance. \linear\ pairs are the most extended above the Galactic plane. Figure ~\ref{fig:cu4nss_resolved_faceon_galaxy_all} shows the expected distribution of pairs as a function of distance from the sun: it is more likely to detect acceleration and jerk in stars that are closer by, and pairs that are farther away are most likely to appear as \fx\, i.e. with common-proper motion.

\section{Statistical properties of the solutions}
\label{sec:statistical_prop}

Since the formalism of resolved-pair models as well as the machinery used to compute their solutions closely resembles the processing of single-star models, as well as considering the goals of improving the astrometric fit, it is only natural that the results be compared to single-star solutions. For convenience, the latter will be referred to as the AGIS solution from now on, with an emphasis on whether the acceleration and jerk were fit.

\subsection{Distribution of parallaxes and their uncertainties}
\label{ssec:cu4nss_resolved_parallax}

Because the resolved-pair processing derives, in a single fit, the astrometric parameters of two stars that can share a fraction of their transits depending on their angular separation, the resulting parallax can be substantially more accurate than the corresponding AGIS solutions.  This section compares the parallaxes and their uncertainties obtained for the pairs with the corresponding quantities of the global AGIS solution, so as to inform the user about when the resolved-pair parallax should be preferred. It is important to repeat here that no parallax bias correction \citep{DR4-DPACP-207} has been implemented in the resolved-pair processing. 

\begin{figure*}[htbp]
\centering
\includegraphics[width=\textwidth]{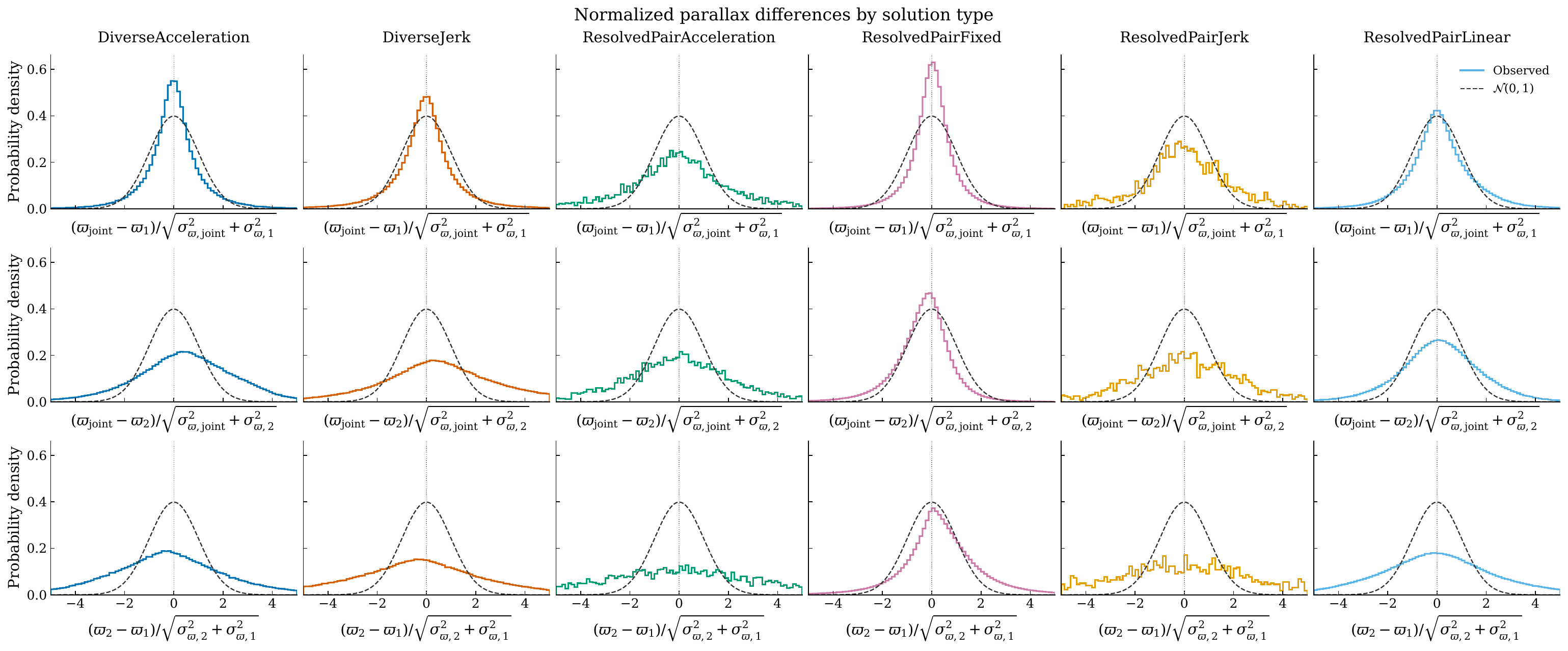}
\caption{Normalised parallax differences (pulls) as a function of solution type, in comparison with the standard normal distribution $N(0,1)$ (dashed black curve). First row: $(\varpi_{\rm pair} - \varpi_1)/\sqrt{\sigma^2_{\varpi,{\rm pair}} + \sigma^2_{\varpi,1}}$; second row: $(\varpi_{\rm pair} - \varpi_2)/\sqrt{\sigma^2_{\varpi,{\rm pair}} + \sigma^2_{\varpi,2}}$; third row: $(\varpi_2 - \varpi_1)/\sqrt{\sigma^2_{\varpi,2} + \sigma^2_{\varpi,1}}$, i.e. the normalised difference between the single-star parallaxes of the two components. The central width of the pull distribution (half the $p_{16}-p_{84}$ interval) is $0.74$ and $0.98$ for \fx\ pairs against the primary and secondary single-star solutions, respectively; for the primary comparison it indicates a conservative error scale in the core of the distribution, although the full standard deviation ($1.27$) exceeds unity because of heavy tails. For the other solution types, the widths are generally of order unity or broader. The pull distribution of the secondary against the primary single-star parallax is broader still (central width $1.34$ for \fx\ pairs), with $8.8\%$ of the pulls exceeding $|z| = 3$, signalling genuine parallax differences between the two components rather than an error-scale problem. For the rare \jk\ and \ac\ solutions, the tails are heavy (central widths of $1.7$--$2.4$, up to $4.3$ for the secondary comparison), consistent with the acceleration terms absorbing parallax-like signals.
\label{fig:agis_parallax_pulls}}
\end{figure*}

\begin{figure*}[htbp]
\centering
\includegraphics[width=\textwidth]{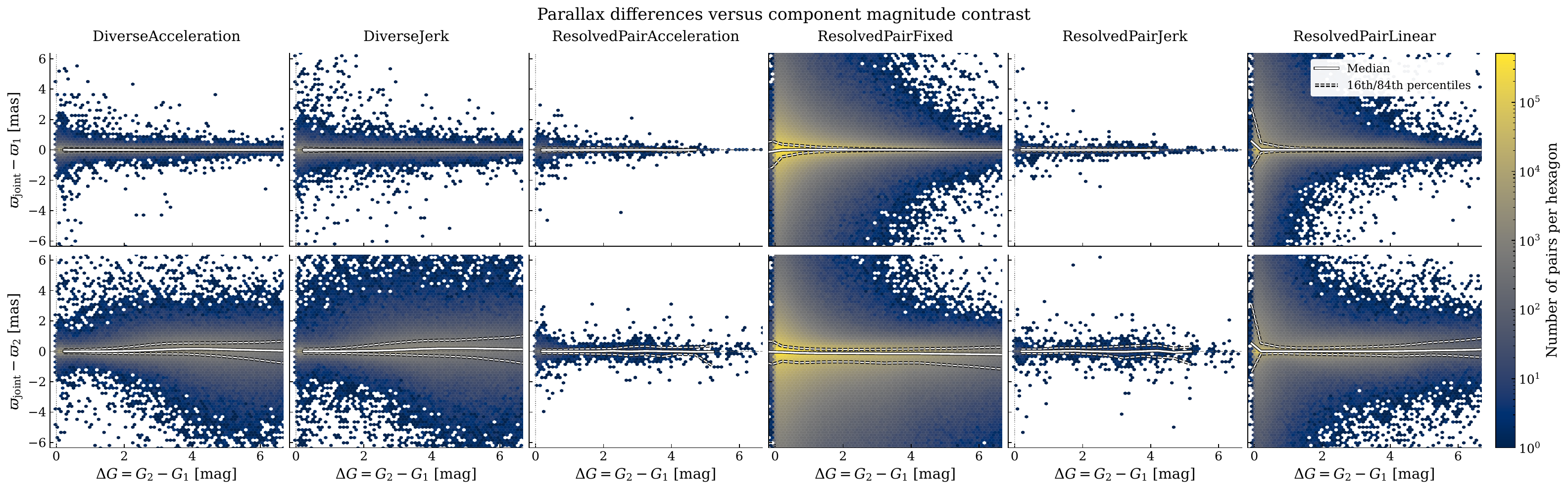}
\caption{Parallax differences $\varpi_{\rm pair} - \varpi_i$ versus the magnitude contrast $\Delta G = G_2 - G_1$ of the pair, for the primary (top row) and secondary (bottom row) components, colour-coded by the number of pairs per hexagon. The white curves show the median and the 16th/84th percentiles in each $\Delta G$ bin. The split between the medians of the differences against the primary and the secondary components opens from $\Delta G \simeq 0.5$--$1.0$~mag onwards for \fx\ pairs (threshold: median split of $0.1$~mas with at least 500 pairs per bin), reaching ${\sim}\,0.24$~mas by $\Delta G \simeq 8$ and ${\sim}\,0.35$~mas at $\Delta G \simeq 9$, while the percentile envelope fans out to half-widths of $1$--$3$~mas at the largest contrasts, where the secondary single-star solution is poorly constrained. The resolved \ac\ and \jk\ groups never reach this threshold with a statistically useful number of pairs. Over the range $\Delta G \simeq 0.5$--$8$, the joint parallax tracks the primary almost perfectly (median difference $|\Delta\varpi| < 0.02$~mas for \fx\ regardless of contrast), while the difference against the secondary grows mildly with $\Delta G$ (reaching ${\sim}\,-0.25$~mas at $\Delta G \simeq 8$ for \fx) and develops a characteristic arch peaking at $\Delta G \simeq 4$--5 for \da\ and \djk\ pairs (${+}0.10$ and ${+}0.15$~mas, respectively), a residual signature of the photocentre migration.}
\label{fig:agis_parallax_vs_deltag}
\end{figure*}

The distribution of the parallax differences is centred on zero for the comparison against the primary component: the median $\Delta\varpi = \varpi_{\rm pair} - \varpi_{\rm single}$ is at most $0.003$~mas for every solution type (Table~\ref{tab:parallax_bias}). The comparison against the secondary component is more diverse: the \linear, \jk\ and \ac\ medians are negligible ($|{\le} 0.008|$~mas), the \fx\ median amounts to $-0.090$~mas, while the \da\ and \djk\ medians are positive ($+0.056$ and $+0.070$~mas), plausibly reflecting the blend of the two components in the joint fit of those (predominantly faint-secondary) solutions. The binned profile of these offsets with $\Delta G$ (Fig.~\ref{fig:agis_parallax_vs_deltag}) sharpens this picture: the \da\ and \djk\ secondary offsets follow a characteristic arch peaking at $\Delta G \simeq 4.3$ and $4.8$ (${+}0.10$ and ${+}0.15$~mas, respectively). Beyond that contrast, the two types diverge: the \da\ offset declines and turns negative, consistent with the acceleration terms absorbing part of the parallax-like signal (as for the pull widths below), whereas the \djk\ offset remains positive at all contrasts and grows again steeply at the largest ones, echoing the secondary-transit truncation that drives the \fx\ drift. The pooled means ($-0.05$ and $-0.33$~mas) are much more sensitive to the heavy tails of the distributions and should not be used as bias indicators. Overall, the parallax bias of the pair solution is negligible in absolute terms.

\begin{table}[h]
\caption[]{Median parallax differences $\Delta\varpi$ (in mas) between the pair solution and the single-star parallax of the primary and the secondary component, per solution type.\label{tab:parallax_bias}}
\centering
\begin{tabular}{lrr}
\hline\hline
\noalign{\smallskip}
Solution type & Joint $-$ primary & Joint $-$ secondary \\
\noalign{\smallskip}
\hline
\noalign{\smallskip}
\da\ & $-0.001$ & $+0.056$ \\
\djk\ & $-0.001$ & $+0.070$ \\
\ac\ & $-0.001$ & $\approx 0.000$ \\
\fx\ & $+0.003$ & $-0.090$ \\
\jk\ & $\approx 0.000$ & $+0.003$ \\
\linear\ & $+0.003$ & $+0.008$ \\
\hline
\end{tabular}
\end{table}

For \fx\ pairs, the dominant population, the medians drift with the pair properties (univariate trends; $\Delta G$, separation and solution type may co-vary). The primary offset stays close to zero, whereas the secondary offset becomes steadily more negative, both with the magnitude contrast (slope $-0.046$~mas per mag; median $-0.354$~mas in the $\Delta G = 9.0$--$9.5$ bin) and with separation (slope $-0.072$~mas per arcsec; median shifting from $-0.026$~mas at $0.30$~arcsec to $-0.120$~mas at $3.86$~arcsec). This widening of the fan between the component offsets with contrast and separation is driven mainly by the secondary comparison (Fig.~\ref{fig:agis_parallax_vs_deltag}). With sample sizes in the tens of millions, statistically significant slopes can nonetheless be small in practice, and other solution types show weaker or less stable patterns (e.g. \linear, whose positive slopes contrast with modestly varying decile medians). The normalised difference distributions (Fig.~\ref{fig:agis_parallax_pulls}) show that the published parallax uncertainties of the resolved-pair solutions are conservative only in a restricted sense: for the comparison against the primary component, the central width of the pull distribution (half the $p_{16}-p_{84}$ interval) is $0.74$ for \fx\ pairs, but its full standard deviation is $1.27$, so the distribution is narrow in its core and heavy-tailed. By contrast, the pulls of the secondary against the primary single-star parallax are broad (central width $1.34$ for \fx, ${\sim}\,9\%$ of $|z|>3$), revealing genuine parallax differences between the two components. The \ac\ and \jk\ solutions exhibit even heavier tails (central widths of $1.7$--$4.3$), consistent with their acceleration terms partly absorbing parallax-like signal.

The parallax uncertainties require more caution. For the pairs whose components were also processed individually (the reference comparison being the single-star solutions of the global reduction, hereafter AGIS), the uncertainty obtained in the pair fit is in general larger than the single-star one, despite the two components being fitted simultaneously. The median ratio $\sigma^{\rm pair}_{\varpi}/\sigma^{\rm single}_{\varpi}$ against the primary component ranges from $1.25$ for \fx\ pairs to ${\sim}\,1.6$ for the curved-motion solutions (Table~\ref{tab:parallax_ratio}); against the secondary component it is typically below unity (0.72 for \fx), and much smaller for \da\ and \djk\ pairs (0.16 and 0.23), reflecting the poorer quality of the secondary single-star solution (fewer usable transits, especially at small separations; Sect.~\ref{sec:solving_method}) rather than a genuine gain in accuracy. The uncertainty ratio also varies with the pair properties, although the quoted slopes are univariate and should be regarded as indicative: the ratio against the primary decreases with separation ($-0.017$~dex per arcsec for \fx) and with $G_1$ ($-0.030$~dex per mag for \fx), while the ratio against the secondary decreases steeply with separation ($-0.050$~dex per arcsec) and with $\Delta G$ ($-0.229$~dex per mag for \fx), and increases with $G_1$ ($+0.117$~dex per mag), confirming that the secondary single-star parallax becomes increasingly unreliable for faint companions. The most likely explanation for the conservative character of the pair uncertainties lies in the way the astrometric jitter (source excess noise) enters the two solutions. The pair processing does inflate the observational errors with the astrometric jitter. Contrary to the single-star case, however, this jitter is re-derived from the joint fit of the pair, and may differ from the excess noise of the AGIS single-star solution of either component. For the close pairs (separations ${\lesssim}\,1$~arcsec, where transits are often blended), the single-star solution attributes the full photocentric excursions of blended observations to a single source, whereas the joint fit resolves part of that motion between the two components. For the wider pairs, the difference stems instead from the transits seen by the secondary: their number is reduced by window truncation and their weighting differs, so that the secondary single-star excess noise (and hence its uncertainty) is less reliably calibrated than the primary one. In both regimes, the single-star (AGIS) and pair uncertainties therefore do not share a common error scale, and the pair uncertainties turn out to be the more conservative of the two against the primary component, especially for pairs with genuine astrometric scatter (e.g. one component hosting an unresolved companion).

The error-scale mismatch between the pair and AGIS solutions may in turn affect the interpretation of the decision tree (Sect.~\ref{sec:solving_method}): the parallax-significance requirement $\varpi/\sigma_\varpi \ge 20$ for the acceleration and jerk solutions was calibrated empirically on AGIS jerk models of single stars. Since the pair solutions do not share the AGIS error scale (Sect.~\ref{sec:solving_method}), genuine \ac, \da, \jk\ and \djk\ pair solutions may in principle fail the parallax-significance test that would have been passed by the corresponding single-star solutions. The quantitative extent of this effect is examined in Sect.~\ref{sec:artifacts}.

In practice, the following guidance can be proposed to the user:
\begin{itemize}
    \item the pair parallax is the preferred estimate of the distance of a physically bound pair, as it benefits from the joint fit and from the common-parallax constraint; its published uncertainty, however, should be interpreted as an upper bound;
    \item for classification purposes, the parallax significances of pair and single-star (AGIS) solutions should not be compared at face value: the two error scales differ, and a pair solution falling just below a significance threshold is not necessarily spurious.
    \item the parallax bias of the pair solution is negligible against the primary single-star parallax for all solution types (medians $\le\,0.003$~mas); against the secondary, the bias remains small but type-dependent ($-0.09$~mas for \fx\ to $+0.07$~mas for \djk; Table~\ref{tab:parallax_bias}), and drifts to ${\sim}\,-0.1$ to $-0.35$~mas for \fx\ pairs at large contrast or separation.
\end{itemize}

\subsection{Distribution with separation}
\begin{figure}
\includegraphics[width=\linewidth]{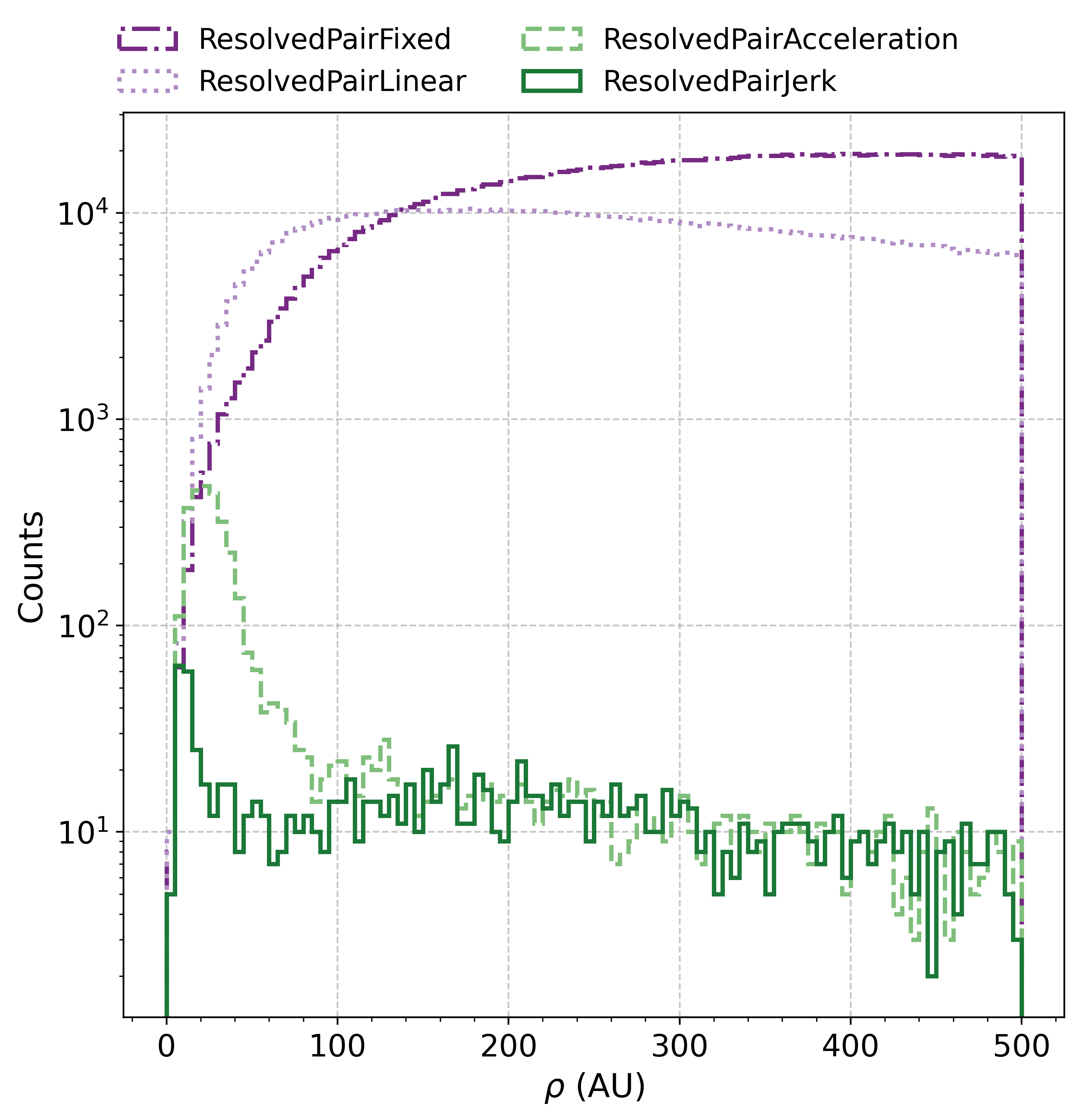}
\caption[]{Distributions of physical separation (in au) according to the different solution types considered to be astrophysically bound. The peaks for \jk\, \ac\, \linear\, and \fx\ pairs are found as expected. This is a zoomed-in version of the right panel of Fig.~11.22 in the \gdr{4} documentation in order to focus on close physical separations. The full distribution extends well beyond 500 au.}
\label{fig:cu4nss_resolved_post-proc_separation}
\end{figure}

The distributions of the number of pairs of a given type as a function of separation are presented in Fig.~11.22 of the \gdr{4} documentation, and can be compared to the distribution of input separations in Fig.~\ref{fig:cu4nss_resolved_separation_flux} to isolate selection effects and instrument-specific features. One that stands out in both figures is the lack of bright pairs at close separations. The origin of the instrumental features is discussed in Appendix~\ref{sect:separation_instrumental_features}. Mapping the separations onto physical scales (Fig.~\ref{fig:cu4nss_resolved_post-proc_separation}) reveals a clear ordering of the preferred physical separations by solution type (Table~\ref{tab:separation_stats}): the \jk\ solutions peak at the tightest separations (${\sim}\,7.5$~au), followed by the \ac\ solutions (${\sim}\,22.5$~au), while the \linear\ pairs peak at ${\sim}\,177.5$~au, and the \da, \djk, and \fx\ solutions at progressively larger separations (${\sim}\,217.5$, ${\sim}\,247.5$, and ${\sim}\,397.5$~au, respectively). This ordering is consistent with the detection of curvature in the relative motion becoming progressively harder as the separation grows: the tight \jk\ and \ac\ pairs show the short-period, high-curvature relative motion that the jerk and acceleration terms are designed to capture, whereas the wide \linear\ and \fx\ pairs evolve too slowly over the 66-month baseline for any curvature to be detectable.

The \djk\ and \da\ distributions deserve a separate comment: their peaks (${\sim}\,217.5$ and ${\sim}\,247.5$~au) fall between those of the \linear\ and \fx\ pairs, but, unlike the \ac\ solutions, both carry a heavy tail towards large separations, with $85\%$ of the \da\ and $78\%$ of the \djk\ populations lying beyond 500~au. This combination of a curvature-like term paired with a wide separation is the hallmark of hierarchical triples, in which the resolved pair traces the slow motion induced by an inner subsystem; the candidate-triple interpretation of these solutions is developed in Sect.~\ref{sec:higher_mult}.

The comparison of the retained \linear\ and \jk\ pairs through the \deltabic\ formalism, which quantifies the extent to which each class is statistically preferred, is presented in Sect.~\ref{sect:misclassified_AC_JK}. The \ac\ pairs indeed concentrate overwhelmingly at small separations, with $53\%$ of them lying below 50~au and only a modest tail ($22\%$) beyond 500~au, while $57\%$ of the \linear\ pairs and $89\%$ of the \fx\ pairs lie beyond 500~au.

Within the sphere of radius 200~pc around the Sun ($\varpi \ge 5$~mas), there are in the \rp{} table 92\,166 physical pairs with accurate parallaxes (\texttt{varpi\_significance} $> 20$) with separations in the range 50 -- 50\,000~au, to be  
compared to the 55\,128 wide pairs in 
\cite{El-Badry-catalog2023} catalogue   (the latter imposes, however,  further photometric criteria that  
were not implemented in the above \rp{} count).

\begin{table}[h]
\caption[]{Physical-separation (in au) statistics of the post-processed astrophysically-bound solutions: peak of the separation distribution and counts in three separation ranges, per solution type.\label{tab:separation_stats}}
\centering
\begin{tabular}{lrrrr}
\hline\hline
\noalign{\smallskip}
Solution & Peak (au) & $<50$~au & 50--500~au & $>500$~au \\
\noalign{\smallskip}
\hline
\noalign{\smallskip}
\jk\ & 7.5 & 237 & 1\,009 & 923 \\
\ac\ & 22.5 & 2\,608 & 1\,257 & 1\,067 \\
\linear\ & 177.5 & 21\,006 & 781\,077 & 1\,042\,184 \\
\da\ & 217.5 & 2\,615 & 66\,699 & 402\,451 \\
\djk\ & 247.5 & 2\,738 & 101\,542 & 369\,478 \\
\fx\ & 397.5 & 848\,917 & 1\,347\,973 & 17\,835\,324 \\
\hline
\end{tabular}
\end{table}

\subsection{Distribution with efficiency}

\begin{figure}
    \centering
    \includegraphics[width=\linewidth]{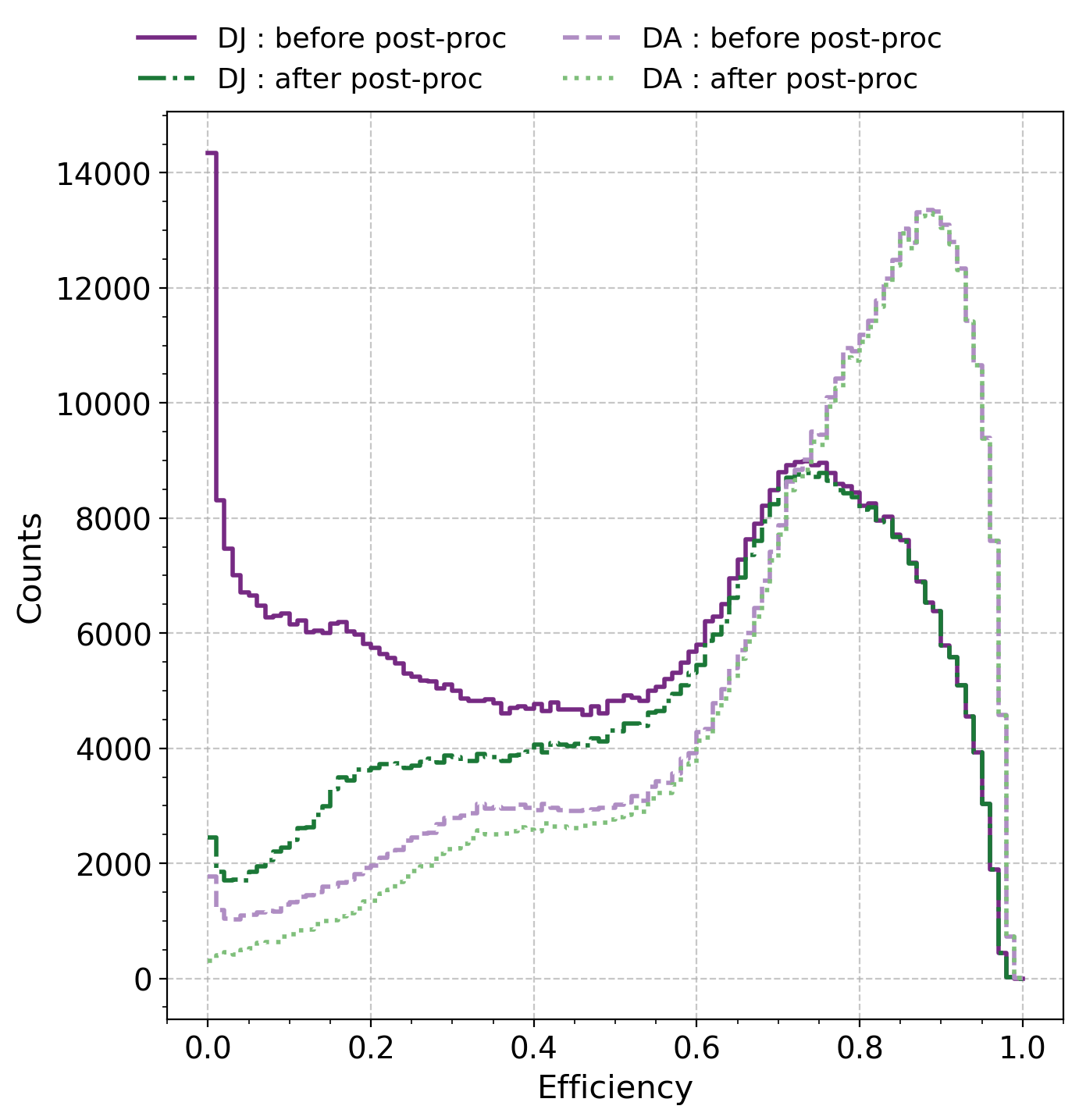}
    \caption{The result of post-processing on spurious \da\ and \djk\ solutions with large correlations. As explained in the text, a low efficiency does not necessarily imply a poor solution, which is why a direct cut was not applied.}
    \label{fig:efficiency_da_dj}
\end{figure}

The efficiency \citep{1989BAICz..40..394E} of a solution quantifies the lack of correlations in the parametric fit. Since the search for \ac\ and \jk\ pairs in the pipeline requires $|\dot\mu_i| / \sigma_{\dot\mu_i} \geq 3$ for both components (Sect.~\ref{sec:solving_method}), there is a bias against extreme mass-ratio resolved pairs, since the more massive component would most likely not have a significant acceleration vector. For resolved pairs with similar masses, the acceleration (and jerk) vectors are therefore mirrored, which results in a high amount of correlation between the components' fitted accelerations and/or jerks. For this reason, an efficiency cut-off was not imposed in post-processing for acceleration and jerk solutions. Examples of such cases can be seen in Fig.\,11.18 of the \gdr{4} documentation. However, correlations from Eq.\,\ref{equ:resolved_reference_position} can still result in spurious \da\ and \djk\ solutions. The post-processing filters in Sect.\,11.4.3.6 of the documentation are an acceptable workaround, focusing on the astrophysical quantities in order to filter out such cases. The result of this filtering can be seen in Fig.\,\ref{fig:efficiency_da_dj}. These filters have been empirically determined in order to filter out the peak of spurious solutions, and therefore the user is advised to assess solutions with low efficiency on a case-by-case basis in case of leftovers from the tail of the distribution. 

\section{Artifacts of the processing}
\label{sec:artifacts}

As discussed in Sect.~\ref{sec:solving_method}, the challenge with the Bayesian approach used to select the model describing a given pair is that several models may end up with $\Delta\mathrm{BIC} < 10$. This can especially happen if the quality of the transit data is affected (Sect.\,\ref{subsec:transit_processing})

The choice of the simplest model (i.e., the one with the smallest number of parameters) may often not explain the configuration of the system from an astrophysical standpoint. Since the classification of Sect.~\ref{sec:solving_method} relies on discrete thresholds on the significances of quantities, sources located marginally on either side of a threshold are assigned to different classes (or excluded altogether) on the basis of differences comparable to their uncertainties. Some examples of this include the ineligibility of \ac\ and \jk\ solutions when the significance of the parallax is below 20, or the ineligibility of \op\ solutions due to the difference of the independent parallaxes not deemed significant enough. The following section elaborates on the observed discrepancies and calls for cautious interpretation of the published solution type.

\subsection{Chance alignments classified as \linear\ pairs}
\label{sec:rejected_linear_pairs}

In cases where the errors on the parallaxes are comparable to their values, the test for significance of differences for \op\ pairs fails. While this is expected given the nature of the test, this failure happens more often for distant pairs, as well as for faint pairs where the observational noise is large. Additionally, the choice of selecting the simpler model in case of statistically equivalent solutions results in these murky cases being added to the \linear\ bucket. 

As a result, a large population of \op\ pairs masquerading as \linear\ pairs. Their relative orbital velocities derived from the proper motion terms implied total masses exceeding 100~M$_\odot$, as shown in Fig.~\ref{fig:cu4nss_resolved_post-proc_linear}. These astrophysically unfeasible solutions were subsequently filtered out by the post-processing criterion based on the relative orbital velocity, as derived in Appendix~\ref{sec:derivation_astrophysical_criteria} (see also Sect.~11.4.3.6.2 of the \gdr{4} documentation). 

Upon further inspection, these \linear\ pairs with large orbital velocities can be attributed to chance alignments with different proper motions by nature of their Galactic kinematics. The relation between the orbital velocity and Galactic position for the filtered out solutions are traced by the wavy pattern of proper motions along lines of sight through the Galactic plane, is revealed in Appendix~\ref{sec:derivation_astrophysical_criteria} (Fig.~\ref{fig:galactic_proper_motion_line_of_sight}). However, in Appendix~\ref{sec:cu4nss_resolved_linear_with_inner_binary} we stress that the rejection criterion based on the system-mass threshold may unduly reject a few genuine \linear\ solutions in which one (or both) of the components hosts an unresolved astrometric binary, because the additional velocity associated with the inner pair then pushes the inferred orbital velocity above the adopted threshold. 

\subsection{Misclassification into the \fx\ category induced by the parallax-significance threshold}
\label{sect:misclassified_FX}

\begin{figure}
\includegraphics[width=0.5\textwidth]{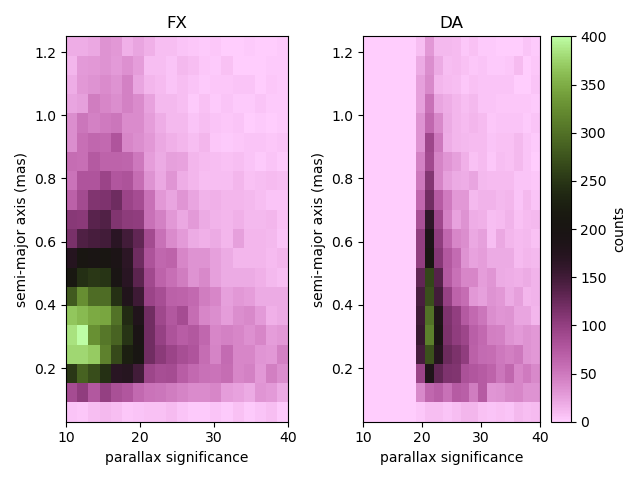}
\caption[]{Understanding the origin of \fx\ pairs with an astrometric orbit (table \tbo{}) from the parallax significance computed from the \rp{}  solution. \textit{Left panel}: the join \fx\ -- TBO  sample. \textit{Right panel}: the join \da\ -- TBO sample.
\label{fig:FX_Orbital}}
\end{figure}

The $\varpi/\sigma_\varpi \ge 20$ eligibility criterion discussed in Sect.~\ref{sec:solving_method} affects not only the \linear\ bucket: pairs of genuine \ac, \da, or \jk\ character whose pair parallax significance falls below the threshold become ineligible for these model categories and are then classified as \fx\ (seven-parameter) solutions. This origin of a subset of the \fx\ population can be established by cross-matching the \fx\ solutions with the \tbo{} table: as listed in Table~\ref{tab:Xmatch}\footnote{To be discussed in depth in Sect.~\ref{Sect:Xmatch}}, 37\,545 \texttt{Orbital} or \texttt{OrbitalPoorlyConstrained} solutions are found among the \fx\ pairs, whereas they would naively have been expected as \ac, \da, \jk, or \djk. Figure~\ref{fig:FX_Orbital} reveals that these \da\ and \fx\ solutions also classified as \texttt{Orbital} do not differ by their semi-major axes but rather by their parallax significance, by construction: the rejected candidates are genuine accelerated systems whose pair parallax uncertainty is inflated by the joint fit, pushing their significance below the threshold. The same effect explains part of the \ac\ and \jk\ pairs rejected as \linear\ (Sect.~\ref{sect:misclassified_AC_JK}), and is discussed in the context of hierarchical triples in Sect.~\ref{sec:higher_mult}.

\begin{figure}
\includegraphics[width=0.5\textwidth]{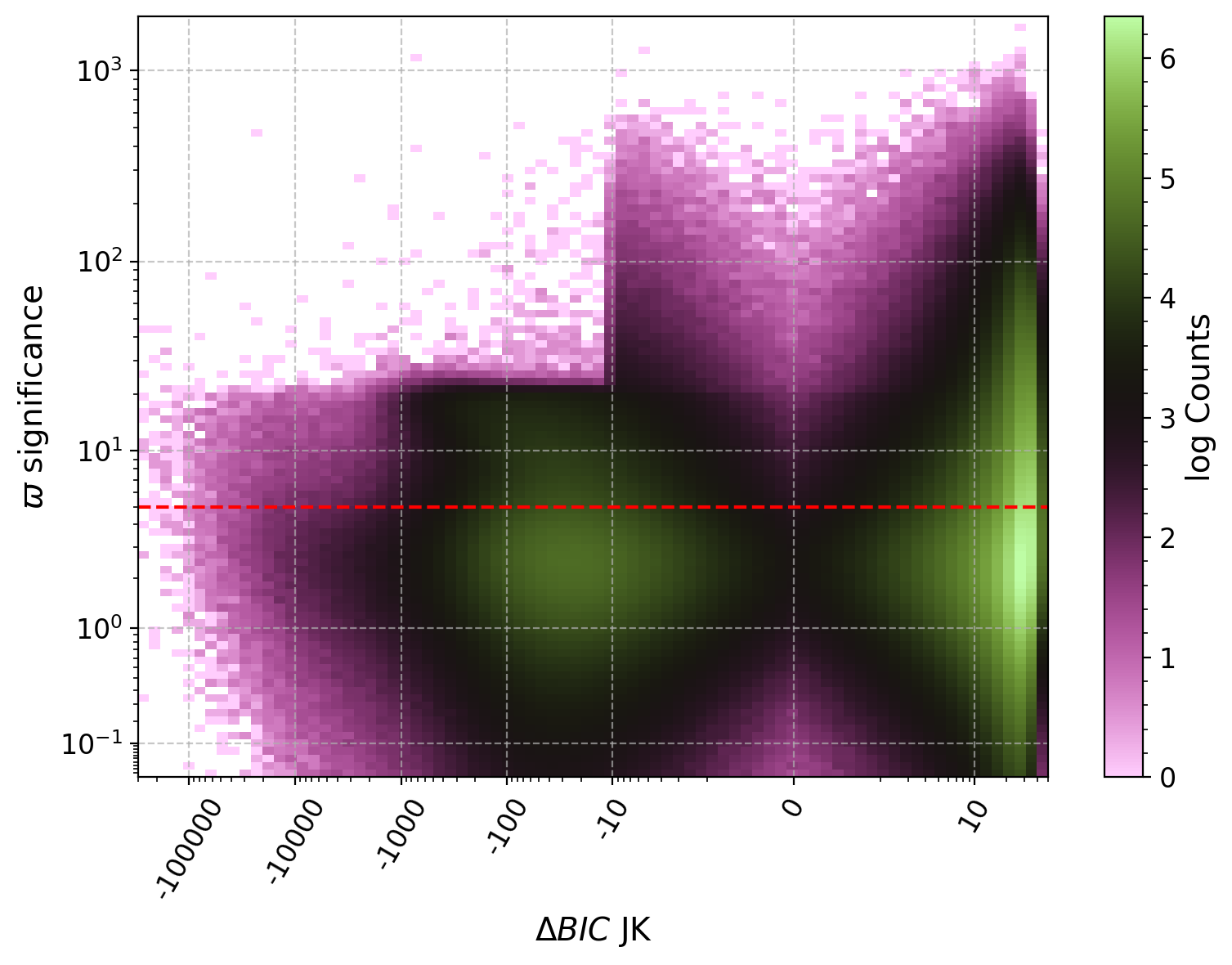} \includegraphics[width=0.5\textwidth]{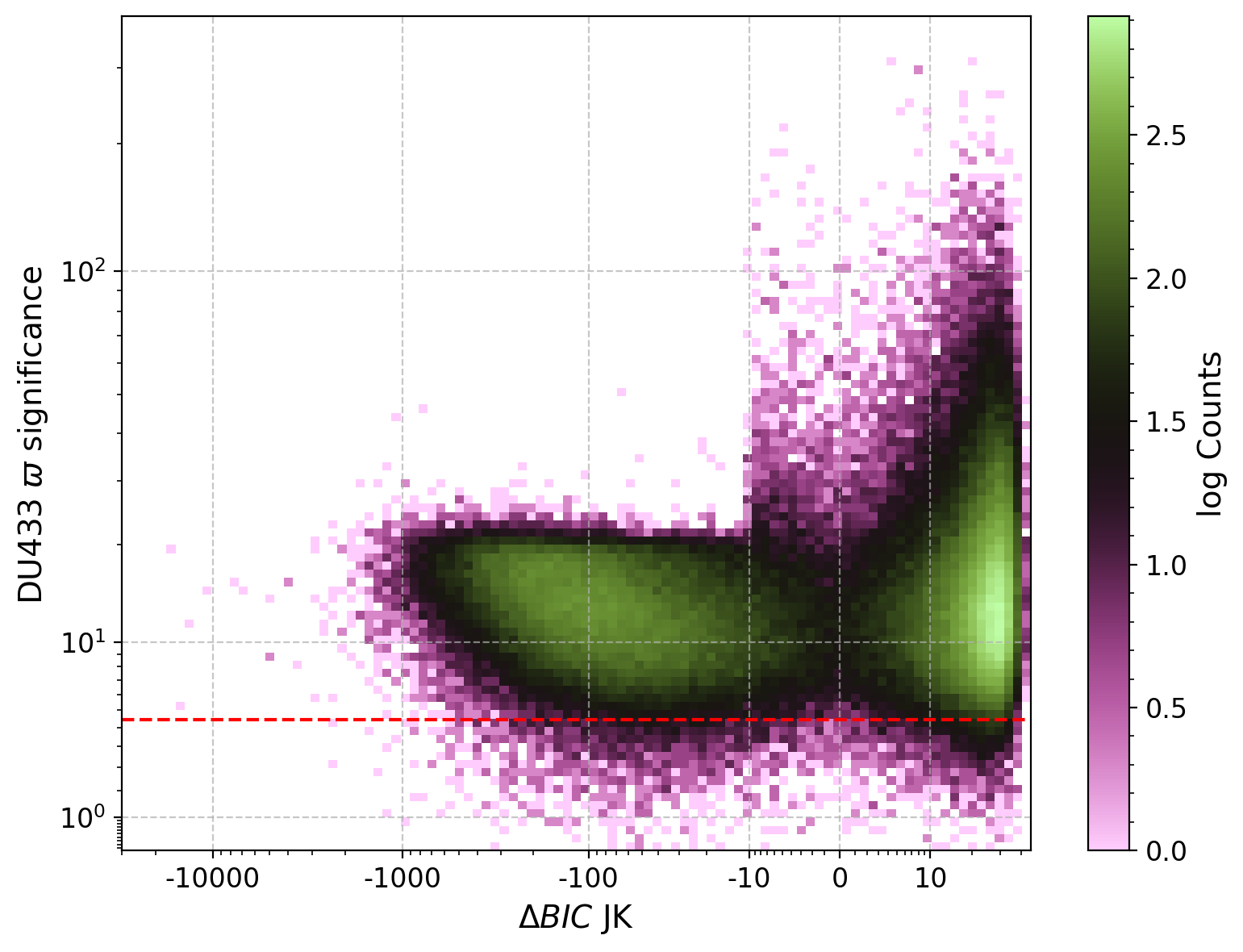}
     
\caption[]{
$\Delta$BIC between \jk\ and \linear\ solutions (when negative, the \jk\ solution is favoured over the \linear\ one) for rejected \linear\ solutions on the basis of the failed orbital-velocity condition (Appendix~\ref{sssec:cu4nss_resolved_physical_criteria}). \textit{Top panel}:   
    Illustration of the rejection of \jk\ pairs because of insufficient parallax significance. 
\textit{Bottom panel}:
Subset of the top panel with a solution in the \tbo{} table. 
\label{fig:misclassifiedJK}}
\end{figure}

\begin{figure}
    \centering
\includegraphics[width=0.5\textwidth]{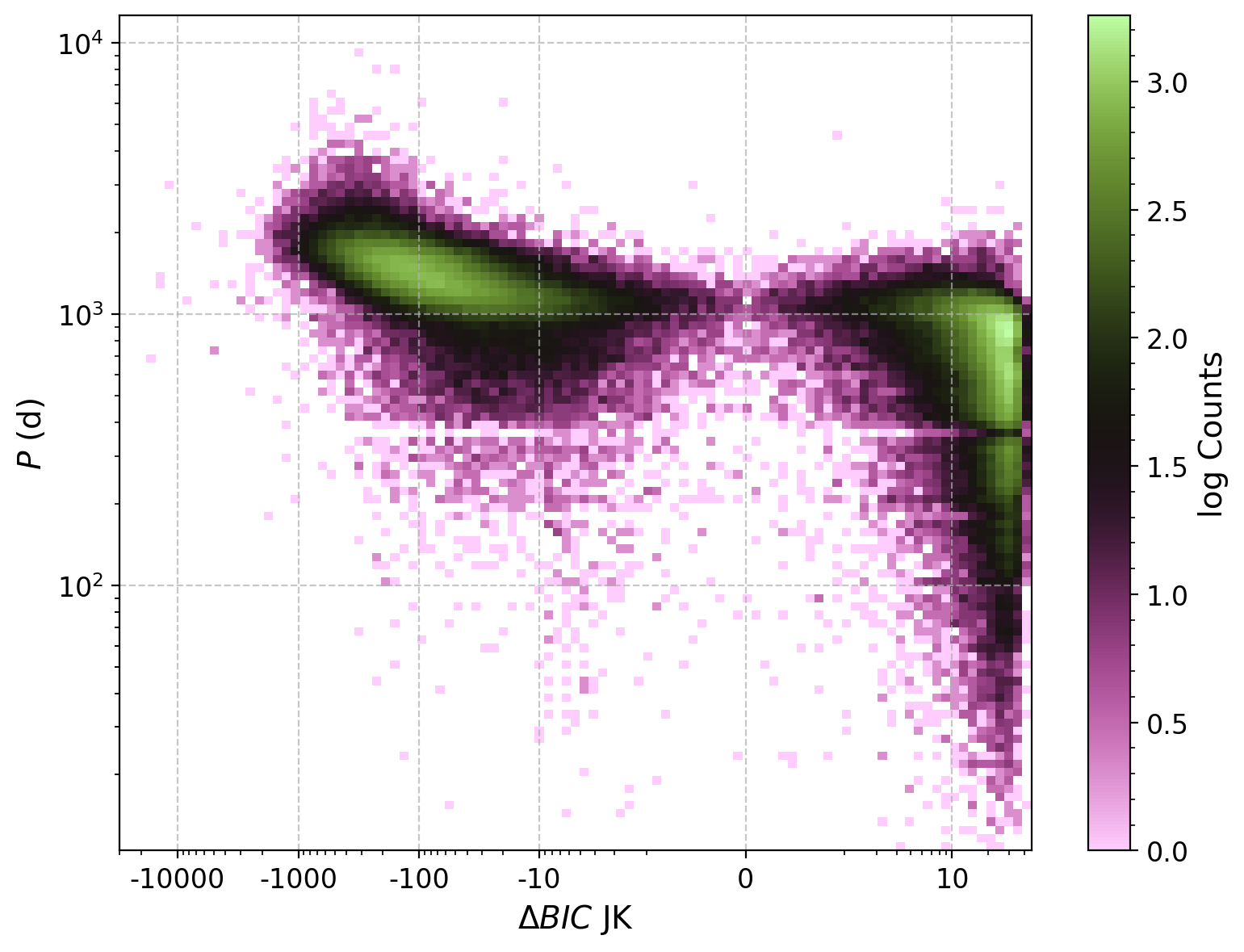}
    \caption{The orbital period -- \deltabic\ (\jk) plane for rejected \linear\ pairs with an entry in the \tbo{} table.}
\label{fig:rejected_jk_ac_period}
\end{figure}

\begin{figure*}[htbp]
\centering
\includegraphics[width=\textwidth]{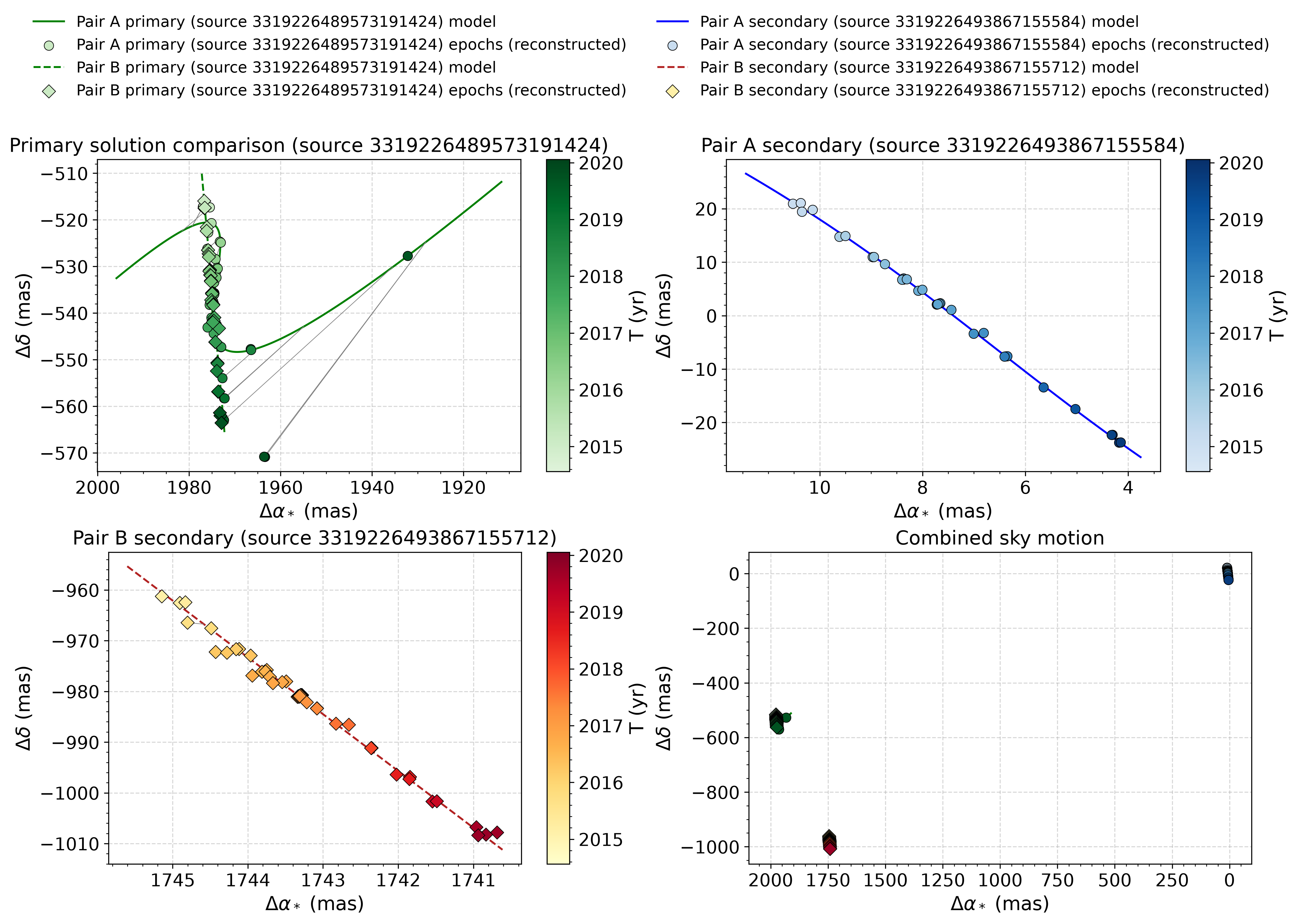}
\caption{Combined sky motion of two pairs (AB = 3319226489573191424 +
3319226493867155584 and AC = 3319226489573191424 + 3319226493867155712) and   sharing the same primary (A = 3319226489573191424): the pair AB is  classified as \djk\ (green and blue circles) whereas pair AC is classified as \fx\ (green and orange diamonds). The reason for these discrepant solutions is the low number of observations for the primary in pair AB (15) combined with different outlier rejections for A in  solutions AB and AC. The bottom right panel shows the full sky motion of ABC (with the parallactic motion subtracted, with origin located the close to component B).}
\label{fig:spurious_accel_triple_3319}
\end{figure*}

 \begin{figure}
\includegraphics[width=\linewidth]{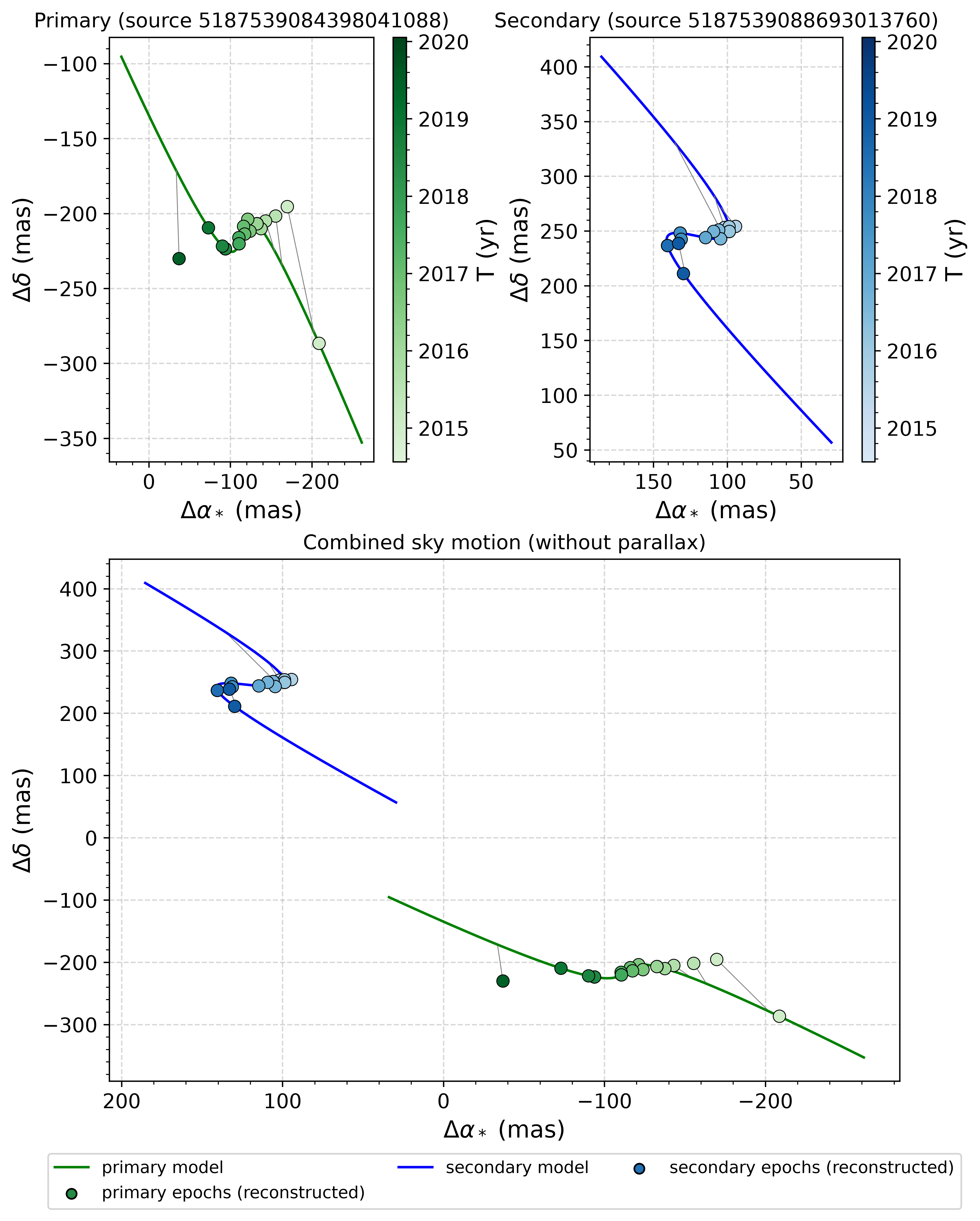}
    \caption[]{Residual sky motion of the two components of pairs seemingly subject to spurious accelerations. Outliers have been plotted as well. See text for details. Pair 5187539084398041088 + 5187539088693013760 (AB) where A is a \djk\ solution.
\label{fig:cu4nss_resolved_spurious_accel_5187}}
\end{figure}

\begin{figure}
\includegraphics[width=\linewidth]{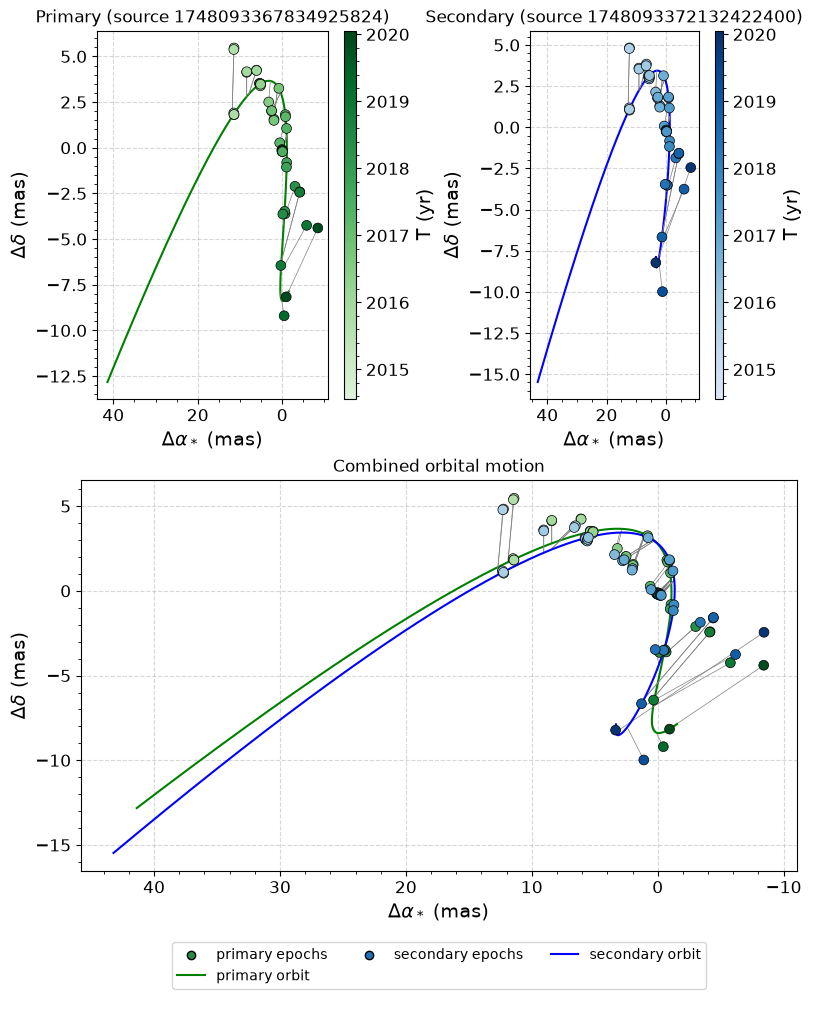}
 \caption[]{
The sky motion of pair 1748093367834925824 + 1748093372132422400, after subtraction of the parallactic motion and the proper motion. All epoch astrometric data points are plotted, including outliers. \textit{Top panels}: separately for primary (left) and secondary (right). \textit{Bottom panel}: the two components superimposed. The solutions are tagged as \jk\, even though the full data set hints at a linear or fixed solution. A fixed solution is actually adopted when component A is coupled with component C in pair AC, as shown in Fig.~\ref{fig:triplet_1748093367834925824_1748093372132422400_1748093440852292224}.
\label{fig:cu4nss_resolved_exactly_same_motion}}
\end{figure}
 
 \begin{figure*}
\includegraphics[width=0.33\linewidth]{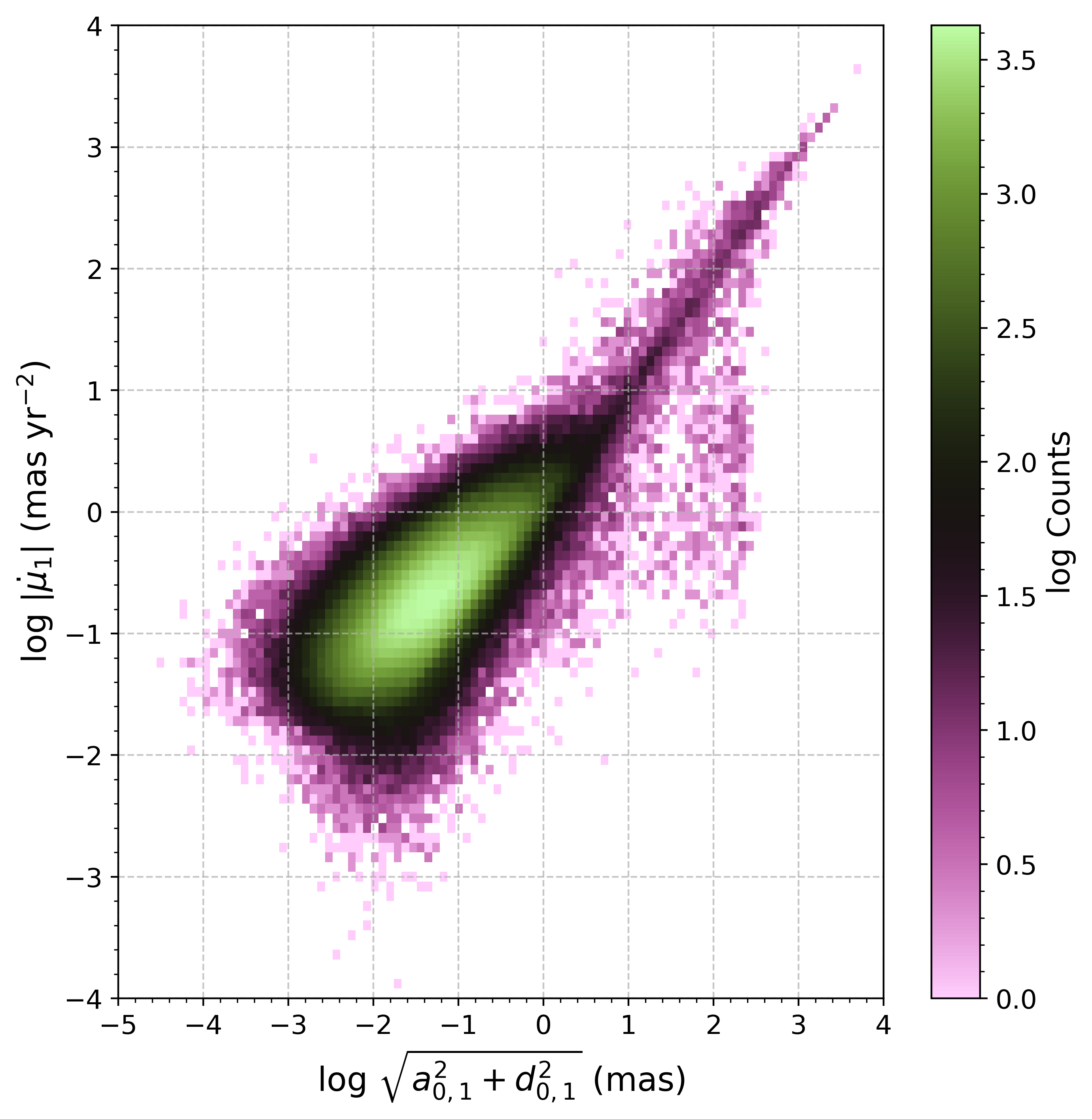}
\includegraphics[width=0.33\linewidth]{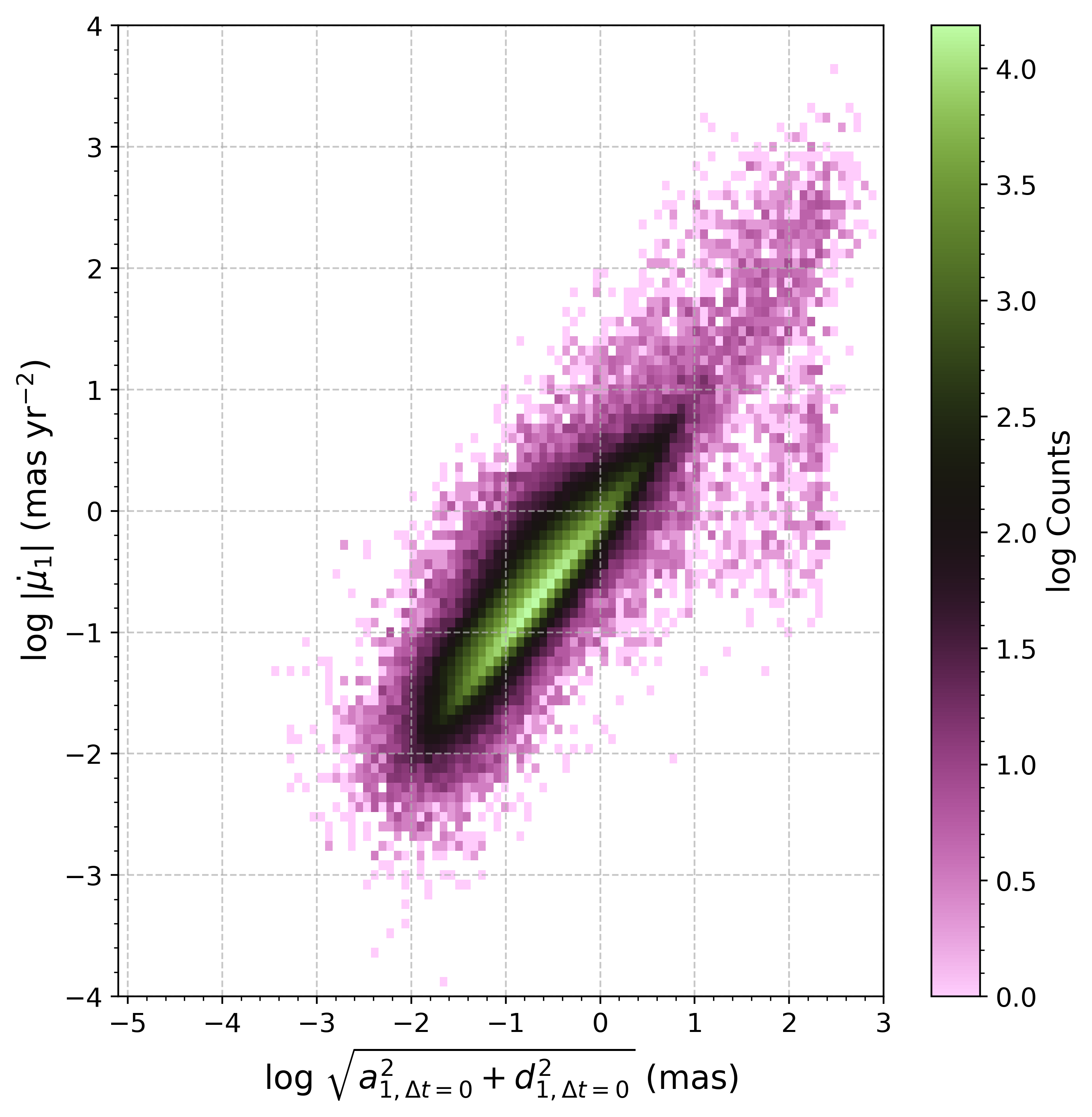}
\includegraphics[width=0.33\linewidth]{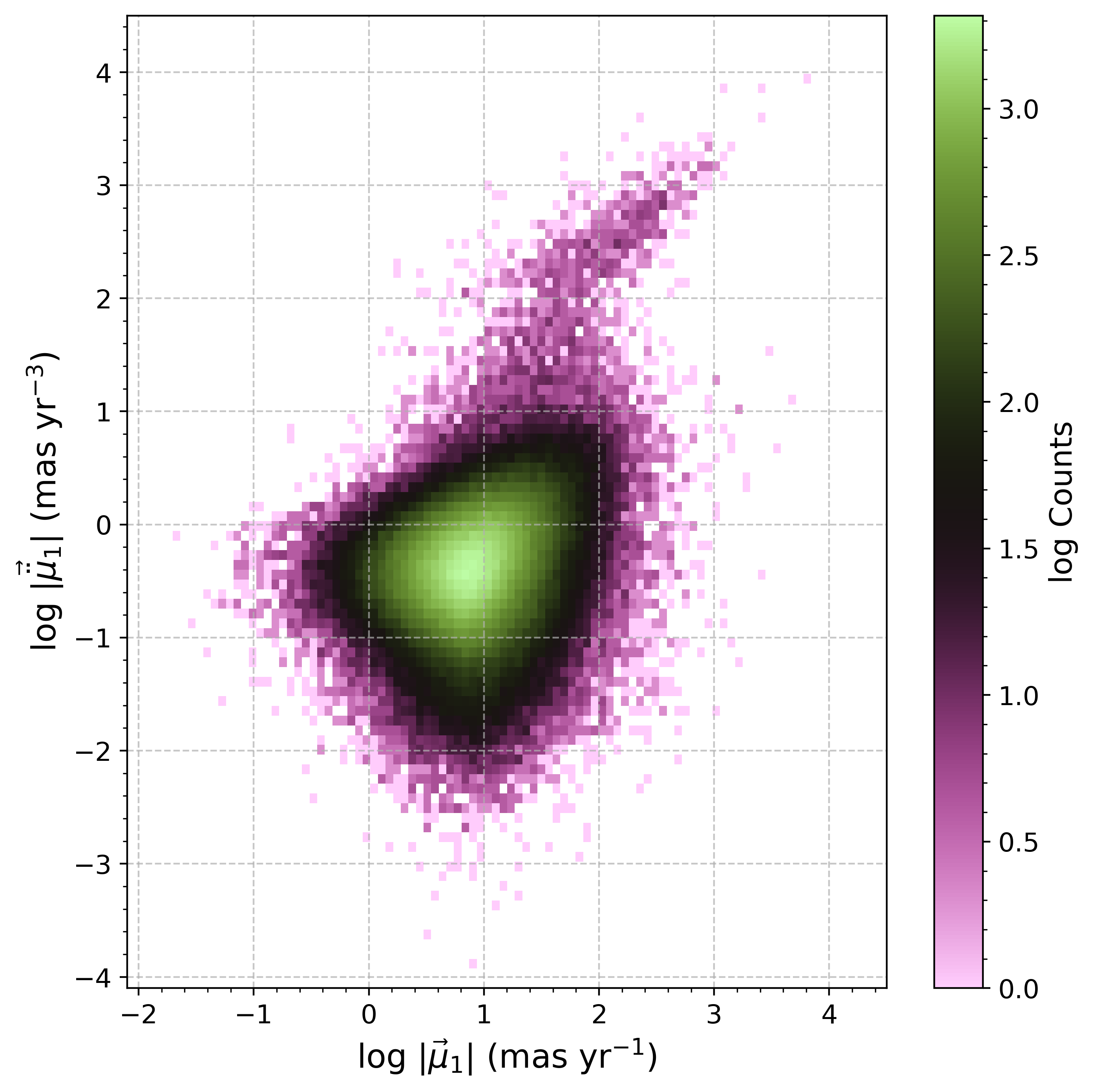}
\includegraphics[width=0.33\linewidth]{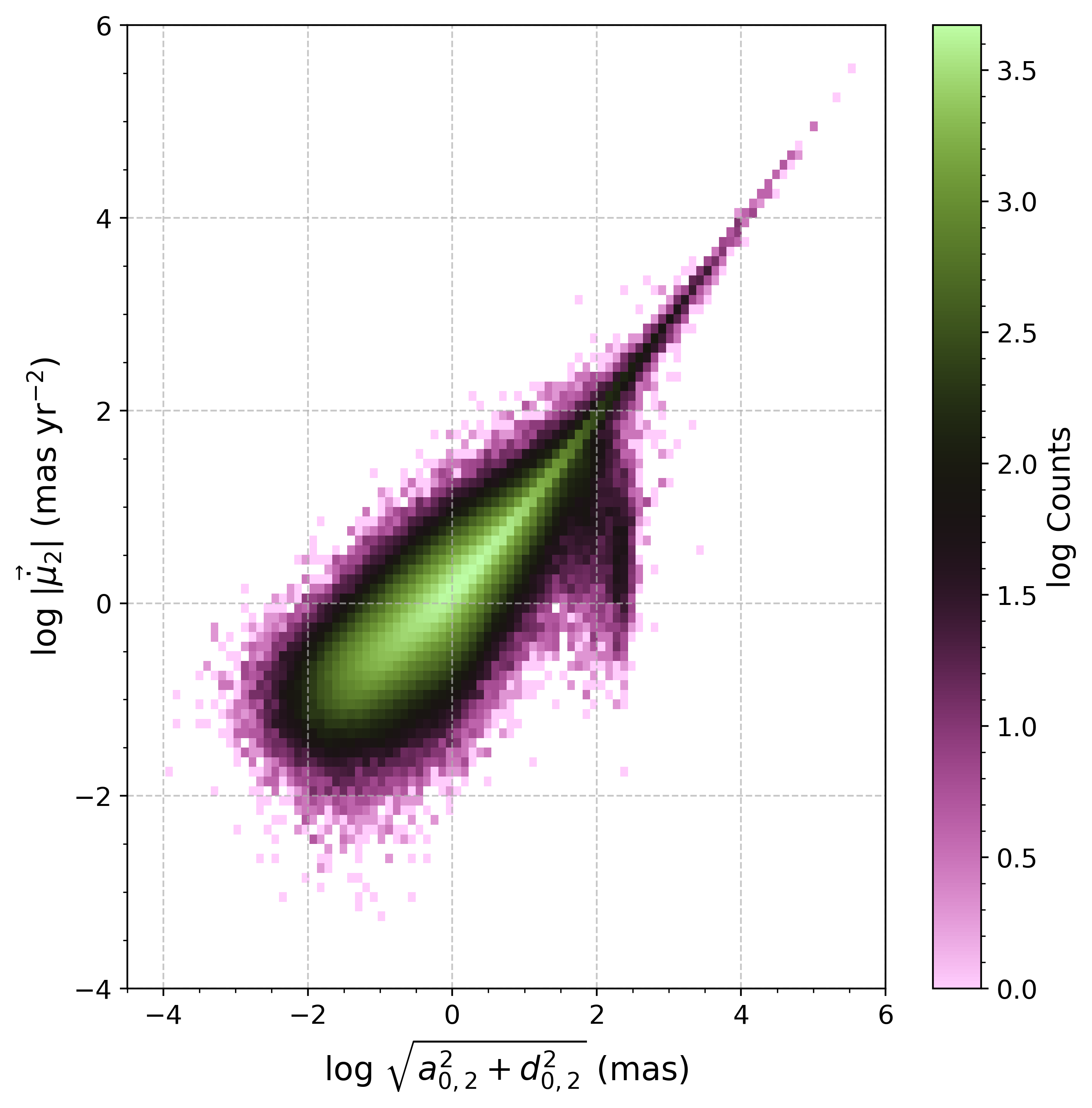}
\includegraphics[width=0.33\linewidth]{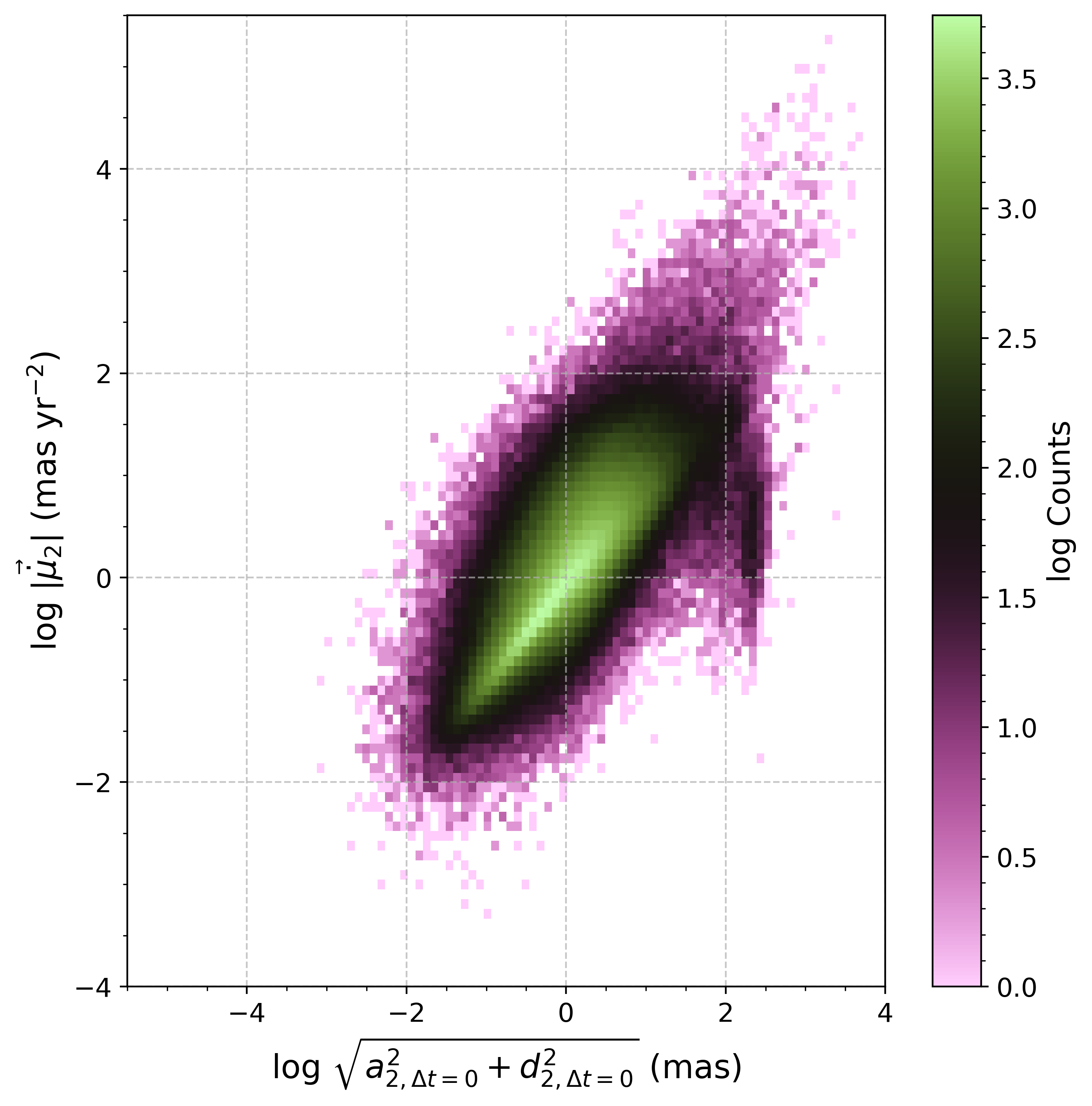}
\includegraphics[width=0.33\linewidth]{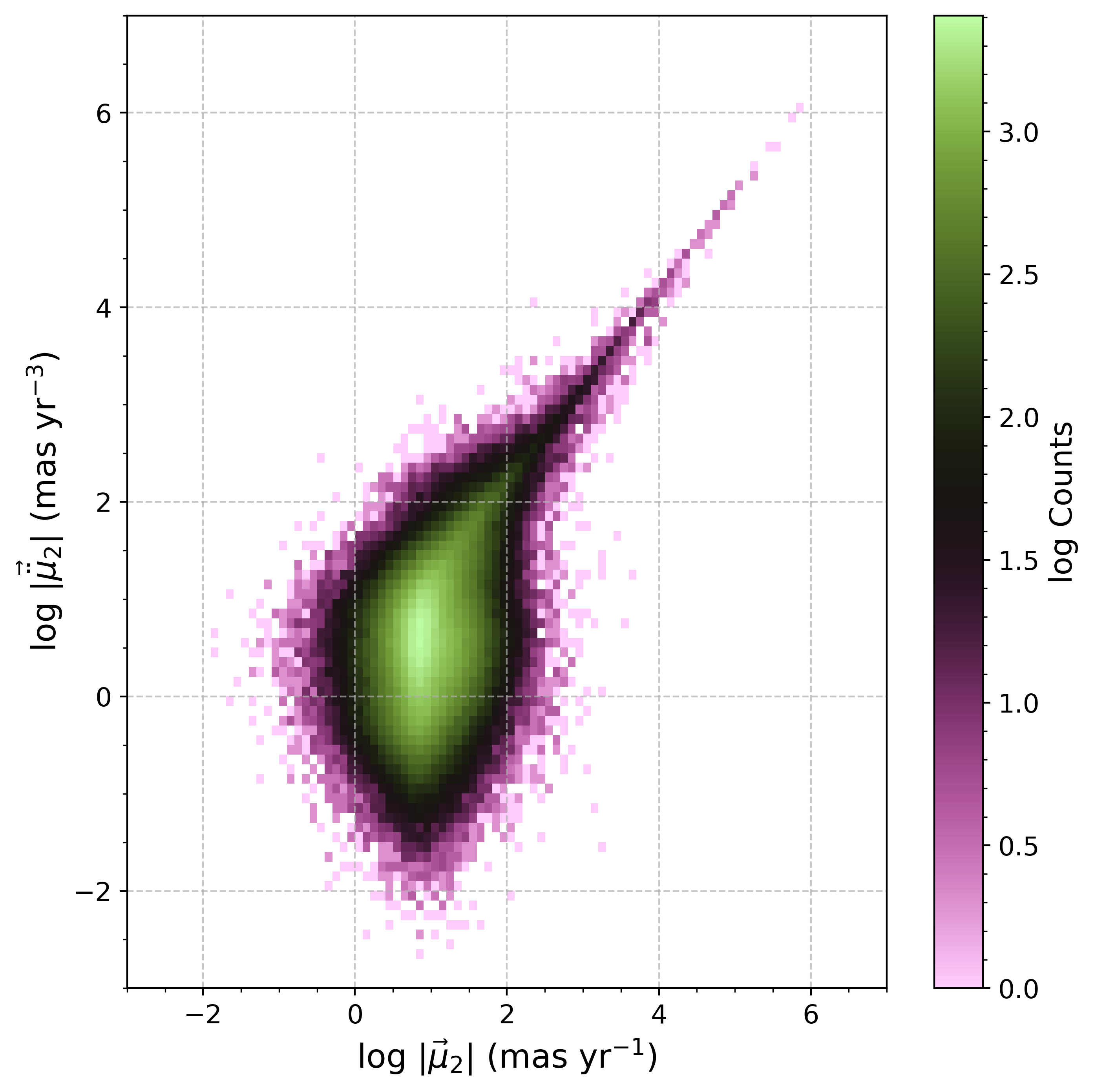}
\caption[]{Correlation between positional offsets (e.g., the root-mean-square of  \texttt{raOffsetPrimary} and \texttt{decOffsetPrimary}, the offset between the AGIS and ResolvedPair positions) and acceleration moduli (e.g., the root-mean-square of \texttt{raAccelerationPrimary} and \texttt{decAccelerationPrimary}) for the primary component in \da\ and \djk\ pairs (top left and top middle  panels) and same for the secondary component (Bottom left and bottom middle panels). 
The origin of the clump seen at $\sim500$~mas and 0.1 - 10 mas~yr$^{-2}$ in  the middle panels is unknown. The rightmost panels show the correlation between proper motion and jerk moduli for the primary and secondary components.
}
\label{fig:cu4nss_resolved_accel_offset_da_post_proc}
\end{figure*}

\subsection{\ac\ and \jk\ pairs misclassified as \linear}
\label{sect:misclassified_AC_JK}

As discussed in Sect.~\ref{sect:misclassified_FX}, the discrete threshold of 20 for the parallax significance deems a fraction of true \jk\ and \ac\ solutions as ineligible for model selection, even if their statistical quality is high. This can be seen by looking at the \deltabic\ value (\linear\ $-$ \jk) from the \texttt{delta\_bic\_not\_retained} field. This is further validated by a cross-match of the filtered-out \linear\ solutions with the \tbo{} table. The parallax significance as a function of the \deltabic\ (\jk) for the entire rejected sample and the cross-match can be seen in Fig.~\ref{fig:misclassifiedJK}.

The top panel shows that this criterion is unnecessarily severe, since many \jk\ solutions have a \deltabic\ much in their favour, especially with parallax significances between one and ten. The bottom panel confirms the presence of several valid solutions for parallax significances between 5 and 20. This is due to the criterion used in the classification of \texttt{Orbital} solutions in the \tbo{} table, which has a minimum of 5 and a maximum that depends on the orbital period (Sect.\,11.2.4.3.1 of the \gdr{4} documentation). 

Following the breadcrumbs, it is interesting to see what type of solutions from the \tbo{} table were classified as \linear\ solutions (and then rejected). Fig.~\ref{fig:rejected_jk_ac_period} shows the derived orbital period as a function of the same \deltabic\ (\jk), which shows an interesting split. The clump of solutions at \deltabic\ (\jk) $> 10$ are truly \linear\ solutions which are associated with mostly (short-period) eclipsing-binary or spectroscopic-binary solutions. These short-period variations are not captured by the acceleration or jerk terms by design, thus explaining their positive \deltabic\ value. Their filtering out could be due to the slight but significant alteration of the measured proper-motion by the unresolved binary, thus giving the impression of a massive system. Another explanation is that these systems are simply chance alignments involving an unresolved binary. 

As expected, the average orbital period for the astrometric (i.e., \texttt{Orbital}) solutions is what is actually caught by the measured acceleration and jerk values. As explained earlier, these were deemed ineligible in the model selection due to their insufficient parallax significance, and were thus classified and rejected as \linear\ solutions.

The situation is different for the pairs retained by the decision tree, whose comparison through the \deltabic\ formalism of Sect.~\ref{ssec:bic_formalism} illustrates the tension between the statistical and astrophysical selection criteria. All retained \jk\ pairs lie far from the \linear--\jk\ boundary, with \deltabic\ (\linear $-$ \jk) $> 10$ throughout and median values of ${\sim}\,3.0\times10^3$ below 50~au and ${\sim}\,76$--$102$ at wider separations. The converse is not true: $74\%$, $70\%$, and $68\%$ of the retained \linear\ pairs below 50~au, between 50 and 500~au, and beyond 500~au, respectively, have \deltabic\ (\jk $-$ \linear) $> 10$, while $16.9\%$, $19.4\%$, and $22.3\%$ have a negative value in the same bins. Taken at face value, this would imply that a jerk model fits the majority of the \linear\ class substantially better. However, \deltabic\ was deliberately not adopted as the sole decision criterion, precisely because it yields an implausibly large number of \jk\ solutions at the wide separations where so many of these pairs reside --- an indication that the assumptions underlying the BIC comparison are not fully satisfied here. The final selection therefore rests on the astrophysical criteria of parallax significance and of the significance of the fitted acceleration or jerk vectors. The retained \jk\ pairs are unambiguous in this respect, as they all satisfy both criteria. To identify genuinely misclassified jerk solutions among the \linear\ pairs, neither criterion suffices alone: as shown in the bottom panel of Fig.~\ref{fig:misclassifiedJK}, requiring a parallax significance larger than 10 in combination with a large \deltabic\ isolates the population of misclassified solutions, parallax significances between 10 and 20 being edge cases that nevertheless appear reliable, as verified by the cross-match with the \tbo{} solutions.

\subsection{Spurious \ac\ or \jk\ solutions}
\label{sect:spurious_accelerations}

Another family of artifacts involves spurious accelerations, which most often affect the secondary component of a pair. Two examples are shown in Figs.~\ref{fig:spurious_accel_triple_3319} and \ref{fig:cu4nss_resolved_spurious_accel_5187}, 
for pairs 3319226489573191424 +
3319226493867155584  and 5187539084398041088 + 5187539088693013760, respectively. The jerk motion has a high significance ($\sim$10) in the primary component of both pairs, but the secondary-component jerk significance is not large enough (2 at most) to deserve consideration. The noteworthy feature regarding these two pairs is the fact that the sky motion of the primary component seems to be linear, except that a limited number of data points at each edge of the time span forces the solution to be of the \djk\ type. The issue at stake here is clearly the one of the outlier selection and rejection. In this context, one should stress that a bug in the data transfer has resulted in the absence of outlier information for \djk\ and \da\ solutions in the epoch data files, as reported in the `known issues' page.\footnote{It may be found at \url{https://www.cosmos.esa.int/web/gaia/dr4-known-issues#NSSMissingEpochFlags}.} The outlier selection is especially critical when the number of data points is small (i.e., $< 20$), as is the case for the pair 3319226489573191424
(A) + 3319226493867155584 (B) (as well as for 5187539084398041088 + 5187539088693013760 in Fig.~\ref{fig:cu4nss_resolved_spurious_accel_5187}). 
Depending on which data points are considered to be outliers, the solution may switch from \linear\ (or \fx) to \djk, as illustrated in the top left panel of Fig.~\ref{fig:spurious_accel_triple_3319} for the pair 3319226489573191424 (A) +
3319226493867155584 (B) having a separation of about 2~arcsec. In this AB pair, component A has been flagged as \djk, as the result of 3 data points at the end of the time span, but 4 others would rather flag the solution as \linear\ (or \fx). The fact that it is the latter option which is the correct one is clearly given by the fact that component A is involved in the other pair
3319226489573191424 (A) + 3319226493867155712 (C), with C only 500~mas away from A, and the AC pair is tagged as \fx\ (left panels of Fig.~\ref{fig:spurious_accel_triple_3319}). The proper motion of A is not consistent between the two solutions (AB and AC), which disqualifies the \djk\ solution. 
The linear motion of the AB pair in the top left panel of Fig.~\ref{fig:spurious_accel_triple_3319} is nevertheless compatible with the proper motion of the \fx\ AC pair, as may be seen by comparing all panels of Fig.~\ref{fig:spurious_accel_triple_3319}.

An even more spectacular situation  is encountered for the pair  1748093367834925824 + 1748093372132422400 (AB) which forms a triplet  (Fig.~\ref{fig:triplet_1748093367834925824_1748093372132422400_1748093440852292224}) with 1748093367834925824 + 1748093440852292224 (AC) and 
1748093372132422400 + 1748093440852292224 (BC).
In this case, the AB pair has been classified as a double \djk\ solution, but with exactly the same motion for the two components (Fig.~\ref{fig:cu4nss_resolved_exactly_same_motion})! The residual sky motion on Fig.~\ref{fig:cu4nss_resolved_exactly_same_motion} reveals the superposition of a jerk motion with a linear motion. The solution to this apparent puzzle lies in the outlier selection, which for the AB pair kept only those data points leading to a jerk solution whereas the AC pair led to a \fx\ solution, which seems more realistic even for pair AB (Fig.~\ref{fig:triplet_1748093367834925824_1748093372132422400_1748093440852292224}). This case reveals a situation where a triplet could result in incompatible pair solutions, probably when one component (here B) could impose a type of solution (here \jk) on its companion (A) due to insufficiently-controlled outlier rejection. This was the  case as well 
for the pair 5187539084398041088
+ 5187539088693013760 (Fig.~\ref{fig:cu4nss_resolved_spurious_accel_5187}), where the \djk\ solution imposed by the primary component has forced a similar model to be applied to the secondary component. And because of the relatively small number of data points ($< 20$) kept after the removal of outliers, the solution is not very robust: the acceleration and jerk parameters are large, but so are their errors.   
This artifact adds to the 
expected larger gravitational pull of the primary component on the secondary (since the latter is also generally less massive than the primary) to account for the fact that accelerations associated with the secondary component are larger than those associated with the primary 
(Fig.~\ref{fig:cu4nss_resolved_accel_offset_da_post_proc}).

\subsection{Solutions with large physical accelerations}
\label{sect:large_physical_accelerations}

Among the post-processed solutions, a small number exhibit very large physical accelerations, with $|\dot{\mu}|/\varpi$ approaching the upper post-processing limit of 10~au~yr$^{-2}$ (see Sect.~11.4.3.6 of the \gdr{4} documentation  and Fig.~11.25 therein). Most of them are spurious, and are associated with the misclassified \ac/\jk\ solutions discussed in Sect.~\ref{sect:misclassified_AC_JK}. However, a few involve massive systems where such accelerations are physically plausible; these systems are potentially interesting, as discussed in Sect.~\ref{sec:higher_mult}.

\subsection{Missing bright pairs}

As indicated in Sect.~11.4.3.2 of the documentation \citep{2026gdr4.reptE..11A}, due to a defective filter in the CCD-binning process,
273 bright pairs (with $G_1 < 7$) are missing from the archive \rp{} table. They are listed in Appendix~\ref{sec:appendix_missing_bright_pairs}. Their orbital solutions, when available, are described in \cite{DR4-DPACP-234} and listed in the \texttt{gaiadr4.resolved\_pair\_orbit} table that can be found in the \gaia archive, in the \texttt{Performance verification} section.

\subsection{Correlated parameters: positions, proper motions and accelerations}
\label{sec:correlations_offsets_accelerations}

To illustrate the issue of the correlation between the positional offset and the acceleration (Eq.~\ref{equ:resolved_reference_position}) discussed in Sect.~\ref{sec:astrometric_models},  Fig.~\ref{fig:cu4nss_resolved_accel_offset_da_post_proc} shows the moduli of the acceleration as a function of the positional-offset, before (left panels) and after (middle panels) correcting for the correlation using Eq.~\ref{equ:resolved_reference_position}, separately for the primary and secondary components (top and bottom row, respectively). The rightmost panels present a similar correlation linking proper motion and jerk. While correction from the measured offset to the true offset does not change the extent of the correlation, it concretely shows the minute extent of the true positional offset (with the exception of $\sim0.1\%$ of \da\ and \dj\ pairs). This is particularly the case for the secondary, and ensures that the user can trust the published positions. 

As mentioned in Sect.\,\ref{sec:astrometric_models}, the published proper motion is \textit{not} the one at $\Delta t=0$, and therefore Fig.\,\ref{fig:cu4nss_resolved_accel_offset_da_post_proc} demonstrates that the user must be conscious of the strong correlation between the published proper motion and jerk values.

\section{Validation}
\label{sect:validation}

\begin{figure}
    \centering
\includegraphics[width=0.95\linewidth]{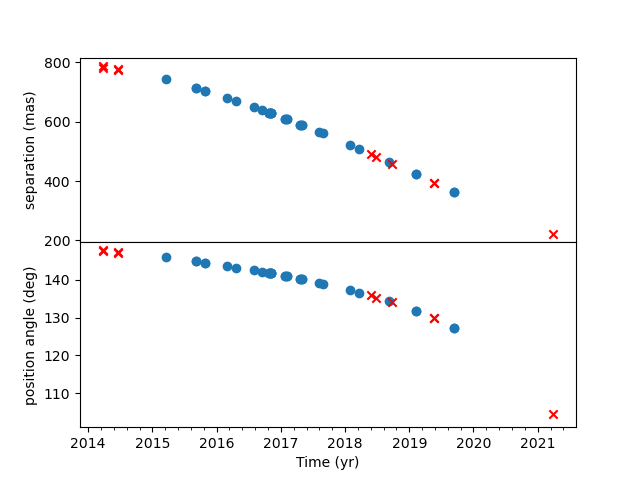}
    \caption{
    Position angle and separation as a function of time for the pair 4373199682920934784 + 4373199682920934912 (= HD~158614 = WDS~17304-0104). Data from ground speckle observations from \cite{Tokovinin2024} are displayed as red crosses.
    }
\label{fig:HD158614}
\end{figure}

This section is devoted to the comparison of the results published in the \rp{} table with internal data sets, such as the \tbo{} and \texttt{nss\_resolved\_pair\_orbit} tables. External ground-based speckle observations are additionally used to validate the published positions (Sect.~\ref{ssec:speckle_positions}); their use to confirm the hierarchical nature of \da/\djk\ candidates is deferred to Sect.~\ref{Sect:ground-based_confirmation}.

\subsection{Positions against ground-based speckle data}
\label{ssec:speckle_positions}

A first very basic test consists in comparing the separation and positional angle 
($\rho, \theta$) of \gaia resolved pairs with ground-based  speckle observations from, e.g., \cite{Tokovinin2024,Tokovinin2026} as done in Fig.~\ref{fig:HD158614} for
the pair 4373199682920934784 + 4373199682920934912 (=
HD 158614 = WDS 17304-0104), having a period of 46.5 ~yr
according to \cite{Mason2023}.

\subsection{Comparison with resolved-pair orbital solutions}

This section does not really involve external data to Gaia, but rather uses results from the more accurate Keplerian fit of 480 resolved pairs as presented in table \texttt{resolved\_pair\_orbit} to evaluate the quality of selected quantities (parallax, fractional mass ratio, barycentric proper motion, solution type as a function of orbital period) from the \rp{} table.

The first validation test involves the distribution of the fractional mass ratio $\kappa = M_2/(M_1 +
M_2)$ derived from \texttt{fractional\_mass\_from\_acceleration} for \ac\ or \jk\ solutions ($\kappa_{\dot{\mu}}$). 
For the sake of clarity, we repeat here (from Sect.~11.4.3.5 of the documentation) that $\kappa$ of a resolved pair only makes sense under the assumption that the observed acceleration or jerk terms are associated with the relative motion of the pair components.
Equation~(11.30) of the \gdr{4} documentation, involving $\kappa$ and the centre-of-mass properties, indeed assumes that the motion of both components of the pair is dominated by the resolved-pair orbital motion. When this assumption is satisfied, the value of $\kappa$ can be derived from acceleration or jerk quantities from the relations

\begin{eqnarray}
\label{equ:cu4nss_resolved_kappa_accel}
\kappa_{\dot\mu} = -\frac{|\dot{\mu}_1|}{\left(\frac{\partial^2\mathbf{\rho}}{\partial t^2}\right)}  = 
\left(\frac{\dot\mu_{\alpha *,1}^2 + \dot\mu_{\delta,1}^2} { (\dot{\mu}_{\alpha *,2}-\dot{\mu}_{\alpha *,1})^2 +(\dot{\mu}_{\delta ,2}-\dot{\mu}_{\delta ,1})^2 }\right)^\frac{1}{2}, &  \\ \nonumber \\
\label{equ:cu4nss_resolved_kappa_jerk}
\kappa_{\ddot\mu}=-\frac{|\ddot{\mu}_1|}{\left(\frac{\partial^3\mathbf{\rho}}{\partial t^3}\right)}  = 
\left(\frac{\ddot\mu_{\alpha *,1}^2 + \ddot\mu_{\delta,1}^2} { (\ddot{\mu}_{\alpha *,2}-\ddot{\mu}_{\alpha *,1})^2 +(\ddot{\mu}_{\delta ,2}-\ddot{\mu}_{\delta ,1})^2 }\right)^\frac{1}{2},    & 
\end{eqnarray}
where $|\dot{\mu_1}|$ and $|\ddot\mu_1|$ are the moduli of the primary acceleration and jerk vectors, and $\rho$ is the separation between the two components. 

The first test compares in the top right panel of Fig.~\ref{fig:cu4nss_resolved_kappa_djk} the fractional mass ratio $q/(1+q)$ derived from the \texttt{resolved\_pair\_orbit} table to $\kappa_{\dot{\mu}}$ (\texttt{fractional\_mass\_from\_acceleration}) for \ac\ or \jk\ solutions as derived from Eq.~\ref{equ:cu4nss_resolved_kappa_accel} using data from the \rp{} table.
It may be concluded that the agreement is quite good. It also reveals that there is a strong selection bias in favour of systems with equal-mass components.

The bottom right panel of Fig.~\ref{fig:cu4nss_resolved_kappa_djk} shows that the fractional mass ratios derived from the jerk term $\kappa_{\ddot{\mu}}$ are on the contrary much more spread out, indicating that the jerk term is not always as significant as is the acceleration term for \ac\ solutions: they are numerous at small values (i.e., small secondary masses), but are not well correlated with $\kappa_{\dot{\mu}}$, and are therefore of dubious interest. In the presence of an insignificant jerk term, the value of $\kappa_{\ddot{\mu}}$ will tend to go to either zero or unity, depending on which component has the insignificant jerk term, as it may be seen from Eq.~\ref{equ:cu4nss_resolved_kappa_jerk}.
The top left panel of Fig.~\ref{fig:cu4nss_resolved_kappa_djk} now compares $\kappa_{\dot{\mu}}$ and $\kappa_{\ddot{\mu}}$ with each other for those \jk\ pairs with an entry in table \texttt{resolved\_pair\_orbit}, and the correlation is generally good, with the exception of a few pairs with $\kappa_{\ddot{\mu}}$ values exceeding unity. These four pairs should be looked at on a case by case basis to identify the cause of this deviation beyond the mathematically-accepted range. 
 Finally, the bottom left panel of Fig.~\ref{fig:cu4nss_resolved_kappa_djk} performs the same comparison between $\kappa_{\dot{\mu}}$ and $\kappa_{\ddot{\mu}}$ as in the top left panel but for \djk\ solutions for which $\kappa$ should be meaningless since, per construction, the fractional mass ratio is only valid for gravitationally-bound resolved pairs, which \djk\ solutions not necessarily are. 
Thus, for \da\ or \djk\ solutions, there are, as expected, many unphysical $\kappa$ values beyond unity, but the mode of the distribution lies at zero, with a second peak around unity. This is expected since, in \da\ or \djk\ solutions, acceleration (or jerk) moduli are often null for one or the other component of the pair (by definition of the 'diverse' moniker), resulting in  
$\kappa$ being either null or unity according to Eqs.~\ref{equ:cu4nss_resolved_kappa_accel} or \ref{equ:cu4nss_resolved_kappa_jerk}.

\begin{figure}
\centering
\includegraphics[width=\linewidth]{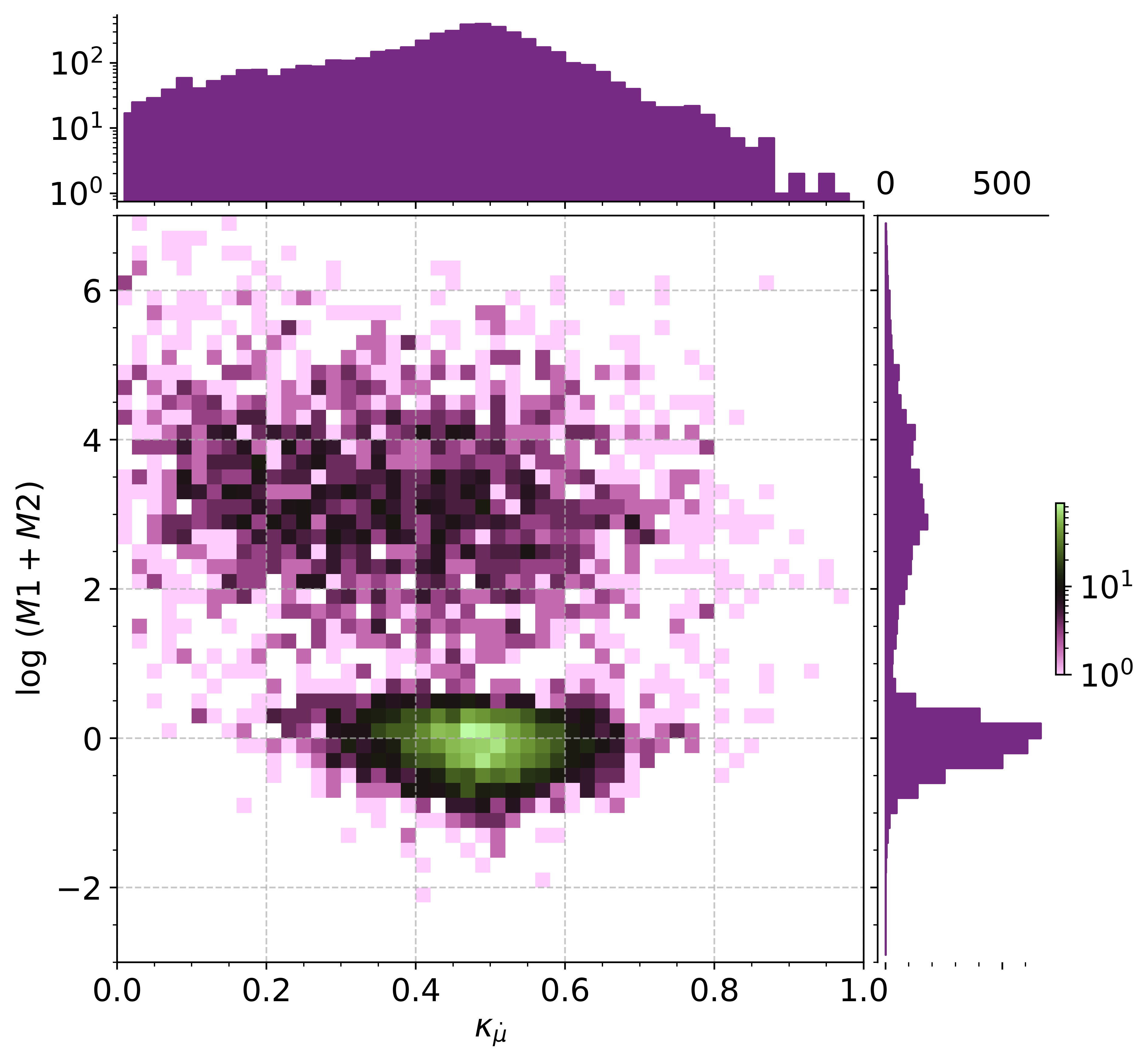}
\caption{Total mass $\log(M_1+M_2)$ derived from the acceleration term versus the fractional mass $\kappa_{\dot\mu}$ for the 4\,932 post-processed \ac\ solutions, with marginal distributions. The bulk of the population clusters at ordinary stellar masses around $\kappa_{\dot\mu} \simeq 0.5$; the high-mass tail (1\,833 pairs above 100~$M_\odot$) is dominated by \da-like configurations misclassified as \ac, for which the inferred masses should be regarded as upper limits.}
\label{fig:kappa_total_mass}
\end{figure}

\begin{figure}
\includegraphics[width=0.45\linewidth]{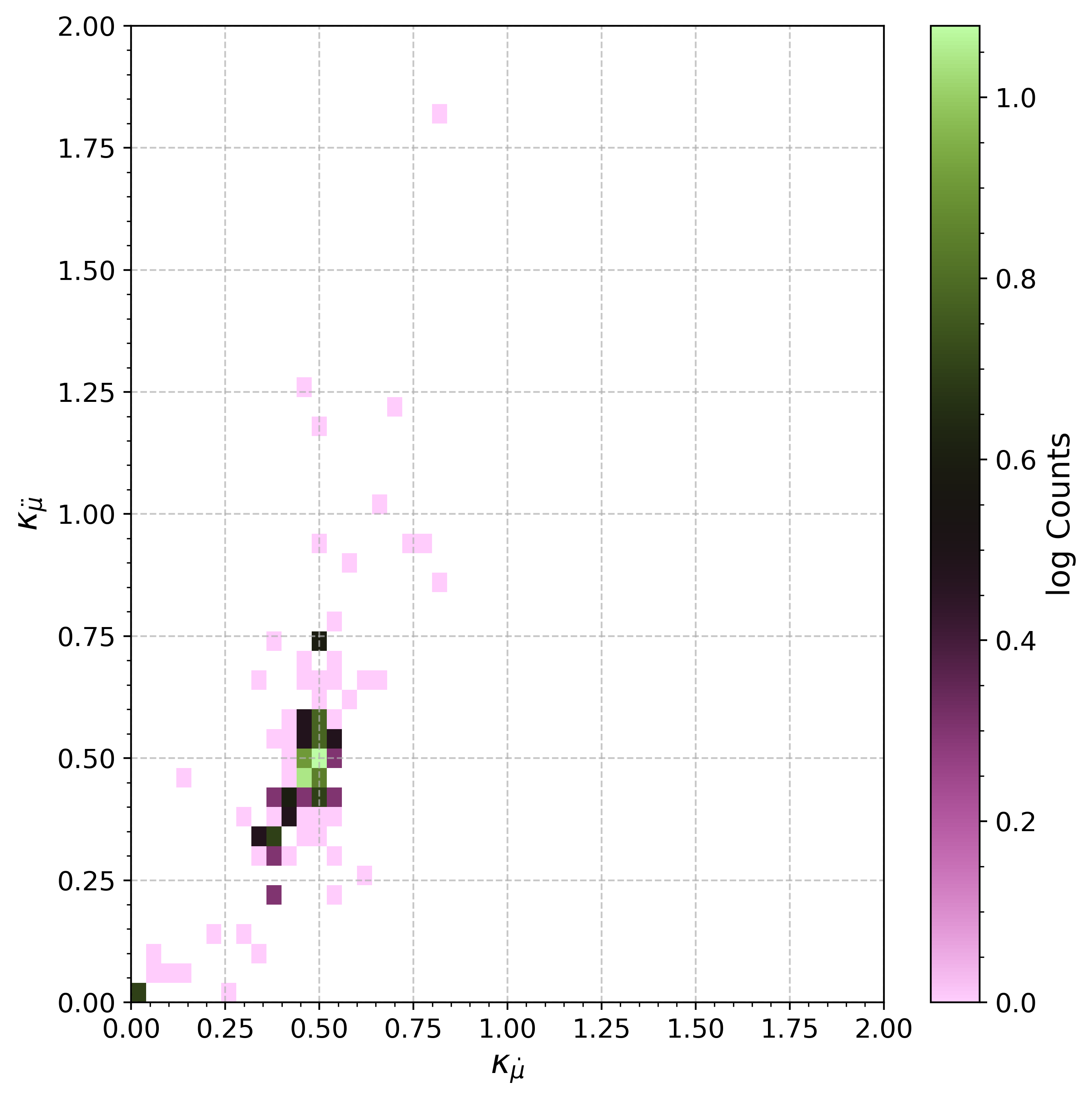}
\includegraphics[width=0.45\linewidth]{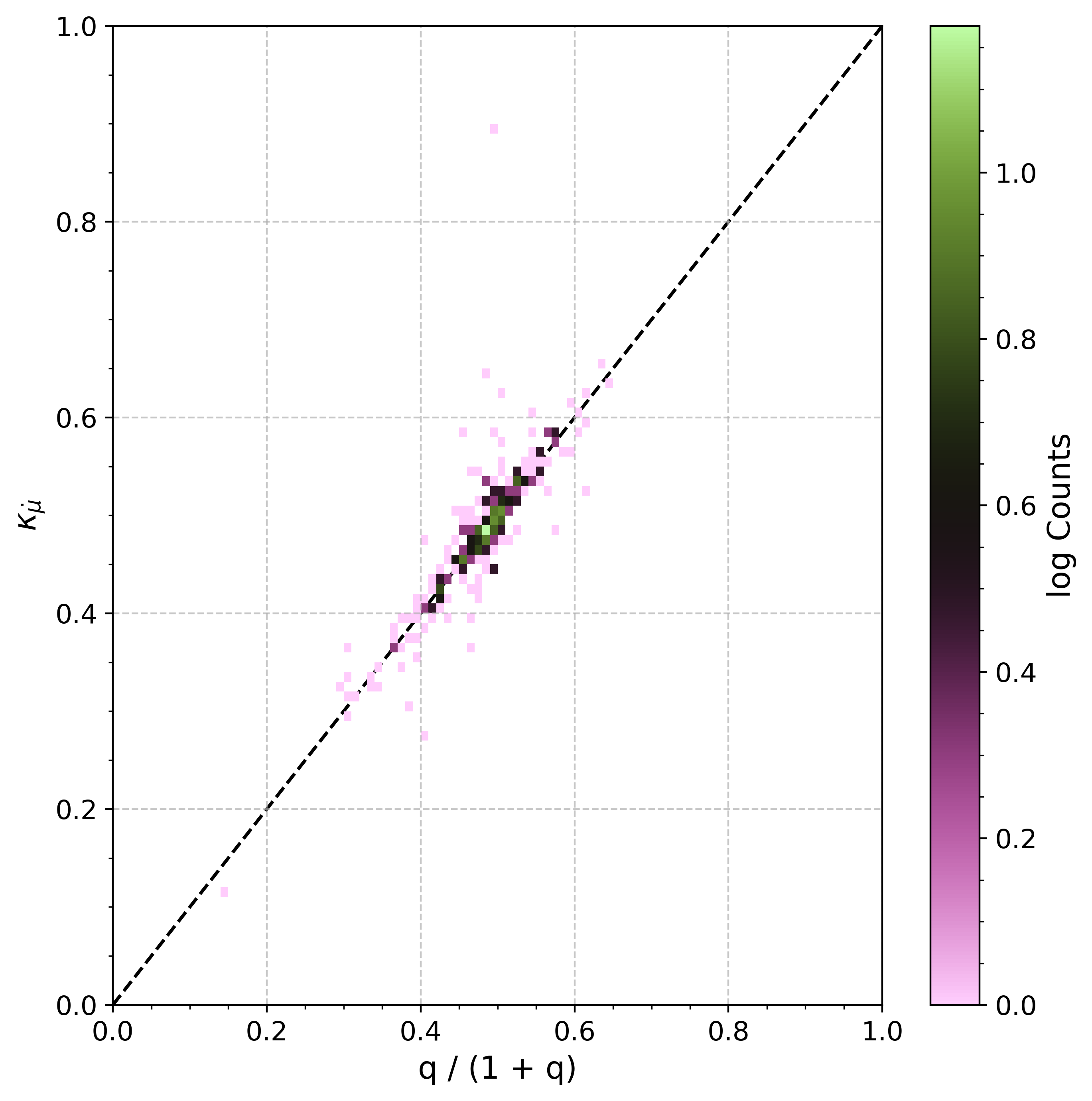}\\
\includegraphics[width=0.47\linewidth]{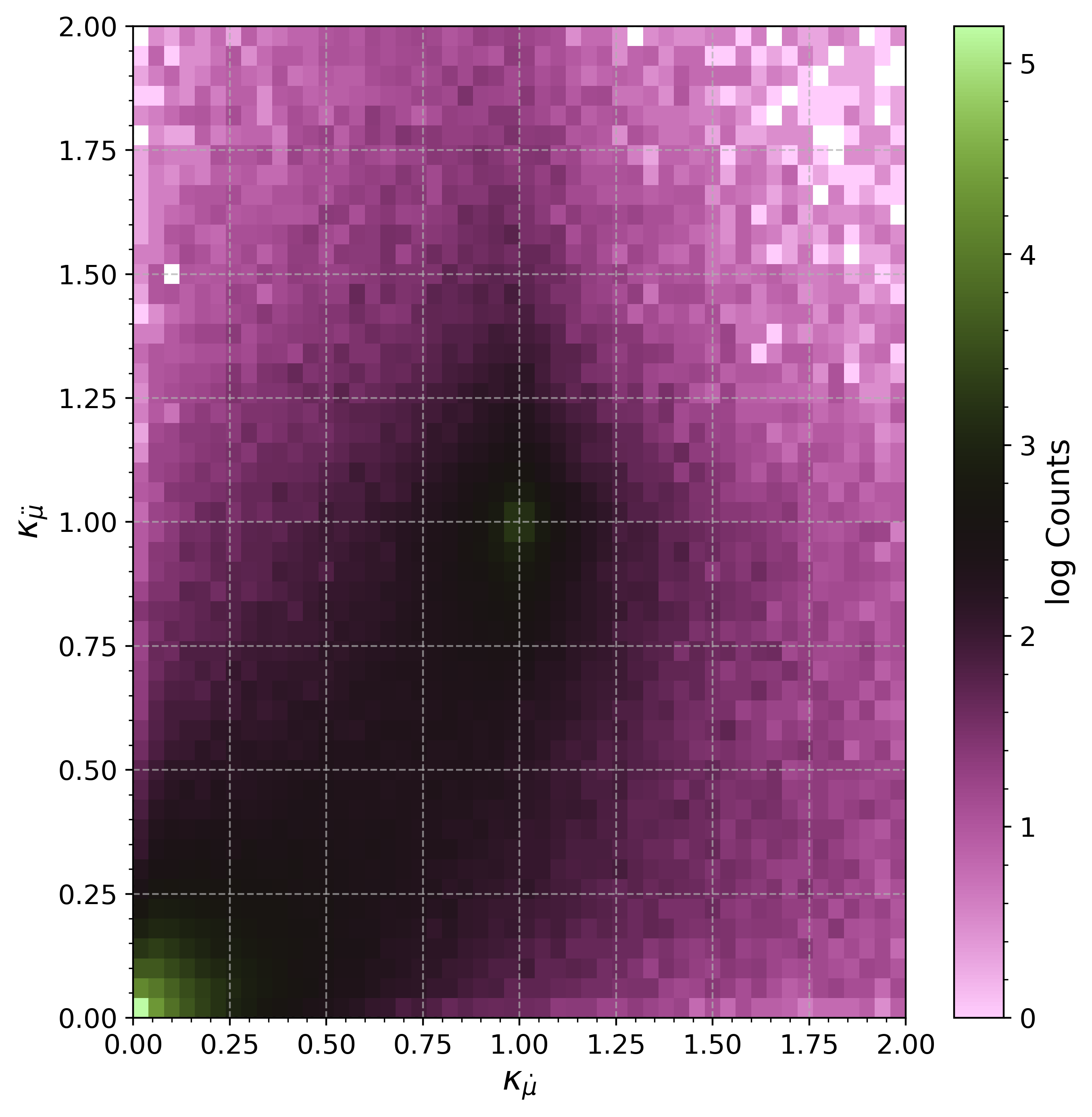}
\includegraphics[width=0.45\linewidth]{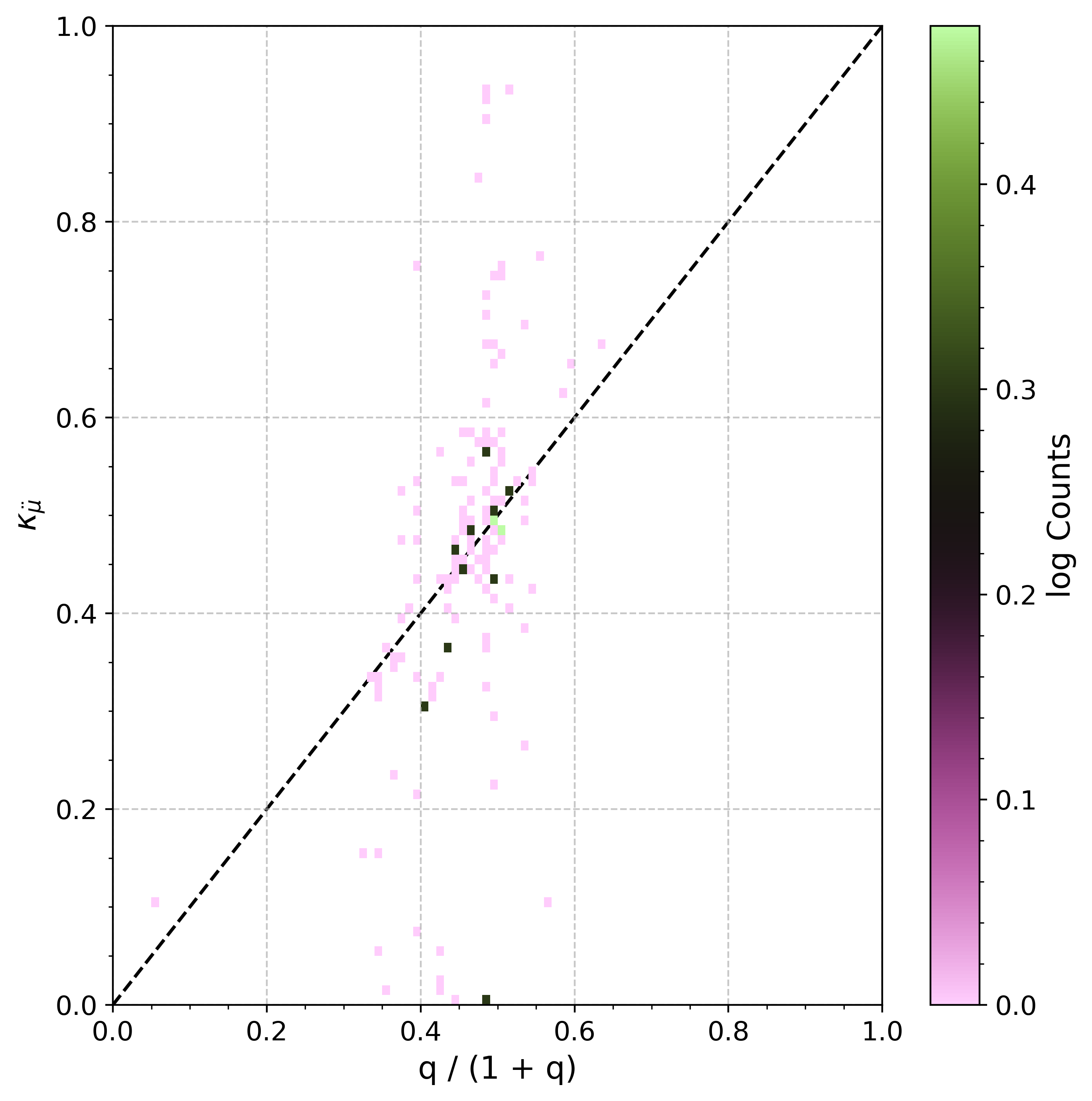}
\caption{\textit{Right panels:}
Comparison of the fractional mass ratio $\kappa = M_2/(M_1+M_2)$ derived from the \texttt{resolved\_pair\_orbit} table ($x$-axis: $\kappa = (q/(1+q)$) and from the 
\texttt{fractional\_mass\_from\_acceleration} ($y$-axis: $\kappa_{\dot{\mu}}$, corresponding to  \texttt{fractional\_mass\_from\_acceleration} from table \rp{}) for \ac\ and \da\ solutions (\textit{top panel}). The bottom right panel is the same as the top one, but for 
$\kappa_{\ddot{\mu}}$ (corresponding to  \texttt{fractional\_mass\_from\_derivative\_acceleration} from table \rp{}) for \jk\ and \djk\ solutions.
\textit{Top left panel:} Comparison of fractional mass ratios $\kappa_{\dot{\mu}}$ and $\kappa_{\ddot{\mu}}$ derived for the same \jk\ and \djk\ solutions as those in the bottom right panels.
\textit{Bottom left panel:} Same as \textit{Top left panel} but for \djk\ solutions for which the $\kappa$ values are meaningless if the component accelerations are indeed not caused by the visible-components mutual pull.}
\label{fig:cu4nss_resolved_kappa_djk}
\end{figure}

Turning to the \ac\ solutions as a whole (4\,932 pairs), Fig.~\ref{fig:kappa_total_mass} shows the distribution of the total masses derived from Eq.~(\ref{equ:cu4nss_resolved_kappa_accel}) together with the assumed primary mass. The bulk of the population clusters at $\log(M_1+M_2) \simeq 0$--$0.5$, sharply concentrated around $\kappa_{\dot{\mu}} \simeq 0.5$, showing that the combination of the acceleration term and the pair separation is well behaved for ordinary stellar binaries. The remainder, however, is distributed over much larger inferred masses: 255 pairs have $10 < (M_1+M_2)/M_\odot < 100$, and 1\,833 (37\% of the \ac\ sample) exceed 100~$M_\odot$. Since such masses are implausible for genuine binaries, this high-mass population is most plausibly composed of \da-like configurations misclassified as \ac\ (Sect.~\ref{sect:misclassified_AC_JK}), in which a residual acceleration at wide separation is interpreted as the pair's mutual motion; a genuine bound companion in a hierarchical system may account for a subset of these systems. Whatever their exact nature, these inferred masses should be regarded as upper limits.

\subsubsection{Parallax of the Keplerian solutions}

\begin{figure}
\centering
\includegraphics[width=0.9\columnwidth]{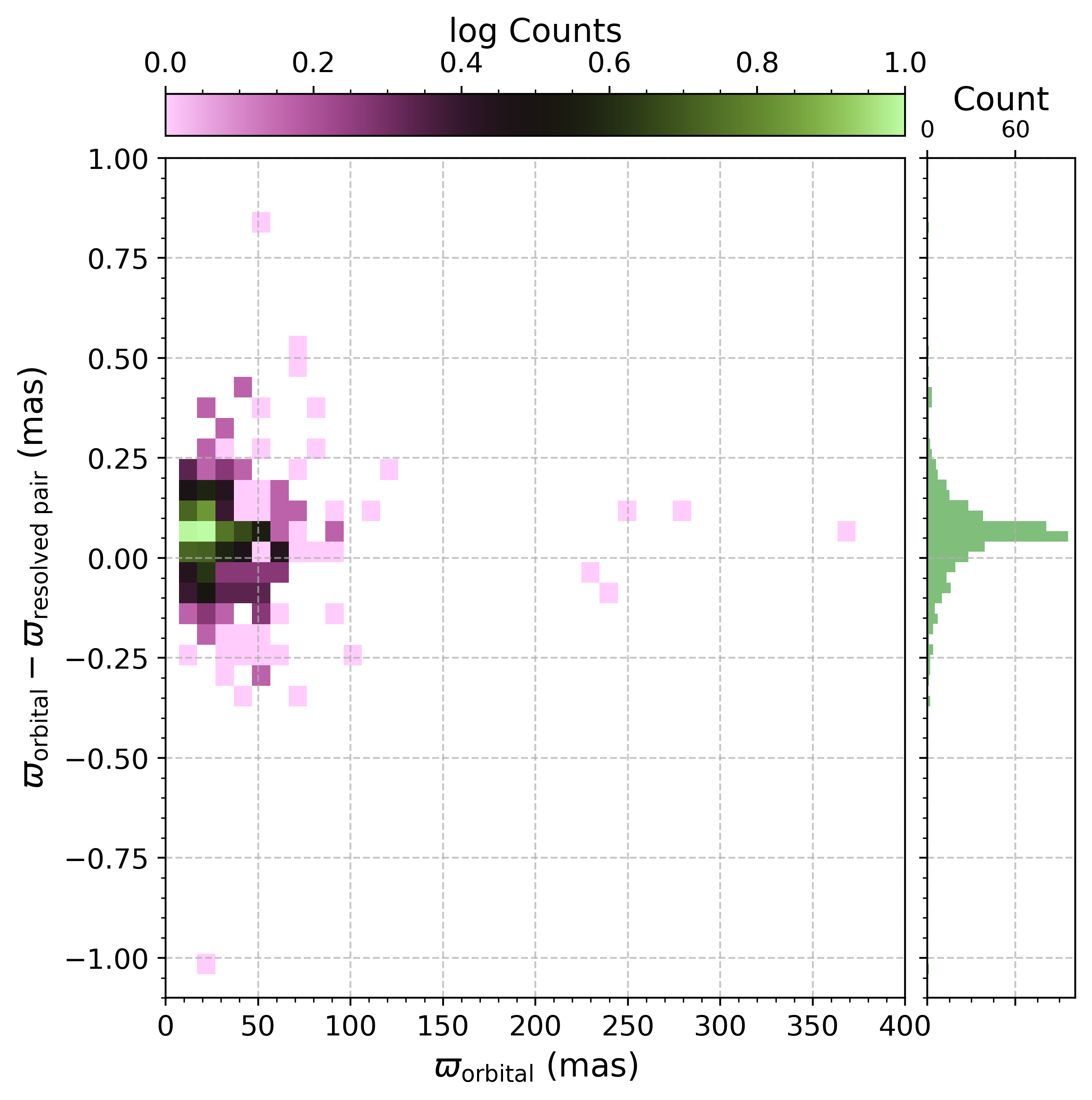}
\caption{Difference between the parallax of the 480 Keplerian \texttt{resolved\_pair\_orbit} solutions and the corresponding \rp{} parallax, as a function of the orbital parallax. Colour encodes the (logarithmic) number of pairs per bin; the median difference amounts to $0.06$~mas. Twenty-four pairs without an overlap due to a change in the input list are excluded from this comparison.}
\label{fig:parallax_orbit_vs_pair}
\end{figure}

The parallax of the 480 Keplerian solutions provides an independent check of the pair parallaxes. For the 456 pairs with a well-defined combined uncertainty (24 of the 480 pairs are excluded because they were removed from the input list for resolved pairs), the normalised difference $z = (\varpi_{\rm orbital} - \varpi_{\rm pair})/\sigma_{\Delta\varpi}$, with $\sigma_{\Delta\varpi}$ the quadrature combination of the two published uncertainties (assumed uncorrelated), has a median of $+0.88$ and a robust (MAD-based) width of $1.05$. The distribution is thus correctly scaled but slightly shifted: the orbital parallaxes exceed the pair parallaxes by a median of $0.06$~mas (Fig.~\ref{fig:parallax_orbit_vs_pair}), which may be due to the fact that the parallax bias correction derived by \cite{DR4-DPACP-207} has been applied on the primary component in the \texttt{resolved\_pair\_orbit} table data, but not in the \rp{} table data. The shift is consistent in direction with, and of the same order as, the offsets seen when comparing the pair parallax with the secondary's single-star value (Sect.~\ref{sec:statistical_prop}), though at $0.9\sigma$ it remains modest. The scatter of the differences is symmetric about this small offset and contains no system with $|\varpi_{\rm orbital} - \varpi_{\rm pair}|$ larger than 1~mas.

The barycentric proper motions derived from the pair solutions agree with the orbital-table values within the pair-solution uncertainties; no formal proper-motion uncertainties are published for the differential pair solutions, so this comparison remains qualitative.

\subsubsection{Solution type versus orbital period}

\begin{figure*}
\centering
\includegraphics[width=\columnwidth]{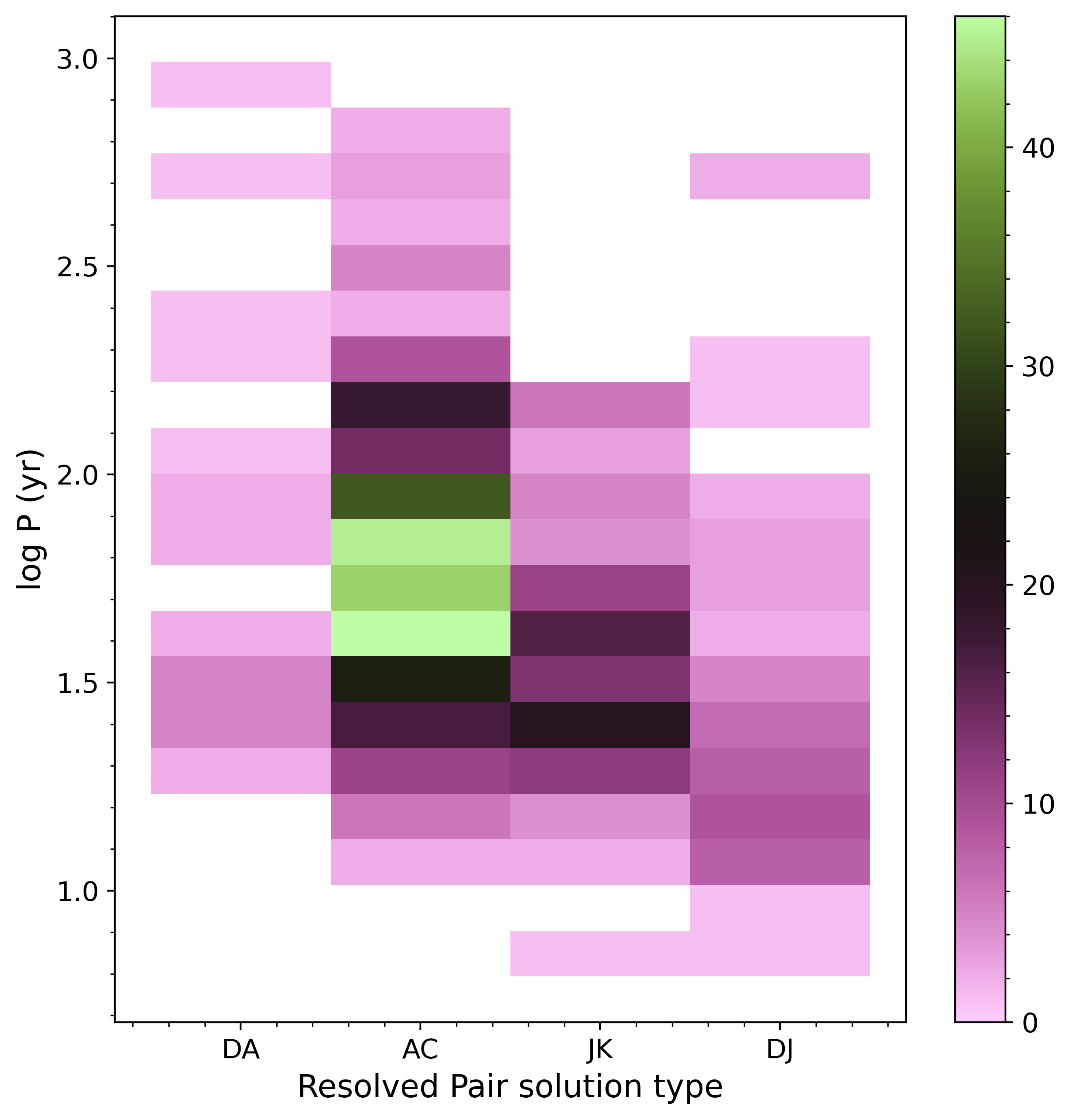}
\includegraphics[width=\columnwidth]{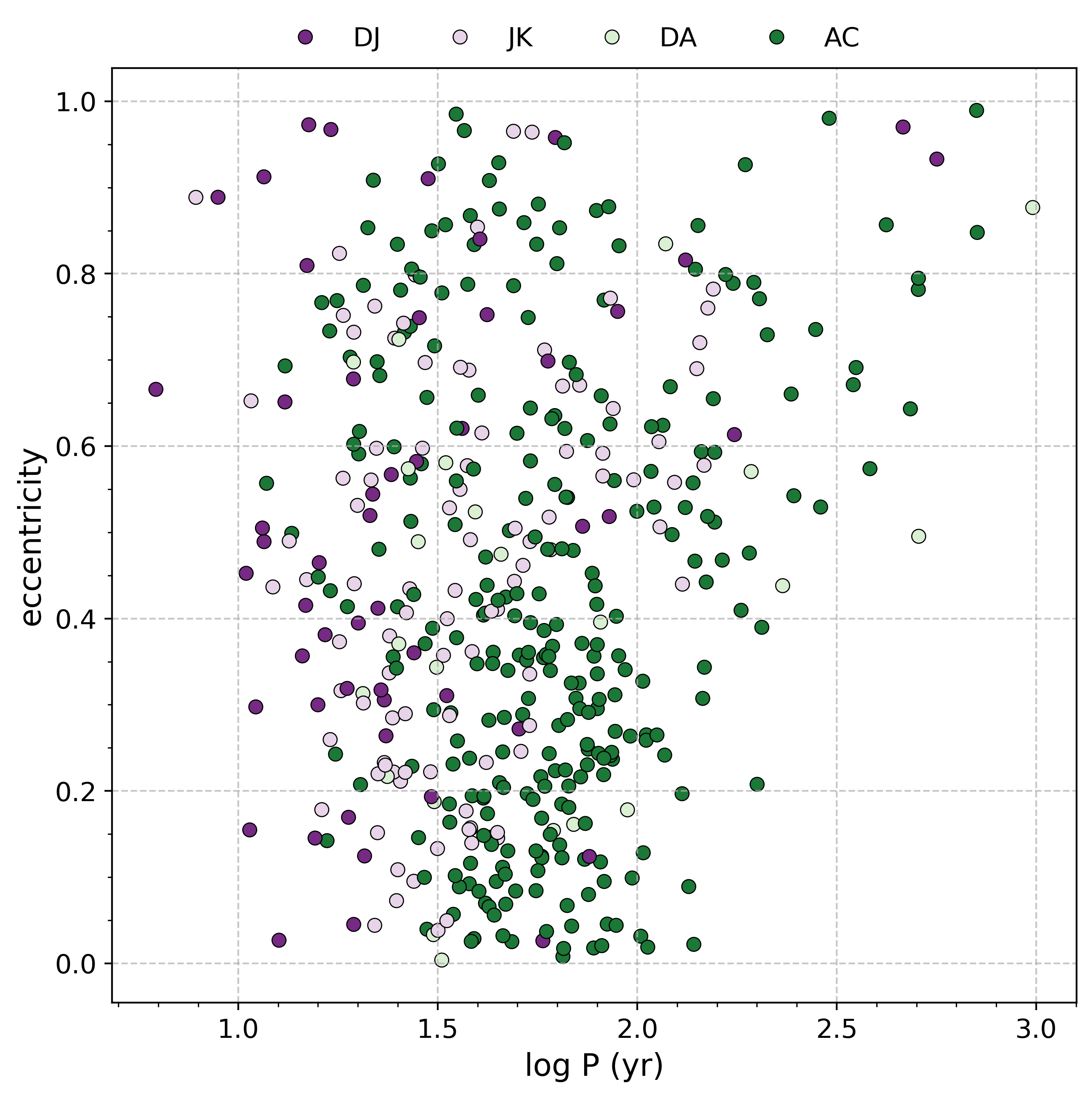}
\caption{\textit{Left panel}: Distribution of the 480 Keplerian \texttt{resolved\_pair\_orbit} solutions in the plane of orbital period versus resolved-pair solution type. Colour encodes the number of pairs per bin. \ac\ solutions peak at $\log P \simeq 1.8$, \jk\ solutions at $\log P \simeq 1.4$, and \djk\ solutions extend to the shortest periods. \textit{Right panel}: Eccentricity -- period diagram for the same sample.}
\label{fig:period_vs_type}
\end{figure*}

The 480 Keplerian pairs also allow us to check the solution types assigned by the decision tree against the orbital periods derived from the \texttt{resolved\_pair\_orbit} fits (Fig.~\ref{fig:period_vs_type}). The \ac\ solutions concentrate at moderate periods, peaking around $\log P \simeq 1.8$ ($P \sim 60$~yr) and extending up to $\log P \simeq 3$, while the \jk\ solutions peak at shorter periods ($\log P \simeq 1.4$, $P \sim 25$~yr), as expected from the jerk term probing curvature on shorter timescales than the acceleration term. The \djk\ solutions spread over the broadest period range and extend to the shortest periods ($\log P \simeq 0.85$, $P \sim 7$~yr), whereas the \da\ solutions are comparatively sparse, scattered over the whole range without a marked concentration. This ordering --- acceleration peaks at longer periods than jerk, with the combined acceleration-plus-jerk solutions bridging both regimes --- is consistent with the design of the decision tree, which selects the model complexity supported by the curvature actually present in the data.

\section{Higher multiplicity}
\label{sec:higher_mult}

In this section, we show various ways to study higher multiplicity systems from existing published \gaia material.

\subsection{Identifying higher multiplicity from the \texttt{nss\_multiplicity} table}
\label{ssec:multiplicity_table}

The way the \texttt{nss\_multiplicity} table was built is explained in Sect.~11.4.5.2.1 of the \gdr{4} documentation and will not be repeated here. This table lists, for each \texttt{source\_id}, the number of pairs it belongs to (\texttt{number\_of\_pairs}) together with the related \texttt{source\_id}s; it is therefore the natural starting point to build samples of higher-multiplicity systems from published \gaia material. Two uses of it are illustrated below: resolved triplets, and the identification of pairs rejected at the post-processing stage.

\subsubsection{Resolved triplets from pairs}
\label{ssec:resolved_triplets}

The first possibility involves pairs which include a common component, like the case where the database contains pairs AB, BC, and AC. Those are easily identified from the \texttt{nss\_multiplicity}
Table with 3 entries (\texttt{number\_of\_pairs} = 2). One example, studied in the DR4 documentation \citep[Section~11.4.5 in][]{2026gdr4.reptE..11A}, is the triple system HD~20121 (Fig.~\ref{fig:triplet_4850405974393869952_4850405974393869824_4850405974392311296}), consisting in \gdr{4} 4850405974393869952 (A),  4850405974393869824 (B), and 4850405974392311296 (C). All astrometric parameters are in this particular case fully coherent between the three pairs, but this is not a general rule (see for instance the more complex case of the two pairs AB = 3319226489573191424 + 3319226493867155584 and AC =
3319226489573191424 + 3319226493867155712 described in Sect.~\ref{sect:spurious_accelerations}).
The user should therefore check the consistency between the common astrometric parameters derived (independently) for the three pairs. More generally, higher-multiplicity systems deserve a specific focused analysis since there is no guarantee that the independent processing of the sub-pairs has yielded consistent astrometric parameters for the component common to different pairs (e.g., A in AB and AC; see Sect.~11.4.5.1  in the \gdr{4} documentation).

\subsubsection{Pairs rejected at post-processing}

We stress that the \texttt{nss\_multiplicity} table can also be used to identify those pairs that were rejected at post-processing level, by checking which \texttt{source\_id} present in the Table \texttt{nss\_multiplicity} are missing from tables \texttt{optical\_pair} and \rp{}.
This operation is straightforward when
\texttt{number\_of\_pairs}~$=1$ in \texttt{nss\_multiplicity}, meaning that the reference \texttt{source\_id} (say A) is involved in a single pair (AB) with the related \texttt{source\_id}
(say B) listed in field \texttt{related\_sources}. The \texttt{nss\_multiplicity} table contains as well a row for BA, allowing the user to query equally well using the primary or secondary \texttt{source\_id}.
If \texttt{number\_of\_pairs}~$=2$ in \texttt{nss\_multiplicity}, the reference \texttt{source\_id} is involved in a triplet (ABC)
with the two \texttt{source\_id}'s listed in field \texttt{related\_sources}. In this case, it is not possible to know whether some of the pairs from this triplet were present in the input list but were rejected by the post-processing.

\subsection{Hierarchical triple systems}

\subsubsection{Cross-match with astrometric (unresolved) binaries}
\label{Sect:Xmatch}
In this section, we illustrate how the \da\ and \djk\ solutions hint at hierarchical triple systems.

The cross-match between \texttt{source\_id} from the \rp{} table also present in the \tbo{} (and the like \texttt{nss\_multiple\_orbits}, \texttt{nss\_acceleration\_astro}, and \texttt{nss\_non\_linear\_spectro}) makes it possible to identify unresolved binaries among components of resolved pairs. The full list of possible solution types may be found in chapter 25.10 of \citet{2026gdr4.reptE..25H}. The results of these cross matches in terms of the number of sources are listed in Table~\ref{tab:Xmatch}. 
As shown in this Table, these cross matches are most  successful for \da\ and \djk\ pairs, since many of them are detected as \texttt{Orbital}, \texttt{OrbitalPoorlyConstrained}, \texttt{AstroSpectroSB1} or \texttt{AstroSpectroSB2}  solutions. Astrometric solutions thus characterise 135\,967 systems among 945\,523 \da\ and \djk\ pairs, thus representing 14.4\% of them.

In total, potential triple systems amount to $945\,523$ when adding \da\ and \djk\ solutions (with the caveat that a small fraction among these might in fact be misclassified \ac\ or \jk\ solutions)
for a total of $22\,829\,105$ binary systems, representing a fraction of 4.1\%.

Not all cross-matches conform to naive expectations, though, and one case is directly relevant to the triple candidates just defined: the \fx\ pairs carrying an orbital solution (Fig.~\ref{fig:FX_Orbital}) are expected a priori to appear as \ac, \da, \jk, or \djk\ instead. Their interpretation as accelerated solutions rejected by the parallax-significance threshold is discussed in Sect.~\ref{sect:misclassified_FX}.

\begin{figure}
\includegraphics[width=0.5\textwidth]{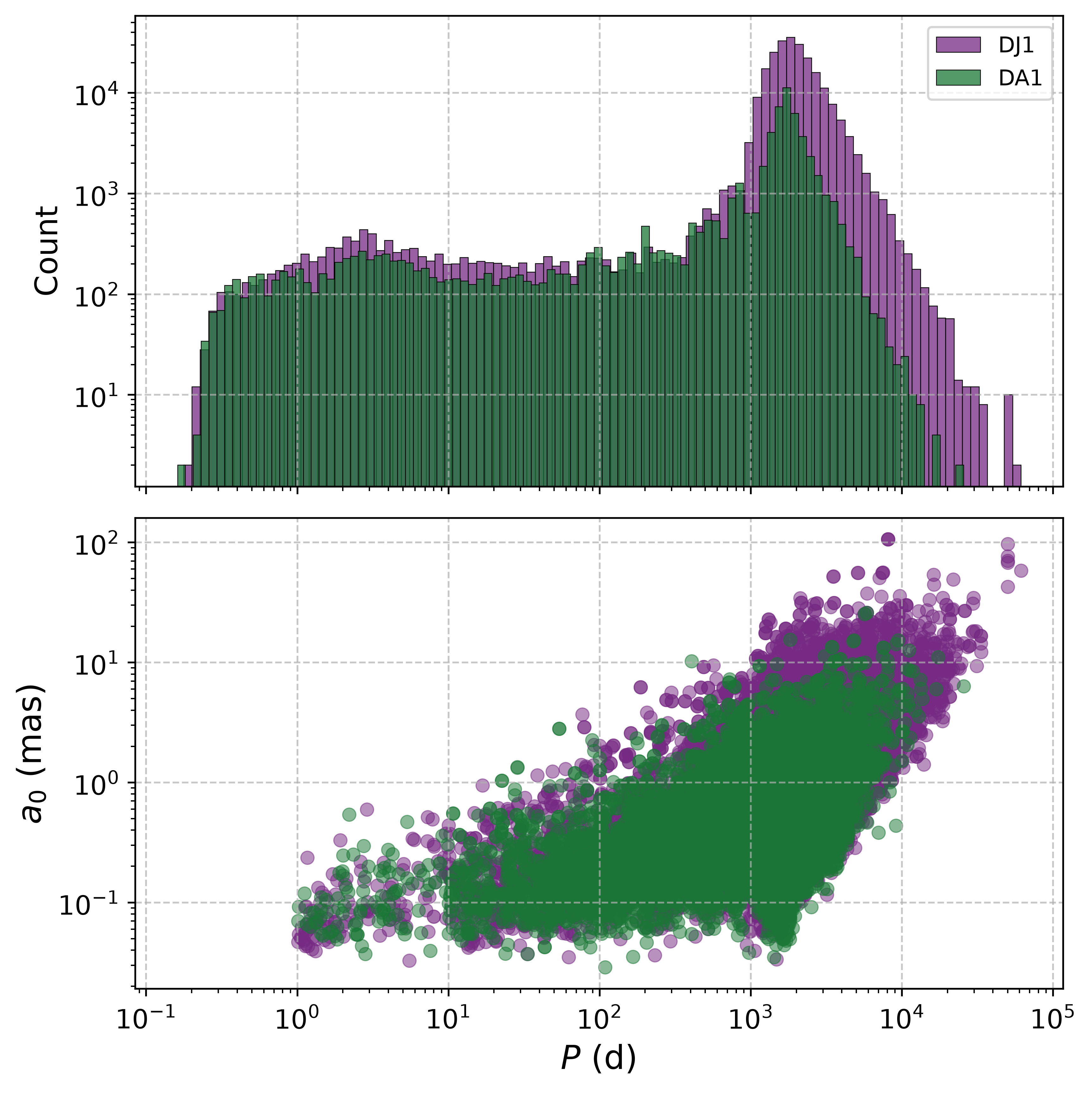}
\caption[]{Comparing the DA1 and DJ1 orbital-period distributions from the cross-match with the \tbo{} table (top), and the corresponding dependence of the fitted periastron radius $a_0$ on the orbital period $P$ (bottom).
\label{fig:DA_DJ_Orbital}}
\end{figure}

The ability of \djk\ solutions to best capture the longest orbital periods is shown by Fig.~\ref{fig:DA_DJ_Orbital}: the two period distributions are comparable below ${\sim}\,10^3$~d, while the \djk\ population dominates beyond, extending to the longest periods captured. Conversely, \da\ solutions populate the short-period regime just as efficiently as \djk\ ones.

\renewcommand{\tabcolsep}{3pt}
\begin{table*}
    \caption[]{Number of sources cross-matched between the \rp{} table and the tables \tbo{}, \texttt{nss\_multiple\_orbits}, \texttt{nss\_acceleration\_astro}, and \texttt{nss\_non\_linear\_spectro}. Cross-match between the \texttt{optical\_pair} table and the \tbo{} table has been performed as well. The first number in a given cell corresponds to the Xmatch on the primary, and the second to the Xmatch on the secondary. Only the most numerous cross-matches have been listed.}
    \label{tab:Xmatch}
    \begin{tabular}{r|rrrrrrrrr}
\hline\hline
\texttt{solution\_type} & 
\multicolumn{1}{c}{OP} &
\multicolumn{1}{c}{FX} & \multicolumn{1}{c}{LN} & \multicolumn{1}{c}{AC} & \multicolumn{1}{c}{JK} & \multicolumn{1}{c}{DA} & \multicolumn{1}{c}{DJ}  \\
\hline
OP &10 487 303& - & -& - & - & - & -\\
FX &-& 20 032 214 & - & -& - & - & -\\
LN &-& - & 1 844 267 & -& - & - & - \\
AC &-& - & -& 4 932 & -& - & - & \\
JK &-& - & -& - & 2 169 & - &- \\
DA &-& - & -& - & - & 471 765 & -\\
DJ &-& - & -& - & - & - & 473 758\\
AstroSpectroSB1\tablefootmark{a}  &5 185& 2 019 + 7 & 1 132 + 43 & 2 + 0 & 11 + 0  & 728 + 17 & 4 204 + 72\\
AstroSpectroSB2\tablefootmark{b}& 21 & 1  & 11 & 0 & 0 & 7& 7 \\
EclipsingSpectroSB1\tablefootmark{d}&172& 89 & 122 &   0 &    0 & 68 & 85 \\
EclipsingSpectroSB2\tablefootmark{e} &10& 4 & 11 & 0 & 0 & 3 & 5\\
Orbital\tablefootmark{f} & 120 199&  34 709 + 762 & 11 580 + 1 334 & 32 + 9 & 118 + 25 & 16 322 + 1 424 & 74 079 + 6 211\\
OrbitalPoorlyConstrained\tablefootmark{g} &17 061& 2 025 + 49 & 748 + 102 & 12 + 2 & 53 + 14 & 7 062 + 260 & 34 108 + 1 456\\
OrbitalAlternative\tablefootmark{h} &5 363& 441 + 18 & 2 161 + 501 & 15 + 7 & 21 + 5 & 421 + 97 & 2 626 + 513\\
SB1\tablefootmark{l} & 10 602& 4 118 + 52 & 4 689 + 549 & 36 + 5 & 16 + 4 & 2 369 + 139 & 4 229 + 227\\
SB1ScanAngleK1\tablefootmark{m} &112& 73 & 133 & 3 & 2 & 49 & 87\\
SB2\tablefootmark{o} & 97 & 22 &184 & 10  & 1 & 46 & 72 \\
OrbitalAlternativeAcceleration\tablefootmark{s}& 365 & 21 + 2 & 239 + 52 & 70 + 40 & 7 + 5 & 70 + 15 & 212 + 40 \\
OrbitalAlternativeJerk\tablefootmark{t}&175& 5 + 0 & 72 + 31 & 20 + 12 & 17 + 1 & 61 + 7 & 180 + 26\\
\hline
    \end{tabular}
\tablefoot{
From 
Table \texttt{two\_body\_orbit}:\\
AstroSpectroSB1\tablefootmark{a}: Combined astrometric + single lined spectroscopic orbital model \\
AstroSpectroSB2\tablefootmark{b}: Combined astrometric + double lined spectroscopic orbital model
\\
EclipsingSpectroSB1\tablefootmark{d}: Combined eclipsing binary + single lined spectroscopic orbital model\\
EclipsingSpectroSB2\tablefootmark{e}: Combined eclipsing binary + double lined spectroscopic orbital model\\
Orbital\tablefootmark{f}: Orbital model for an astrometric binary\\
OrbitalPoorlyConstrained\tablefootmark{g}: Orbital model for an astrometric binary but with low significance ($<5$)\\
OrbitalAlternative\tablefootmark{h}: Alternative orbital model mainly for low S/N systems\\
SB1\tablefootmark{l}: Single Lined Spectroscopic binary model\\
SB1ScanAngleK1\tablefootmark{m}: Single Lined Spectroscopic binary model plus first harmonics of a scan angle model\\
SB2\tablefootmark{o}: Double Lined Spectroscopic binary model\medskip\\
From Table~\texttt{nss\_multiple\_orbits}:\\
\tablefoottext{s}{OrbitalAlternativeAcceleration:  Alternative orbital model mainly for low S/N systems, plus acceleration}\\
\tablefoottext{t}{OrbitalAlternativeJerk: Alternative orbital model mainly for low S/N systems, plus jerk}
}
\end{table*}

\subsubsection{DA/DJ candidates for triples confirmed by ground-based data}
\label{Sect:ground-based_confirmation}

In this section, we rely on speckle observations performed by \citet{Tokovinin2026} (and references therein) at
the 4.1 m SOuthern Astrophysical Research (SOAR) telescope since 2008 with the
speckle camera, HRCam; the same data set that served in Sect.~\ref{ssec:speckle_positions} to validate the published positions.
We use these results here (see Table~\ref{table:cu4nss_resolved_triples_Tokovinin}) to confirm that 
the \da\ and \djk\ pairs flagged from \gaia epoch astrometry indeed correspond to hierarchical triple systems including an
astrometric binary unresolved by \gaia but resolved by the speckle observations.

\begin{figure}
    \centering
\includegraphics[width=\linewidth]{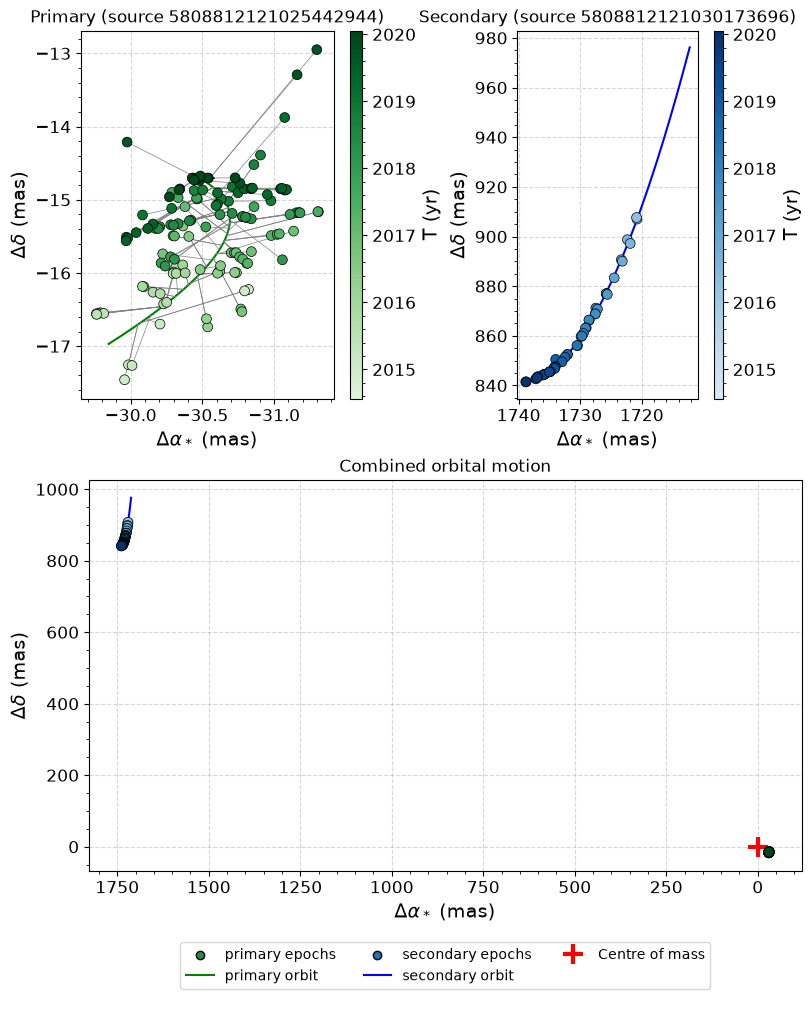}
    \caption{
    Bottom panels: The sky motion of the pair 5808812121025442944 + 5808812121030173696 (=WDS 16270-6944), with proper motion and parallactic motion subtracted. Top right panel: Zoom on the 'orbital' motion of WDS 16270-6944B, which shows a clear accelerated motion not mirrored by the primary component WDS 16270-6944A, thus hinting at the astrometric binary nature of WDS 16270-6944B in agreement with the discovery of the pair WDS 16270-6944~Ba-Bb by \citet{Tokovinin2026}. 
    Top left panel: Same as top right for the primary component, showing no orbital motion.
    }
    \label{fig:cu4nss_resolved_5808812121025442944}
\end{figure}

WDS 16270-6944 (5808812121025442944 + 5808812121030173696) is flagged as \da, with acceleration 
in the secondary component and concavity facing opposite to the primary component 
(Fig.~\ref{fig:cu4nss_resolved_5808812121025442944}).
Indeed, \citet{Tokovinin2026}
have detected in their speckle SOAR/HRcam observations a third component (Bb) 0.22 arcsec away from \gaia 
DR4 5808812121030173696 at a position  angle of 313.3$^\circ$ and a magnitude difference of 0.52~mag at epoch 2025.207, thus well beyond the \gaia DR4 time span. 

\begin{figure}
    \centering
\includegraphics[width=\linewidth]{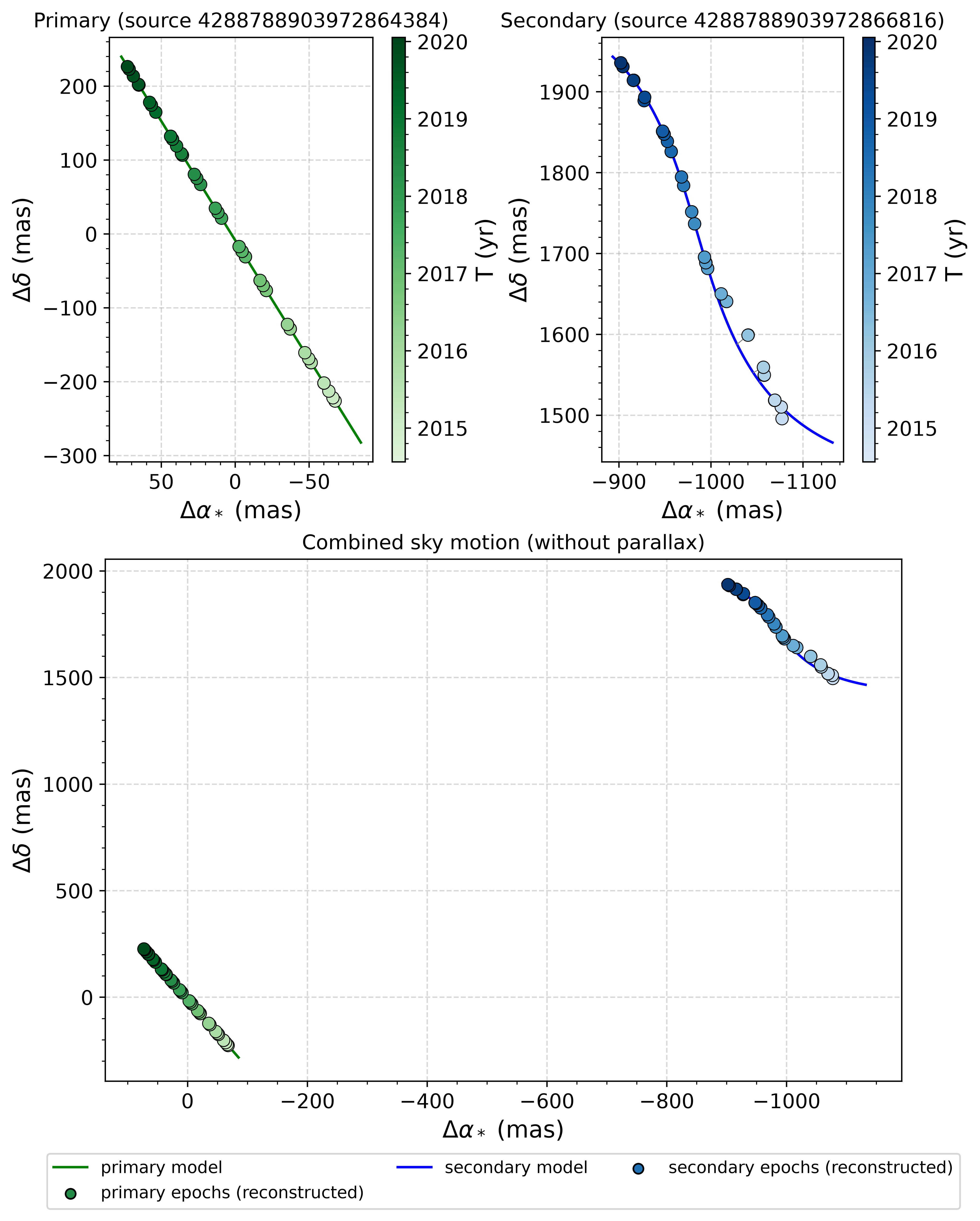}
\caption[]{Bottom panels: Sky motion of the triple system 4288788903972864384  + 4288788903972866816 (Ba + Bb)
= WDS 19252+0227, with (bottom right) and without (bottom left) parallactic motion. Top panels: Zoom on the primary (left panel) and secondary (right panel) components. Note that the \djk\ is badly reproduced, because the period of the orbital motion ($P = 2.76$ yr) is about half the \gaia DR4 time span.}
\label{fig:cu4nss_resolved_WDS19252+0227}
\end{figure}

Figure~\ref{fig:cu4nss_resolved_WDS19252+0227} shows a \djk\ solution with the secondary component of the pair 4288788903972864384 + 4288788903972866816 (= WDS 19252+0227AB = HIP 95470 = HD 182575AB) showing a clear wobble, imperfectly fitted by the \djk\ solution, because the period of the orbital motion of this (by \gaia) unresolved astrometric binary is about half the \gaia DR4 time span. Indeed, Table~\tbo{} lists \gaia DR4 4288788903972866816 as having an \texttt{Orbital} solution with a period $1010.4\pm1.2$~d (= 2.76~yr) and a (photocentric) semi-major axis $a_0$ of $7.29\pm0.026$~mas. Moreover, as shown by the sky motion of the resolved pair (bottom left panel of Fig.~\ref{fig:cu4nss_resolved_WDS19252+0227}), that pair is characterised by a common proper motion, so that 4288788903972864384 + 4288788903972866816 is clearly a hierarchical triple system. 
Moreover, \cite{Tokovinin2026}
have resolved the inner pair BaBb, characterised by a magnitude difference of 3.1~mag and a relative separation $\rho \sim a_{\mathrm{rel}} = a_1+a_2$ of 106~mas, with  $a_0 = (\kappa - \beta)\,a_{\mathrm{rel}}$ where $\kappa = M_2/(M_1+M_2)$ and $\beta = F_2/(F_1+F_2) = 1/(1+10^{\Delta m})$ where $F_i$ and $M_i$ are $G$-band fluxes and masses, respectively, and $\Delta m \equiv G_2 - G_1 \sim 3.1$~mag. After applying the photometric correction factor $\beta$ (see Table~\ref{table:cu4nss_resolved_triples_Tokovinin}) on the inner separation derived from the speckle observations, one finds a fractional mass ratio $\kappa$ of 0.123 or a mass ratio $M_2/M_1$ of 0.14. Given the $B_T-V_T$ photometric index of 0.70 given for HD~182575B = TYC 469-5510-2
by the Tycho Double Star Catalogue \citep{TychoDSC}, a spectral type of G6V is derived \citep[according to Table 7 of][and neglecting any reddening]{Eker2018}, corresponding to a mass  $M_1 = 1.02$~M$_\odot$, and from the above mass ratio, $M_2 = 0.14$~M$_\odot$. Using the new \gaia DR4 mass-luminosity relationship derived by \citet{DR4-DPACP-234}, these masses correspond to absolute magnitudes $M_{G,1} = 4.50$ and $M_{G,2} = 12.85$, which are not consistent with the observed magnitude difference $\Delta m \sim 3.1$~mag reported by \cite{Tokovinin2026}.

\begin{figure}
    \centering
\includegraphics[width=\linewidth]{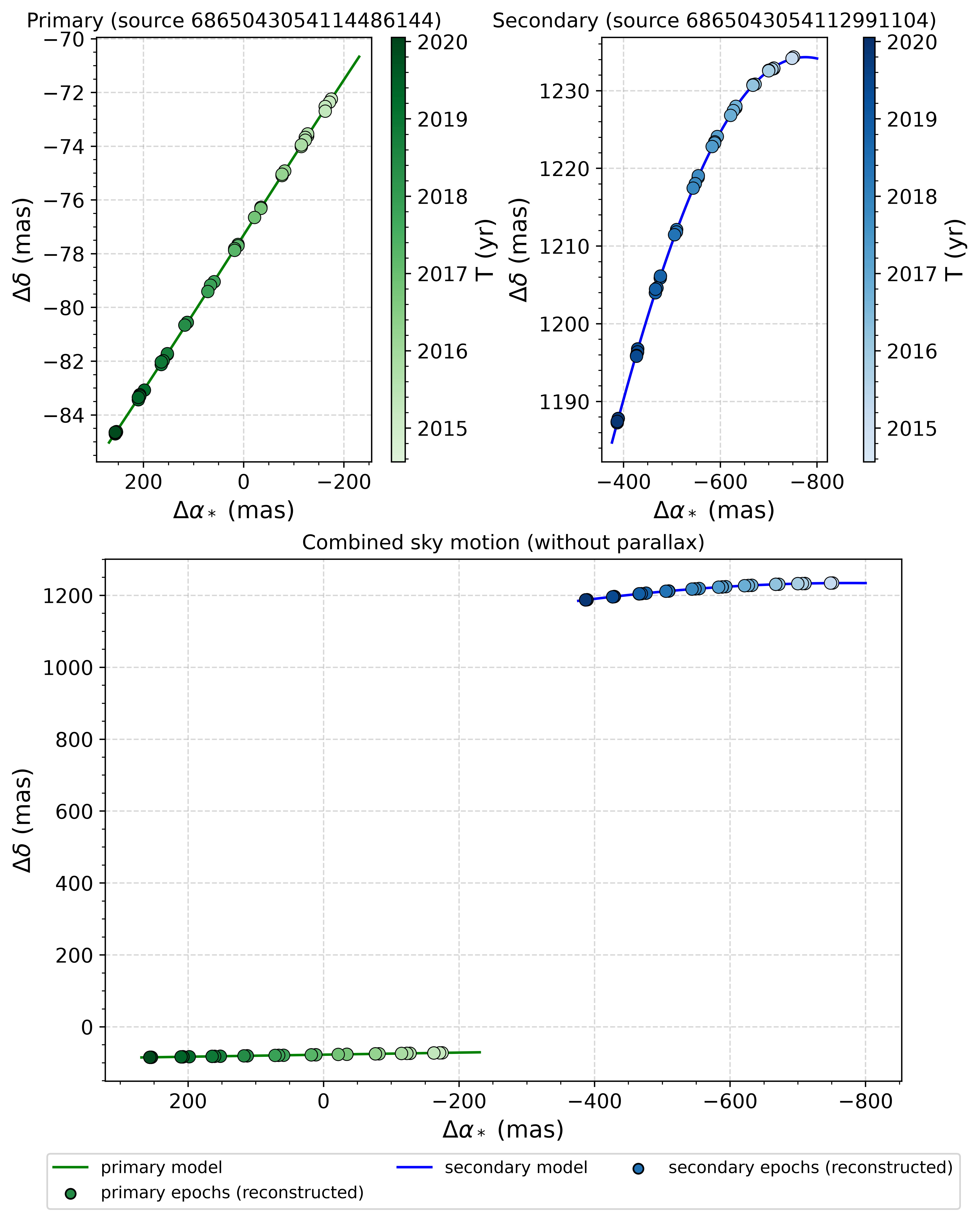}
\caption[]{Same as Fig.~\ref{fig:cu4nss_resolved_WDS19252+0227} for the pair  6865043054114486144 + 6865043054112991104 (Ba+Bb)
= WDS 19475-2150.}
\label{fig:cu4nss_resolved_WDS19475-2150}
\end{figure}

Figure~\ref{fig:cu4nss_resolved_WDS19475-2150} shows a very similar situation as the previous one, namely an orbital arc for the secondary component of the pair 6865043054114486144 + 6865043054112991104 (WDS 19475-2150 = HIP 97383). The secondary component has indeed been found to be an astrometric binary, with the Table~\tbo{} giving a period of $2082\pm332$~d and a photocentric semi-major axis of $6.05\pm1.2$~mas for an \texttt{OrbitalAlternative} model. Again, \cite{Tokovinin2026} resolves this binary with a separation of 133~mas and a magnitude difference of 2.6~mag, which leads to the same kind of difficulty as for the former pair.

Table~\ref{table:cu4nss_resolved_triples_Tokovinin} provides the standard deviations of the residuals for the components of some of the triples listed in \citet{Tokovinin2026}. Note that the component with a close companion yields a standard deviation larger than the few 0.01~mas expected. This excess noise is of course on the order of the standard deviation of the residuals ($\sigma_1$ or $\sigma_2$). 
The pair 6732752632567928704 + 6732752632571767424 is an exception to that rule, since the \da\ solution found by \gaia DR4 for the secondary (WDS 18574-3352B) is well resolved (at the expense of a small number of well resolved transits not uniformly spread over the \gaia mission time span 
and thus does not involve excess noise.  

\begin{table*}[]
\tiny
    \caption{Standard deviations of the residuals for the components of some of the triples listed in \citet{Tokovinin2026}.}

\label{table:cu4nss_resolved_triples_Tokovinin}

   \begin{tabular}{rlrrrllcrrrl}
   \hline
\multicolumn{1}{c}{sid1}& 
\multicolumn{1}{c}{sid2}&
$\sigma_1^g$&
$\sigma_2^g$&
excess & inner$^f$ &outer$^f$ &$\beta\, \times$ inner\_sep\tablefootmark{e} &$\Delta$ mag	& GoF$^a$ & \multicolumn{1}{c}{**}&          \multicolumn{1}{c}{WDS}        \\
& &       &       & noise& sep & sep & & &  \\
& & (mas) & (mas) & (mas) & (arcsec)& (arcsec) & (arcsec)   & (mag)&      \\
\hline

6045192896061947520	&6045192896065439488&0.09&\textbf{0.14}&	0.11&0.33&2.92&0.05& 1.86&15.25 & LDS4666 Ba,Bb&16254-2710    \\
5808812121025442944	&5808812121030173696&0.50&\textbf{0.67}&	0.49&0.22&1.97&0.08& 0.52&143.25& NSN351 Ba,Bb&16270-6944$^b$  \\
6732752632567928704	&6732752632571767424&0.04&        0.09 &	0.04&0.33&2.39&0.11& 0.82&6.40  & B956 BC&18574-3352        \\
4502798839309818368	&4502798843608169600&\textbf{0.59}&0.35&	0.63&0.23&0.91&0.01& 3.29&56.96 & CRC27 Aa1,Aa2&17530+1655    \\
3272386508251542656	&3272386508249859456&0.15&\textbf{0.25}&	0.15&0.15&1.36&0.07& 0.04&26.39 & A2349 Ba,Bb&03552+0417      \\
610662504594518784	&610662508889830272 &0.05&\textbf{0.36}&	0.21&0.16&1.93&0.01& 2.94&29.45 & ALD115 Ba,Bb&09002+1550     \\
6077388658116297216	&6077388658116297088&\textbf{1.04}&0.17&	0.70&0.15&2.58&0.03& 1.67&95.63 & BRT2072 Aa,Ab&12203-5242    \\
4288788903972864384	&4288788903972866816&0.05&\textbf{0.31}&	0.18&0.11&1.95&0.01& 3.09&48.17 & STF2513 Ba,Bb&19252+0227\tablefootmark{d}    \\
6865043054114486144	&6865043054112991104&0.05&\textbf{0.19}&	0.12&0.13&1.37&0.01& 2.62&18.55 & STN49 Ba,Bb&19475-2150$^c$       \\
1819522595307811712	&1819522595283117696&\textbf{0.61}&0.14&	0.47&0.09&2.22&0.01& 2.98&52.26 & STF2596 Aa,Ab&19540+1518    \\
2438853031065377152	&2438853031065377280&0.08&\textbf{0.79}&	0.40&0.13&1.75&0.02& 1.98&20.15 & A423 Ba,Bb&23414-0838       \\

\hline
    \end{tabular}

    Table notes.\\
    $^a$ Raw GoF (without excess noise)\\
    $^b$ See Fig.~\ref{fig:cu4nss_resolved_5808812121025442944}\hspace{\fill}\\
    $^c$ see Fig.~\ref{fig:cu4nss_resolved_WDS19475-2150}\\
        $^{d}$ The secondary component of the pair is detected as an unresolved astrometric binary present in the \tbo{} table having a period of 2.76~yr and a semi-major axis of $7.29\pm0.026$~mas (see Fig.~\ref{fig:cu4nss_resolved_WDS19252+0227}). \\
     $^{e}$ $\beta= 1/(1+10^{0.4 \Delta m})$ is the factor used to convert the inner separation derived from speckle observations into the photocentric semi-major axis.\\
     $^{f}$ Inner and outer separations are from SOAR speckle measurements at epochs between 2024.9 and 2025.5 \citep{Tokovinin2026}.\\
     $^{g}$ $\sigma_1$ and $\sigma_2$ are the standard deviation of the residuals. The value in boldface identifies the component hosting the close binary.
     
    \end{table*}

\subsection{A prototypical quadruplet from a resolved pair}

\begin{figure*}
\includegraphics[width=2\columnwidth]{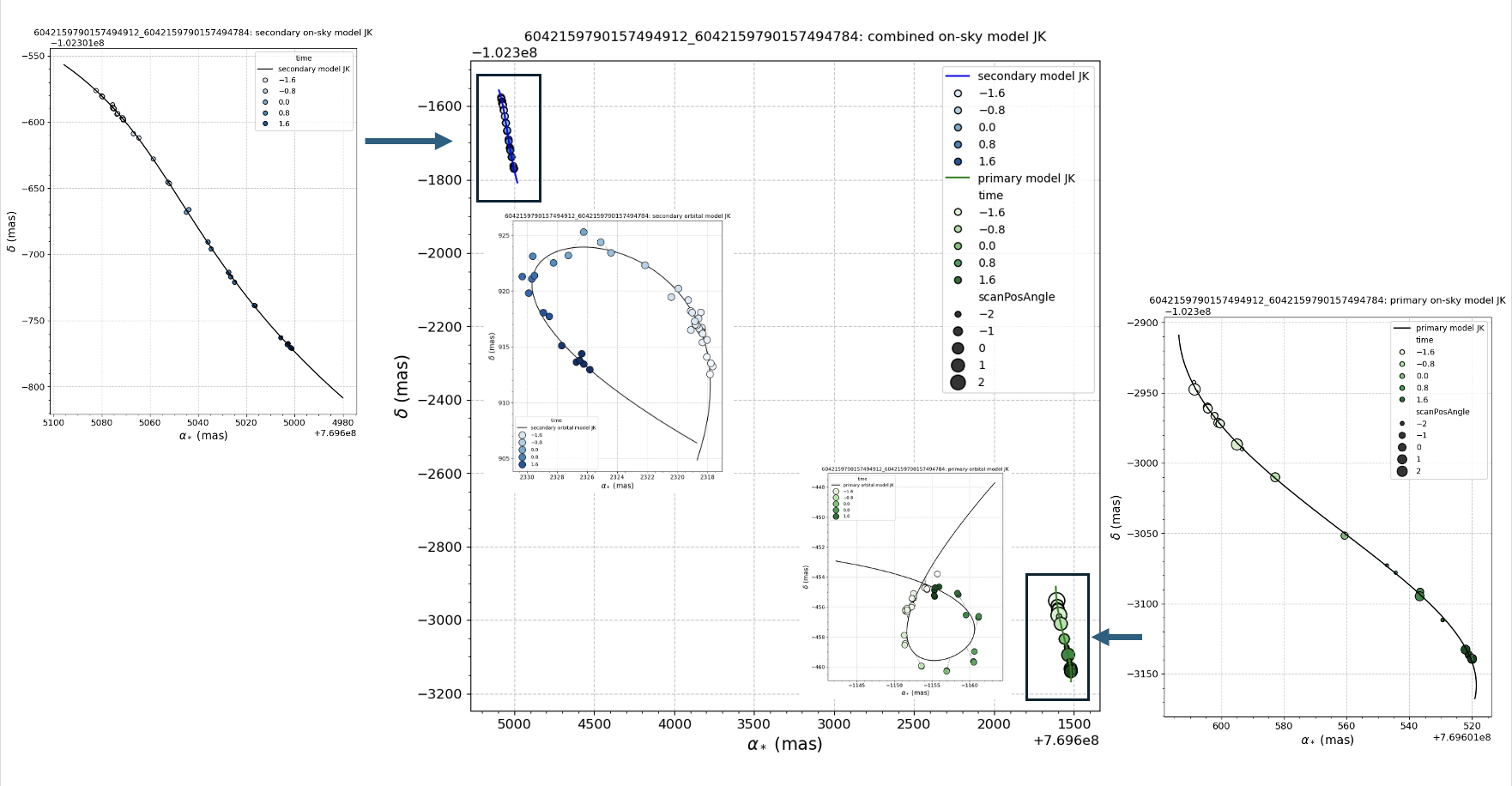}
\caption[]{
\label{Fig:quadruplet}
Sky motion (without parallactic motion) of the pair 6042159790157494912 + 6042159790157494784, each consisting in an unresolved astrometric binary.
The side panels correspond to the zoom on the sky motion of each component.
The insert panels correspond to the residual sky motion after subtraction of the parallactic motion and the proper motion.

}
\end{figure*}

A very spectacular quadruplet for which there is no direct confirmation yet available from ground-based data (but which definitely deserves some follow-up observations) is the \djk\ resolved pair  
6042159790157494912 + 6042159790157494784, 
each of the components being itself an (unresolved) astrometric binary. It is illustrated in Fig.~\ref{Fig:quadruplet}. It corresponds to the bright B9V + F3V pair   	HD~145483AB (=WDS J16123-2825). The two components are each identified as a likely unresolved binary by the cross-match with the \tbo{} table (Sect.~\ref{sec:higher_mult}, Table~\ref{tab:Xmatch}). \cite{Hubrig2001} report a companion to HD~145483A about 2 mag fainter at a separation of 200~mas. It is not clear whether this could be the same companion as the one detected here.

\section{Conclusions}
\label{sec:conclusions}
The \gdr{4} \rp{} table publishes, for $22\,829\,105$ pairs with angular separations between 120~mas and 4~arcsec, the astrometric parameters of both components obtained from a joint fit of the two sources, with the secondary parameters expressed differentially with respect to the primary component, and that in turn to the reference epoch J2017.5. In this paper, we have complemented the official documentation by focusing on the properties of these solutions that a user must be aware of when exploiting the catalogue, and which are not necessarily apparent from the table alone.

The joint processing of the two components, though based on the same astrometric model family as the single-star solutions, differs from the AGIS processing in aspects that leave identifiable imprints on the published quantities. The formal uncertainties are re-derived from the joint fit and are therefore not comparable, at face value, with those of the single-star solutions: pair-parallax uncertainties are inflated by a factor ranging from about 1.25 (\fx) to about 1.6 (\djk/\jk) with respect to the primary's AGIS parallax uncertainty, without, however, showing systematic offsets --- the median parallax differences with respect to the AGIS solution remain below 0.1~mas for all solution types, though with type-dependent, sign-alternating offsets for the secondary components of \da/\djk\ and \fx\ pairs, reflecting the differential parametrisation rather than a calibration error. At large magnitude differences ($\Delta G \gtrsim 5$), the comparison of the secondary's parallax with its single-star value develops a widening fan driven by the truncation of the secondary's transits, a selection that also underlies the separation-dependent drift of the \fx\ secondary offsets.

A second family of caveats is attached to the classification procedure itself. The $\varpi/\sigma_\varpi \ge 20$ eligibility criterion for acceleration and jerk solutions, although calibrated on single-star solutions, rejects a non-negligible number of statistically well-supported accelerated pairs when evaluated with pair-based parallax uncertainties: part of these surface as \linear\ or \fx\ solutions, several of which are also found as \texttt{Orbital} solutions in the \tbo{} table (Sects.~\ref{sect:misclassified_AC_JK} and \ref{sect:misclassified_FX}). Similarly, the strong correlations between positional offsets and acceleration (or jerk) terms implied by the adopted epoch conventions mean that individual tabulated positions of poorly-constrained accelerated solutions should be handled with care (Sect.~\ref{sec:artifacts}).

Beyond these caveats, the catalogue opens well-defined scientific opportunities. The \da\ and \djk\ solution types, combining a differential acceleration or jerk with resolved-pair parameters, identify candidate hierarchical triples amounting to 4.1\% of the published pairs, a fraction that is confirmed by speckle imaging and by cross-matches with the other NSS tables (Sect.~\ref{sec:higher_mult}). The validation tests performed against the Keplerian \texttt{resolved\_pair\_orbit} solutions and against ground-based speckle data (Sect.~\ref{sect:validation}) confirm the reliability of the published positions and of the fractional mass ratios $\kappa_{\dot\mu}$, whereas $\kappa_{\ddot\mu}$ from the jerk terms should be regarded as indicative only. We hope that the quantitative estimates and recommended queries collected in this paper will help users of the \gdr{4} archive to fully exploit the resolved-pair solutions. The release of resolved astrometry in \gdr{4} invites the combination of epoch astrometry with spectroscopy, photometry, interferometry, speckle imaging, and polarimetry into a multi-technique view of higher-multiplicity systems.

\begin{acknowledgements}
K.D. and A.J. thank A. Tokovinin for providing his ground speckle data in advance of publication. K.D. and A.J. are supported by the \textit{Projet de Recherches} grant T.0115.23 from the FRS-F.N.R.S. (Belgium), by an \textit{Action de Recherche Concert\'ee} from the \textit{Universit\'e libre de Bruxelles} and by the ESA/PRODEX \textit{\gaia-Belgium} projects funded by the Belgian Science Policy Office (Belspo) under references PEA 4000140453 and 4000150989.
This work presents results from the European Space Agency (ESA) space mission {\it Gaia}. {\it Gaia} data are being processed by the {\it Gaia} Data Processing and Analysis Consortium (DPAC). Funding for the DPAC is provided by national institutions, in particular the institutions participating in the {\it Gaia} Multilateral Agreement (MLA). The {\it Gaia} mission website is \url{https://www.cosmos.esa.int/gaia}. The {\it Gaia} archive website is \url{https://archives.esac.esa.int/gaia}. The detailed list of acknowledgements for the {\it Gaia} mission and data processing can be found in \citet{DR4-DPACP-297} and at \url{https://gea.esac.esa.int/archive/documentation/GDR4/Miscellaneous/sec_acknowl}. Instructions for how to acknowledge the use of {\it Gaia} data are given at \url{https://www.cosmos.esa.int/web/gaia-users/credits}.
\end{acknowledgements}

\bibliographystyle{aa}
\bibliography{biblio.bib,dr4_ref_complete_link.bib}

@dataset{El-Badry-catalog2023,
       author = {{El-Badry}, K. and {Rix}, H.-W.},
        title = "{VizieR Online Data Catalog: Gaia wide binaries}",
 howpublished = {VizieR On-line Data Catalog: J/MNRAS/480/4884.},
         year = 2023,
        month = sep,
          eid = {J/MNRAS/480/4884},
    publisher = {CDS},
       adsurl = {https://scixplorer.org/abs/2023yCat..74804884E}
}

@ARTICLE{Holl2023_BIC,
       author = {{Holl}, B. and {Sozzetti}, A. and {Sahlmann}, J. and {Giacobbe}, P. and {S{\'e}gransan}, D. and {Unger}, N. and {Delisle}, J.-B. and {Barbato}, D. and {Lattanzi}, M.~G. and {Morbidelli}, R. and et al.},
        title = "{Gaia Data Release 3. Astrometric orbit determination with Markov chain Monte Carlo and genetic algorithms: Systems with stellar, sub-stellar, and planetary mass companions}",
      journal = {\aap},
         year = 2023,
        month = jun,
       volume = {674},
          eid = {A10},
        pages = {A10},
          doi = {10.1051/0004-6361/202244161},
archivePrefix = {arXiv},
       eprint = {2206.05439},
 primaryClass = {astro-ph.EP},
       adsurl = {https://scixplorer.org/abs/2023A&A...674A..10H}
}

@article{DR4-DPACP-216,
	author = {{Arenou}, F. and {et al.}},
	title = "{Gaia Data Release 4: Astrometric binaries}",
	year = 2026,
	journal = {in prep.}
}

@article{DR4-DPACP-207,
        author = {{Lindegren}, L. and {Torra}, F. and {Ramos-Lerate}, M. and {et al.}},
        title = "{Gaia Data Release 4: A tentative recipy for the parallax bias versus magnitude, colour, and position}",
        year = 2026,
        journal = {submitted}
}

@ARTICLE{Hubrig2001,
       author = {{Hubrig}, S. and {Le Mignant}, D. and {North}, P. and {Krautter}, J.},
        title = "{Search for low-mass PMS companions around X-ray selected late B stars}",
      journal = {\aap},
         year = 2001,
        month = jun,
       volume = {372},
        pages = {152-164},
          doi = {10.1051/0004-6361:20010452},
archivePrefix = {arXiv},
       eprint = {astro-ph/0103201},
 primaryClass = {astro-ph},
       adsurl = {https://scixplorer.org/abs/2001A&A...372..152H}
}

@ARTICLE{Tokovinin2024,
       author = {{Tokovinin}, Andrei},
        title = "{Orbits of Binary Stars: from Visual Measures to Speckle Interferometry}",
      journal = {\aj},
         year = 2024,
        month = nov,
       volume = {168},
       number = {5},
          eid = {190},
        pages = {190},
          doi = {10.3847/1538-3881/ad72e5},
archivePrefix = {arXiv},
       eprint = {2408.12376},
 primaryClass = {astro-ph.SR},
       adsurl = {https://scixplorer.org/abs/2024AJ....168..190T}
}

@ARTICLE{Mason2023,
       author = {{Mason}, Brian D. and {Tokovinin}, Andrei and {Mendez}, Rene A. and {Costa}, Edgardo},
        title = "{Speckle Interferometry at SOAR in 2022}",
      journal = {\aj},
         year = 2023,
        month = oct,
       volume = {166},
       number = {4},
          eid = {139},
        pages = {139},
          doi = {10.3847/1538-3881/acedaf},
archivePrefix = {arXiv},
       eprint = {2405.10071},
 primaryClass = {astro-ph.SR},
       adsurl = {https://ui.adsabs.harvard.edu/abs/2023AJ....166..139M}
}

@article{DR4-DPACP-208,
	author = {{Hernandez}, J. and {Lindegren}, L. and {Klioner}, S. and {Bastian}, U. },
	title = "{Gaia Data Release 4: The astrometric solution}",
	year = 2026,
	journal = {submitted}
}

@ARTICLE{Panuzzo2024,
       author = {{Gaia Collaboration} and {Panuzzo}, P. and {Mazeh}, T. and {Arenou}, F. and {Holl}, B. and {Caffau}, E. and {Jorissen}, A. and {Babusiaux}, C. and {Gavras}, P. and {Sahlmann}, J. and {Bastian}, U. and {Wyrzykowski}, {\L}. and {Eyer}, L. and {Leclerc}, N. and {et al.}},
        title = "{Discovery of a dormant 33 solar-mass black hole in pre-release Gaia astrometry}",
      journal = {\aap},
         year = 2024,
        month = jun,
       volume = {686},
          eid = {L2},
        pages = {L2},
          doi = {10.1051/0004-6361/202449763},
archivePrefix = {arXiv},
       eprint = {2404.10486},
 primaryClass = {astro-ph.GA},
       adsurl = {https://ui.adsabs.harvard.edu/abs/2024A&A...686L...2G}
}

@article{DR4-DPACP-234,
	author = {{Babusiaux}, C. and {Jorissen}, A. and {Dsilva}, K.and {Arenou}, F. and {Creevey}, O. and {et al.}},
	title = "{Gaia Data Release 4: The mass-luminosity relation}",
	year = 2026,
	journal = {in prep.}
}

@ARTICLE{Eker2018,
       author = {{Eker}, Z. and {Bak{\i}{\textcommabelow s}}, V. and {Bilir}, S. and {Soydugan}, F. and {Steer}, I. and {Soydugan}, E. and {Bak{\i}{\textcommabelow s}}, H. and {Ali{\c{c}}avu{\textcommabelow s}}, F. and {Aslan}, G. and {Alpsoy}, M.},
        title = "{Interrelated main-sequence mass-luminosity, mass-radius, and mass-effective temperature relations}",
      journal = {\mnras},
         year = 2018,
        month = oct,
       volume = {479},
       number = {4},
        pages = {5491-5511},
          doi = {10.1093/mnras/sty1834},
archivePrefix = {arXiv},
       eprint = {1807.02568},
 primaryClass = {astro-ph.SR},
       adsurl = {https://ui.adsabs.harvard.edu/abs/2018MNRAS.479.5491E}
}

@ARTICLE{TychoDSC,
       author = {{Fabricius}, C. and {H{\o}g}, E. and {Makarov}, V.~V. and {Mason}, B.~D. and {Wycoff}, G.~L. and {Urban}, S.~E.},
        title = "{The Tycho double star catalogue}",
      journal = {\aap},
         year = 2002,
        month = mar,
       volume = {384},
        pages = {180-189},
          doi = {10.1051/0004-6361:20011822},
       adsurl = {https://ui.adsabs.harvard.edu/abs/2002A&A...384..180F}
}

@ARTICLE{Tokovinin2026,
       author = {{Tokovinin}, Andrei and {Mason}, Brian D. and {Mendez}, Rene A. and {Costa}, Edgardo},
        title = "{Speckle Interferometry at SOAR in 2024 and 2025}",
      journal = {\aj},
         year = 2026,
        month = jul,
       volume = {172},
       number = {1},
          eid = {8},
        pages = {8},
          doi = {10.3847/1538-3881/ae6cf5},
archivePrefix = {arXiv},
       eprint = {2605.01487},
 primaryClass = {astro-ph.SR},
       adsurl = {https://ui.adsabs.harvard.edu/abs/2026AJ....172....8T}
}

@ARTICLE{El-Badry2024,
       author = {{El-Badry}, Kareem},
        title = "{Gaia's binary star renaissance}",
      journal = {\nar},
         year = 2024,
        month = jun,
       volume = {98},
          eid = {101694},
        pages = {101694},
          doi = {10.1016/j.newar.2024.101694},
archivePrefix = {arXiv},
       eprint = {2403.12146},
 primaryClass = {astro-ph.SR},
       adsurl = {https://ui.adsabs.harvard.edu/abs/2024NewAR..9801694E}
}

@ARTICLE{El-Badry2021,
       author = {{El-Badry}, Kareem and {Rix}, Hans-Walter and {Heintz}, Tyler M.},
        title = "{A million binaries from Gaia eDR3: sample selection and validation of Gaia parallax uncertainties}",
      journal = {\mnras},
         year = 2021,
        month = sep,
       volume = {506},
       number = {2},
        pages = {2269-2295},
          doi = {10.1093/mnras/stab323},
archivePrefix = {arXiv},
       eprint = {2101.05282},
 primaryClass = {astro-ph.SR},
       adsurl = {https://ui.adsabs.harvard.edu/abs/2021MNRAS.506.2269E}
}

@ARTICLE{Holl2023,
       author = {{Holl}, B. and {Fabricius}, C. and {Portell}, J. and {Lindegren}, L. and {Panuzzo}, P. and {Bernet}, M. and {Casta{\~n}eda}, J. and {Jevardat de Fombelle}, G. and {Audard}, M. and {Ducourant}, C. and {Harrison}, D.~L. and {Evans}, D.~W. and {Busso}, G. and {Sozzetti}, A. and {Gosset}, E. and {Arenou}, F. and {De Angeli}, F. and {Riello}, M. and {Eyer}, L. and {Rimoldini}, L. and {Gavras}, P. and {Mowlavi}, N. and {Nienartowicz}, K. and {Lecoeur-Ta{\"\i}bi}, I. and {Garc{\'\i}a-Lario}, P. and {Pourbaix}, D.},
        title = "{Gaia Data Release 3. Gaia scan-angle-dependent signals and spurious periods}",
      journal = {\aap},
         year = 2023,
        month = jun,
       volume = {674},
          eid = {A25},
        pages = {A25},
          doi = {10.1051/0004-6361/202245353},
archivePrefix = {arXiv},
       eprint = {2212.11971},
 primaryClass = {astro-ph.IM},
       adsurl = {https://ui.adsabs.harvard.edu/abs/2023A&A...674A..25H}
}

@ARTICLE{Moe2017,
       author = {{Moe}, Maxwell and {Di Stefano}, Rosanne},
        title = "{Mind Your Ps and Qs: The Interrelation between Period (P) and Mass-ratio (Q) Distributions of Binary Stars}",
      journal = {\apjs},
         year = 2017,
        month = jun,
       volume = {230},
       number = {2},
          eid = {15},
        pages = {15},
          doi = {10.3847/1538-4365/aa6fb6},
archivePrefix = {arXiv},
       eprint = {1606.05347},
 primaryClass = {astro-ph.SR},
       adsurl = {https://ui.adsabs.harvard.edu/abs/2017ApJS..230...15M}
}

@INPROCEEDINGS{Oudmaijer2014,
       author = {{Oudmaijer}, R.~D. and {de Wit}, W.-J.},
        title = "{Star Formation at milli-arcsecond resolution}",
    booktitle = {EAS Publications Series},
         year = 2014,
       series = {EAS Publications Series},
       volume = {69-70},
        month = sep,
    publisher = {EDP},
        pages = {319-331},
          doi = {10.1051/eas/1569019},
archivePrefix = {arXiv},
       eprint = {1511.06130},
 primaryClass = {astro-ph.SR},
       adsurl = {https://ui.adsabs.harvard.edu/abs/2014EAS....69..319O}
}

@ARTICLE{Sana2012,
       author = {{Sana}, H. and {de Mink}, S.~E. and {de Koter}, A. and {Langer}, N. and {Evans}, C.~J. and {Gieles}, M. and {Gosset}, E. and {Izzard}, R.~G. and {Le Bouquin}, J.-B. and {Schneider}, F.~R.~N.},
        title = "{Binary Interaction Dominates the Evolution of Massive Stars}",
      journal = {Science},
         year = 2012,
        month = jul,
       volume = {337},
       number = {6093},
        pages = {444},
          doi = {10.1126/science.1223344},
archivePrefix = {arXiv},
       eprint = {1207.6397},
 primaryClass = {astro-ph.SR},
       adsurl = {https://ui.adsabs.harvard.edu/abs/2012Sci...337..444S}
}

@ARTICLE{Duchene2013,
       author = {{Duch{\^e}ne}, Gaspard and {Kraus}, Adam},
        title = "{Stellar Multiplicity}",
      journal = {\araa},
         year = 2013,
        month = aug,
       volume = {51},
       number = {1},
        pages = {269-310},
          doi = {10.1146/annurev-astro-081710-102602},
archivePrefix = {arXiv},
       eprint = {1303.3028},
 primaryClass = {astro-ph.SR},
       adsurl = {https://ui.adsabs.harvard.edu/abs/2013ARA&A..51..269D}
}

@ARTICLE{Raghavan2010,
       author = {{Raghavan}, Deepak and {McAlister}, Harold A. and {Henry}, Todd J. and {Latham}, David W. and {Marcy}, Geoffrey W. and {Mason}, Brian D. and {Gies}, Douglas R. and {White}, Russel J. and {ten Brummelaar}, Theo A.},
        title = "{A Survey of Stellar Families: Multiplicity of Solar-type Stars}",
      journal = {\apjs},
         year = 2010,
        month = sep,
       volume = {190},
       number = {1},
        pages = {1-42},
          doi = {10.1088/0067-0049/190/1/1},
archivePrefix = {arXiv},
       eprint = {1007.0414},
 primaryClass = {astro-ph.SR},
       adsurl = {https://ui.adsabs.harvard.edu/abs/2010ApJS..190....1R}
}

@MISC{Pourbaix2022,
       author = {{Pourbaix}, D. and {Arenou}, F. and {Gavras}, P. and {Gosset}, {\'E}. and {Halbwachs}, J.-L. and {Siopis}, C. and {Sozzetti}, A. and {Bauchet}, N. and {Damerdji}, Y. and {Delchambre}, L. and {Delisle}, J.-B. and {Giacobbe}, P. and {Holl}, B. and {Jorissen}, A. and {Lattanzi}, M.~G. and {Leclerc}, N. and {Morel}, T. and {Sadowski}, G. and {Sahlmann}, J. and {Segransan}, D.},
        title = "{Gaia DR3 documentation Chapter 7: Non-single stars}",
 howpublished = {Gaia DR3 documentation, European Space Agency; Gaia Data Processing and Analysis Consortium. Online at https://gea.esac.esa.int/archive/documentation/GDR3/index.html, id. 7},
         year = 2022,
        month = jun,
          eid = {7},
        pages = {7},
       adsurl = {https://ui.adsabs.harvard.edu/abs/2022gdr3.reptE...7P}
}

@ARTICLE{Arenou2023,
       author = {{Gaia Collaboration} and {Arenou}, F. and {Babusiaux}, C. and {Barstow}, M.~A. and {Faigler}, S. and {Jorissen}, A. and {Kervella}, P. and {Mazeh}, T. and {Mowlavi}, N. and {Panuzzo}, P. and {Sahlmann}, J. and {Shahaf}, S. and {Sozzetti}, A. and {Bauchet}, N. and {Damerdji}, Y. and {Gavras}, P. and {Giacobbe}, P. and {Gosset}, E. and {Halbwachs}, J.-L. and {Holl}, B. and {Lattanzi}, M.~G. and {Leclerc}, N. and {Morel}, T. and {Pourbaix}, D. and {Re Fiorentin}, P. and {Sadowski}, G. and {S{\'e}gransan}, D. and {Siopis}, C. and {Teyssier}, D. and {Zwitter}, T. and {Planquart}, L. and {Brown}, A.~G.~A. and {Vallenari}, A. and {Prusti}, T. and {de Bruijne}, J.~H.~J. and {Biermann}, M. and {Creevey}, O.~L. and {Ducourant}, C. and {Evans}, D.~W. and {Eyer}, L. and {Guerra}, R. and {Hutton}, A. and {Jordi}, C. and {Klioner}, S.~A. and {Lammers}, U.~L. and {Lindegren}, L. and {Luri}, X. and {Mignard}, F. and {Panem}, C. and {Randich}, S. and {Sartoretti}, P. and {Soubiran}, C. and {Tanga}, P. and {Walton}, N.~A. and {Bailer-Jones}, C.~A.~L. and {Bastian}, U. and {Drimmel}, R. and {Jansen}, F. and {Katz}, D. and {van Leeuwen}, F. and {Bakker}, J. and {Cacciari}, C. and {Casta{\~n}eda}, J. and {De Angeli}, F. and {Fabricius}, C. and {Fouesneau}, M. and {Fr{\'e}mat}, Y. and {Galluccio}, L. and {Guerrier}, A. and {Heiter}, U. and {Masana}, E. and {Messineo}, R. and {Nicolas}, C. and {Nienartowicz}, K. and {Pailler}, F. and {Riclet}, F. and {Roux}, W. and {Seabroke}, G.~M. and {Sordo}, R. and {Th{\'e}venin}, F. and {Gracia-Abril}, G. and {Portell}, J. and {Altmann}, M. and {Andrae}, R. and {Audard}, M. and {Bellas-Velidis}, I. and {Benson}, K. and {Berthier}, J. and {Blomme}, R. and {Burgess}, P.~W. and {Busonero}, D. and {Busso}, G. and {C{\'a}novas}, H. and {Carry}, B. and {Cellino}, A. and {Cheek}, N. and {Clementini}, G. and {Davidson}, M. and {de Teodoro}, P. and {Nu{\~n}ez Campos}, M. and {Delchambre}, L. and {Dell'Oro}, A. and {Esquej}, P. and {Fern{\'a}ndez-Hern{\'a}ndez}, J. and {Fraile}, E. and {Garabato}, D. and {Garc{\'\i}a-Lario}, P. and {Haigron}, R. and {Hambly}, N.~C. and {Harrison}, D.~L. and {Hern{\'a}ndez}, J. and {Hestroffer}, D. and {Hodgkin}, S.~T. and {Jan{\ss}en}, K. and {Jevardat de Fombelle}, G. and {Jordan}, S. and {Krone-Martins}, A. and {Lanzafame}, A.~C. and {L{\"o}ffler}, W. and {Marchal}, O. and {Marrese}, P.~M. and {Moitinho}, A. and {Muinonen}, K. and {Osborne}, P. and {Pancino}, E. and {Pauwels}, T. and {Recio-Blanco}, A. and {Reyl{\'e}}, C. and {Riello}, M. and {Rimoldini}, L. and {Roegiers}, T. and {Rybizki}, J. and {Sarro}, L.~M. and {Smith}, M. and {Utrilla}, E. and {van Leeuwen}, M. and {Abbas}, U. and {{\'A}brah{\'a}m}, P. and {Abreu Aramburu}, A. and {Aerts}, C. and {Aguado}, J.~J. and {Ajaj}, M. and {Aldea-Montero}, F. and {Altavilla}, G. and {{\'A}lvarez}, M.~A. and {Alves}, J. and {Anders}, F. and {Anderson}, R.~I. and {Anglada Varela}, E. and {Antoja}, T. and {Baines}, D. and {Baker}, S.~G. and {Balaguer-N{\'u}{\~n}ez}, L. and {Balbinot}, E. and {Balog}, Z. and {Barache}, C. and {Barbato}, D. and {Barros}, M. and {Bartolom{\'e}}, S. and {Bassilana}, J.-L. and {Becciani}, U. and {Bellazzini}, M. and {Berihuete}, A. and {Bernet}, M. and {Bertone}, S. and {Bianchi}, L. and {Binnenfeld}, A. and {Blanco-Cuaresma}, S. and {Blazere}, A. and {Boch}, T. and {Bombrun}, A. and {Bossini}, D. and {Bouquillon}, S. and {Bragaglia}, A. and {Bramante}, L. and {Breedt}, E. and {Bressan}, A. and {Brouillet}, N. and {Brugaletta}, E. and {Bucciarelli}, B. and {Burlacu}, A. and {Butkevich}, A.~G. and {Buzzi}, R. and {Caffau}, E. and {Cancelliere}, R. and {Cantat-Gaudin}, T. and {Carballo}, R. and {Carlucci}, T. and {Carnerero}, M.~I. and {Carrasco}, J.~M. and {Casamiquela}, L. and {Castellani}, M. and {Castro-Ginard}, A. and {Chaoul}, L. and {Charlot}, P. and {Chemin}, L. and {Chiaramida}, V. and {Chiavassa}, A. and {Chornay}, N. and {Comoretto}, G.},
        title = "{Gaia Data Release 3. Stellar multiplicity, a teaser for the hidden treasure}",
      journal = {\aap},
         year = 2023,
        month = jun,
       volume = {674},
          eid = {A34},
        pages = {A34},
          doi = {10.1051/0004-6361/202243782},
archivePrefix = {arXiv},
       eprint = {2206.05595},
 primaryClass = {astro-ph.SR},
       adsurl = {https://ui.adsabs.harvard.edu/abs/2023A&A...674A..34G}
}

@ARTICLE{Halbwachs2023,
       author = {{Halbwachs}, Jean-Louis and {Pourbaix}, Dimitri and {Arenou}, Fr{\'e}d{\'e}ric and {Galluccio}, Laurent and {Guillout}, Patrick and {Bauchet}, Nathalie and {Marchal}, Olivier and {Sadowski}, Gilles and {Teyssier}, David},
        title = "{Gaia Data Release 3. Astrometric binary star processing}",
      journal = {\aap},
         year = 2023,
        month = jun,
       volume = {674},
          eid = {A9},
        pages = {A9},
          doi = {10.1051/0004-6361/202243969},
archivePrefix = {arXiv},
       eprint = {2206.05726},
 primaryClass = {astro-ph.SR},
       adsurl = {https://ui.adsabs.harvard.edu/abs/2023A&A...674A...9H}
}

@ARTICLE{Gosset2025,
       author = {{Gosset}, E. and {Damerdji}, Y. and {Morel}, T. and {Delchambre}, L. and {Halbwachs}, J.-L. and {Sadowski}, G. and {Pourbaix}, D. and {Sozzetti}, A. and {Panuzzo}, P. and {Arenou}, F.},
        title = "{Gaia Data Release 3: Spectroscopic binary-star orbital solutions: The SB1 processing chain}",
      journal = {\aap},
         year = 2025,
        month = jan,
       volume = {693},
          eid = {A124},
        pages = {A124},
          doi = {10.1051/0004-6361/202450600},
archivePrefix = {arXiv},
       eprint = {2410.14372},
 primaryClass = {astro-ph.SR},
       adsurl = {https://ui.adsabs.harvard.edu/abs/2025A&A...693A.124G}
}

@ARTICLE{2016A&A...595A...1G,
       author = {{Gaia Collaboration} and {Prusti}, T. and {de Bruijne}, J.~H.~J. and {Brown}, A.~G.~A. and {Vallenari}, A. and {Babusiaux}, C. and {Bailer-Jones}, C.~A.~L. and {Bastian}, U. and {Biermann}, M. and {Evans}, D.~W. and {Eyer}, L. and {Jansen}, F. and {Jordi}, C. and {Klioner}, S.~A. and {Lammers}, U. and {Lindegren}, L. and {Luri}, X. and {Mignard}, F. and {Milligan}, D.~J. and {Panem}, C. and {Poinsignon}, V. and {Pourbaix}, D. and {Randich}, S. and {Sarri}, G. and {Sartoretti}, P. and {Siddiqui}, H.~I. and {Soubiran}, C. and {Valette}, V. and {van Leeuwen}, F. and {Walton}, N.~A. and {Aerts}, C. and {Arenou}, F. and {Cropper}, M. and {Drimmel}, R. and {H{\o}g}, E. and {Katz}, D. and {Lattanzi}, M.~G. and {O'Mullane}, W. and {Grebel}, E.~K. and {Holland}, A.~D. and {Huc}, C. and {Passot}, X. and {Bramante}, L. and {Cacciari}, C. and {Casta{\~n}eda}, J. and {Chaoul}, L. and {Cheek}, N. and {De Angeli}, F. and {Fabricius}, C. and {Guerra}, R. and {Hern{\'a}ndez}, J. and {Jean-Antoine-Piccolo}, A. and {Masana}, E. and {Messineo}, R. and {Mowlavi}, N. and {Nienartowicz}, K. and {Ord{\'o}{\~n}ez-Blanco}, D. and {Panuzzo}, P. and {Portell}, J. and {Richards}, P.~J. and {Riello}, M. and {Seabroke}, G.~M. and {Tanga}, P. and {Th{\'e}venin}, F. and {Torra}, J. and {Els}, S.~G. and {Gracia-Abril}, G. and {Comoretto}, G. and {Garcia-Reinaldos}, M. and {Lock}, T. and {Mercier}, E. and {Altmann}, M. and {Andrae}, R. and {Astraatmadja}, T.~L. and {Bellas-Velidis}, I. and {Benson}, K. and {Berthier}, J. and {Blomme}, R. and {Busso}, G. and {Carry}, B. and {Cellino}, A. and {Clementini}, G. and {Cowell}, S. and {Creevey}, O. and {Cuypers}, J. and {Davidson}, M. and {De Ridder}, J. and {de Torres}, A. and {Delchambre}, L. and {Dell'Oro}, A. and {Ducourant}, C. and {Fr{\'e}mat}, Y. and {Garc{\'\i}a-Torres}, M. and {Gosset}, E. and {Halbwachs}, J.-L. and {Hambly}, N.~C. and {Harrison}, D.~L. and {Hauser}, M. and {Hestroffer}, D. and {Hodgkin}, S.~T. and {Huckle}, H.~E. and {Hutton}, A. and {Jasniewicz}, G. and {Jordan}, S. and {Kontizas}, M. and {Korn}, A.~J. and {Lanzafame}, A.~C. and {Manteiga}, M. and {Moitinho}, A. and {Muinonen}, K. and {Osinde}, J. and {Pancino}, E. and {Pauwels}, T. and {Petit}, J.-M. and {Recio-Blanco}, A. and {Robin}, A.~C. and {Sarro}, L.~M. and {Siopis}, C. and {Smith}, M. and {Smith}, K.~W. and {Sozzetti}, A. and {Thuillot}, W. and {van Reeven}, W. and {Viala}, Y. and {Abbas}, U. and {Abreu Aramburu}, A. and {Accart}, S. and {Aguado}, J.~J. and {Allan}, P.~M. and {Allasia}, W. and {Altavilla}, G. and {{\'A}lvarez}, M.~A. and {Alves}, J. and {Anderson}, R.~I. and {Andrei}, A.~H. and {Anglada Varela}, E. and {Antiche}, E. and {Antoja}, T. and {Ant{\'o}n}, S. and {Arcay}, B. and {Atzei}, A. and {Ayache}, L. and {Bach}, N. and {Baker}, S.~G. and {Balaguer-N{\'u}{\~n}ez}, L. and {Barache}, C. and {Barata}, C. and {Barbier}, A. and {Barblan}, F. and {Baroni}, M. and {Barrado y Navascu{\'e}s}, D. and {Barros}, M. and {Barstow}, M.~A. and {Becciani}, U. and {Bellazzini}, M. and {Bellei}, G. and {Bello Garc{\'\i}a}, A. and {Belokurov}, V. and {Bendjoya}, P. and {Berihuete}, A. and {Bianchi}, L. and {Bienaym{\'e}}, O. and {Billebaud}, F. and {Blagorodnova}, N. and {Blanco-Cuaresma}, S. and {Boch}, T. and {Bombrun}, A. and {Borrachero}, R. and {Bouquillon}, S. and {Bourda}, G. and {Bouy}, H. and {Bragaglia}, A. and {Breddels}, M.~A. and {Brouillet}, N. and {Br{\"u}semeister}, T. and {Bucciarelli}, B. and {Budnik}, F. and {Burgess}, P. and {Burgon}, R. and {Burlacu}, A. and {Busonero}, D. and {Buzzi}, R. and {Caffau}, E. and {Cambras}, J. and {Campbell}, H. and {Cancelliere}, R. and {Cantat-Gaudin}, T. and {Carlucci}, T. and {Carrasco}, J.~M. and {Castellani}, M. and {Charlot}, P. and {Charnas}, J. and {Charvet}, P. and {Chassat}, F. and {Chiavassa}, A. and {Clotet}, M. and {Cocozza}, G. and {Collins}, R.~S. and {Collins}, P. and {Costigan}, G.},
        title = "{The Gaia mission}",
      journal = {\aap},
         year = 2016,
        month = nov,
       volume = {595},
          eid = {A1},
        pages = {A1},
          doi = {10.1051/0004-6361/201629272},
archivePrefix = {arXiv},
       eprint = {1609.04153},
 primaryClass = {astro-ph.IM},
       adsurl = {https://ui.adsabs.harvard.edu/abs/2016A&A...595A...1G}
}

@ARTICLE{Creevey2023,
       author = {{Gaia Collaboration} and {Creevey}, O.~L. and {Sarro}, L.~M. and {Lobel}, A. and {Pancino}, E. and {Andrae}, R. and {Smart}, R.~L. and {Clementini}, G. and {Heiter}, U. and {Korn}, A.~J. and {Fouesneau}, M. and {Fr{\'e}mat}, Y. and {De Angeli}, F. and {Vallenari}, A. and {Harrison}, D.~L. and {Th{\'e}venin}, F. and {Reyl{\'e}}, C. and {Sordo}, R. and {Garofalo}, A. and {Brown}, A.~G.~A. and {Eyer}, L. and {Prusti}, T. and {de Bruijne}, J.~H.~J. and {Arenou}, F. and {Babusiaux}, C. and {Biermann}, M. and {Ducourant}, C. and {Evans}, D.~W. and {Guerra}, R. and {Hutton}, A. and {Jordi}, C. and {Klioner}, S.~A. and {Lammers}, U.~L. and {Lindegren}, L. and {Luri}, X. and {Mignard}, F. and {Panem}, C. and {Pourbaix}, D. and {Randich}, S. and {Sartoretti}, P. and {Soubiran}, C. and {Tanga}, P. and {Walton}, N.~A. and {Bailer-Jones}, C.~A.~L. and {Bastian}, U. and {Drimmel}, R. and {Jansen}, F. and {Katz}, D. and {Lattanzi}, M.~G. and {van Leeuwen}, F. and {Bakker}, J. and {Cacciari}, C. and {Casta{\~n}eda}, J. and {Fabricius}, C. and {Galluccio}, L. and {Guerrier}, A. and {Masana}, E. and {Messineo}, R. and {Mowlavi}, N. and {Nicolas}, C. and {Nienartowicz}, K. and {Pailler}, F. and {Panuzzo}, P. and {Riclet}, F. and {Roux}, W. and {Seabroke}, G.~M. and {Gracia-Abril}, G. and {Portell}, J. and {Teyssier}, D. and {Altmann}, M. and {Audard}, M. and {Bellas-Velidis}, I. and {Benson}, K. and {Berthier}, J. and {Blomme}, R. and {Burgess}, P.~W. and {Busonero}, D. and {Busso}, G. and {C{\'a}novas}, H. and {Carry}, B. and {Cellino}, A. and {Cheek}, N. and {Damerdji}, Y. and {Davidson}, M. and {de Teodoro}, P. and {Nu{\~n}ez Campos}, M. and {Delchambre}, L. and {Dell'Oro}, A. and {Esquej}, P. and {Fern{\'a}ndez-Hern{\'a}ndez}, J. and {Fraile}, E. and {Garabato}, D. and {Garc{\'\i}a-Lario}, P. and {Gosset}, E. and {Haigron}, R. and {Halbwachs}, J.-L. and {Hambly}, N.~C. and {Hern{\'a}ndez}, J. and {Hestroffer}, D. and {Hodgkin}, S.~T. and {Holl}, B. and {Jan{\ss}en}, K. and {Jevardat de Fombelle}, G. and {Jordan}, S. and {Krone-Martins}, A. and {Lanzafame}, A.~C. and {L{\"o}ffler}, W. and {Marchal}, O. and {Marrese}, P.~M. and {Moitinho}, A. and {Muinonen}, K. and {Osborne}, P. and {Pauwels}, T. and {Recio-Blanco}, A. and {Riello}, M. and {Rimoldini}, L. and {Roegiers}, T. and {Rybizki}, J. and {Siopis}, C. and {Smith}, M. and {Sozzetti}, A. and {Utrilla}, E. and {van Leeuwen}, M. and {Abbas}, U. and {{\'A}brah{\'a}m}, P. and {Abreu Aramburu}, A. and {Aerts}, C. and {Aguado}, J.~J. and {Ajaj}, M. and {Aldea-Montero}, F. and {Altavilla}, G. and {{\'A}lvarez}, M.~A. and {Alves}, J. and {Anders}, F. and {Anderson}, R.~I. and {Anglada Varela}, E. and {Antoja}, T. and {Baines}, D. and {Baker}, S.~G. and {Balaguer-N{\'u}{\~n}ez}, L. and {Balbinot}, E. and {Balog}, Z. and {Barache}, C. and {Barbato}, D. and {Barros}, M. and {Barstow}, M.~A. and {Bartolom{\'e}}, S. and {Bassilana}, J.-L. and {Bauchet}, N. and {Becciani}, U. and {Bellazzini}, M. and {Berihuete}, A. and {Bernet}, M. and {Bertone}, S. and {Bianchi}, L. and {Binnenfeld}, A. and {Blanco-Cuaresma}, S. and {Boch}, T. and {Bombrun}, A. and {Bossini}, D. and {Bouquillon}, S. and {Bragaglia}, A. and {Bramante}, L. and {Breedt}, E. and {Bressan}, A. and {Brouillet}, N. and {Brugaletta}, E. and {Bucciarelli}, B. and {Burlacu}, A. and {Butkevich}, A.~G. and {Buzzi}, R. and {Caffau}, E. and {Cancelliere}, R. and {Cantat-Gaudin}, T. and {Carballo}, R. and {Carlucci}, T. and {Carnerero}, M.~I. and {Carrasco}, J.~M. and {Casamiquela}, L. and {Castellani}, M. and {Castro-Ginard}, A. and {Chaoul}, L. and {Charlot}, P. and {Chemin}, L. and {Chiaramida}, V. and {Chiavassa}, A. and {Chornay}, N. and {Comoretto}, G. and {Contursi}, G. and {Cooper}, W.~J. and {Cornez}, T. and {Cowell}, S. and {Crifo}, F. and {Cropper}, M. and {Crosta}, M. and {Crowley}, C. and {Dafonte}, C. and {Dapergolas}, A. and {David}, P. and {de Laverny}, P.},
        title = "{Gaia Data Release 3. A golden sample of astrophysical parameters}",
      journal = {\aap},
         year = 2023,
        month = jun,
       volume = {674},
          eid = {A39},
        pages = {A39},
          doi = {10.1051/0004-6361/202243800},
archivePrefix = {arXiv},
       eprint = {2206.05870},
 primaryClass = {astro-ph.SR},
       adsurl = {https://ui.adsabs.harvard.edu/abs/2023A&A...674A..39G}
}

@ARTICLE{1989BAICz..40..394E,
       author = {{Eichhorn}, H.},
        title = "{Efficiency: A New Concept in Parameter Estimation}",
      journal = {Bulletin of the Astronomical Institutes of Czechoslovakia},
         year = 1989,
       month = nov,
       volume = {40},
        pages = {394},
       adsurl = {https://ui.adsabs.harvard.edu/abs/1989BAICz..40..394E}
}

@article{DR4-DPACP-297,
	author = {{Gaia Collaboration} and {Brown}, A. and {Vallenari}, A.},
	title = "{Gaia Data Release 4: content and properties}",
	year = 2026,
	journal = {in prep.}
}

@MISC{2026gdr4.reptE...1D,
       author = {{de Bruijne}, J. and {et al.}},
        title = "{Gaia DR4 documentation Chapter 1: Introduction}",
 howpublished = {Gaia DR4 documentation, European Space Agency; Gaia Data Processing and Analysis Consortium. Online at \url{https://gea.esac.esa.int/archive/documentation/GDR4/Introduction/chap_cu0int/index.html}, id. 1},
         year = 2026,
        month = dec,
          eid = {1},
        pages = {60},
       adsurl = {https://ui.adsabs.harvard.edu/abs/2026gdr4.reptE...1D}
}

@MISC{2026dr4reptE...3C,
       author = {{Casta{\~n}eda}, J. and {et al.}},
        title = "{Gaia DR4 documentation Chapter 3: Pre-processing}",
 howpublished = {Gaia DR4 documentation, European Space Agency; Gaia Data Processing and Analysis Consortium. Online at \url{https://gea.esac.esa.int/archive/documentation/GDR4/Data_processing/chap_cu3pre/index.html}, id. 3},
         year = 2026,
        month = dec,
          eid = {3},
        pages = {3},
       adsurl = {https://ui.adsabs.harvard.edu/abs/2026gdr4reptE...3C}
}

@MISC{2026gdr4.reptE..11A,
       author = {{Arenou}, F. and {et al.}},
        title = "{Gaia DR4 documentation Chapter 11: Non-single stars}",
 howpublished = {Gaia DR4 documentation, European Space Agency; Gaia Data Processing and Analysis Consortium. Online at \url{https://gea.esac.esa.int/archive/documentation/GDR4/Data_analysis/chap_cu4nss/index.html}, id. 11},
         year = 2026,
        month = dec,
          eid = {11},
        pages = {11},
       adsurl = {https://ui.adsabs.harvard.edu/abs/2026gdr4.reptE..11A}
}

@MISC{2026gdr4.reptE..25H,
       author = {{Hambly}, N. and {et al.}},
        title = "{Gaia DR4 documentation Chapter 25: Datamodel description}",
 howpublished = {Gaia DR4 documentation, European Space Agency; Gaia Data Processing and Analysis Consortium. Online at \url{https://gea.esac.esa.int/archive/documentation/GDR4/Gaia_archive/chap_datamodel/index.html}, id. 25},
         year = 2026,
        month = dec,
          eid = {25},
        pages = {25},
       adsurl = {https://ui.adsabs.harvard.edu/abs/2026gdr4.reptE..25H}
}

\nolinenumbers
\appendix
\nolinenumbers
\section{Sky maps and Galactic distributions per solution type}
\label{sec:appendix_skymaps}

\begin{figure*}[t]
\centering
\includegraphics[width=0.32\textwidth]{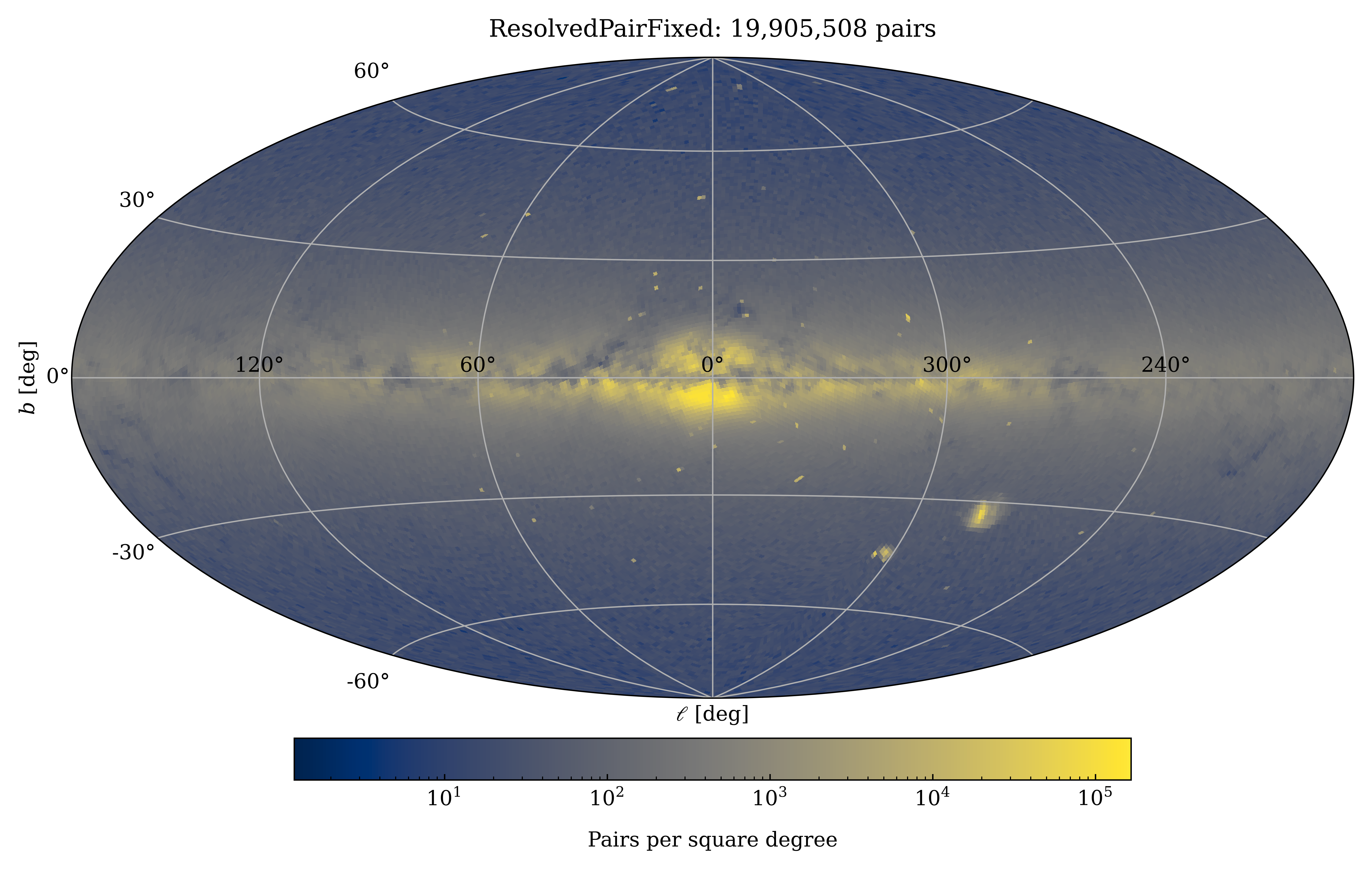}
\includegraphics[width=0.32\textwidth]{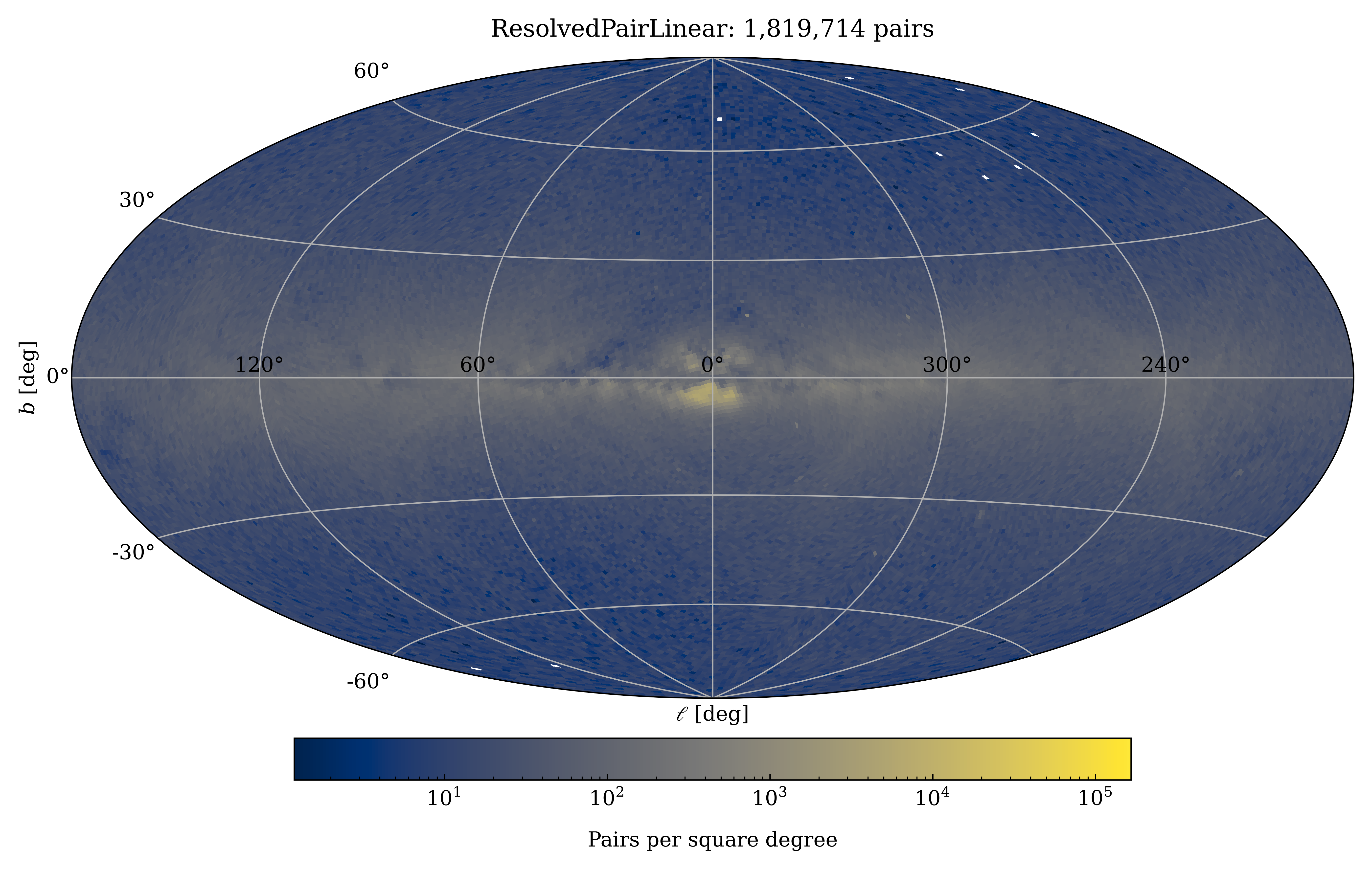}
\includegraphics[width=0.32\textwidth]{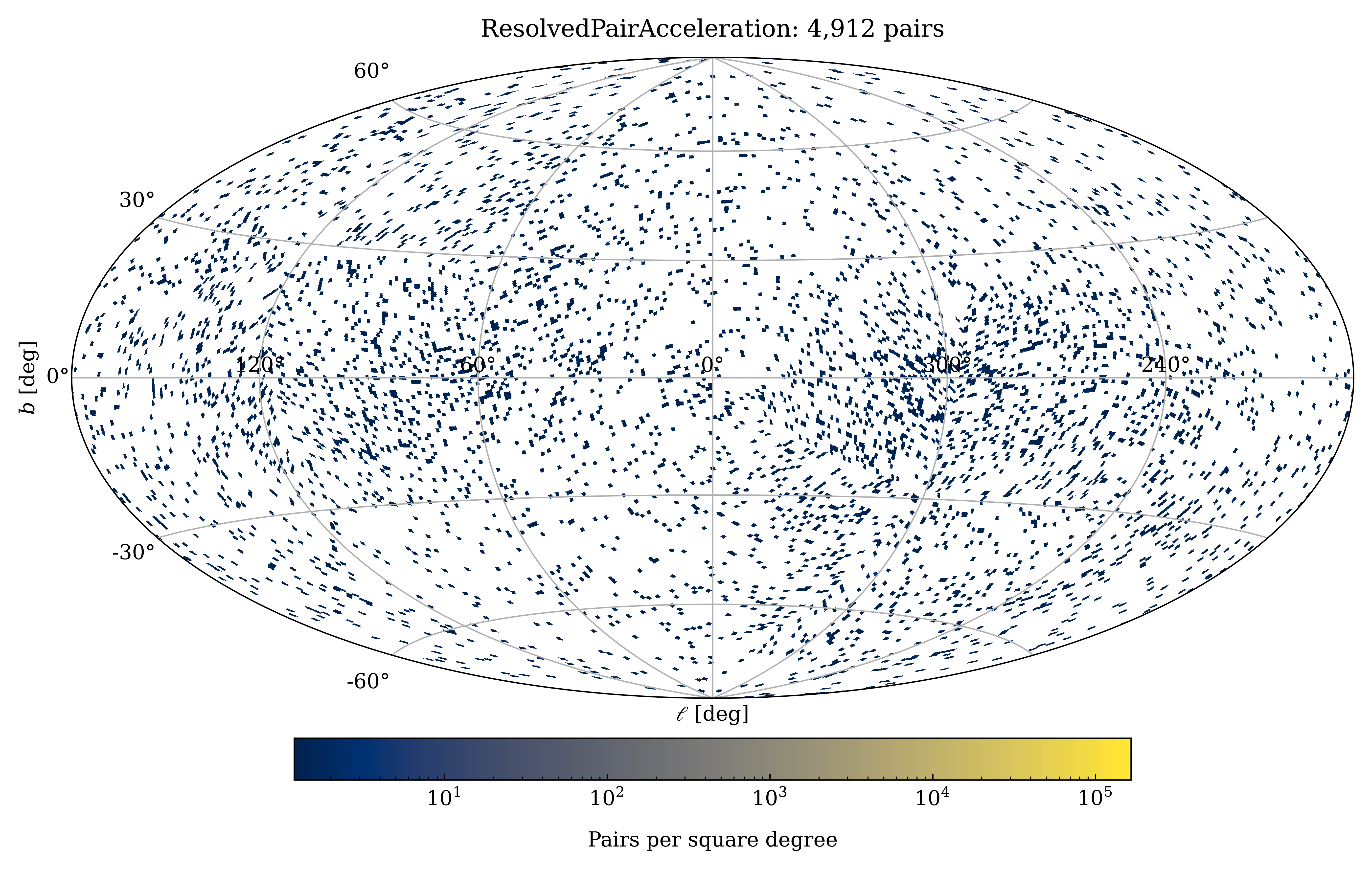}\\
\includegraphics[width=0.32\textwidth]{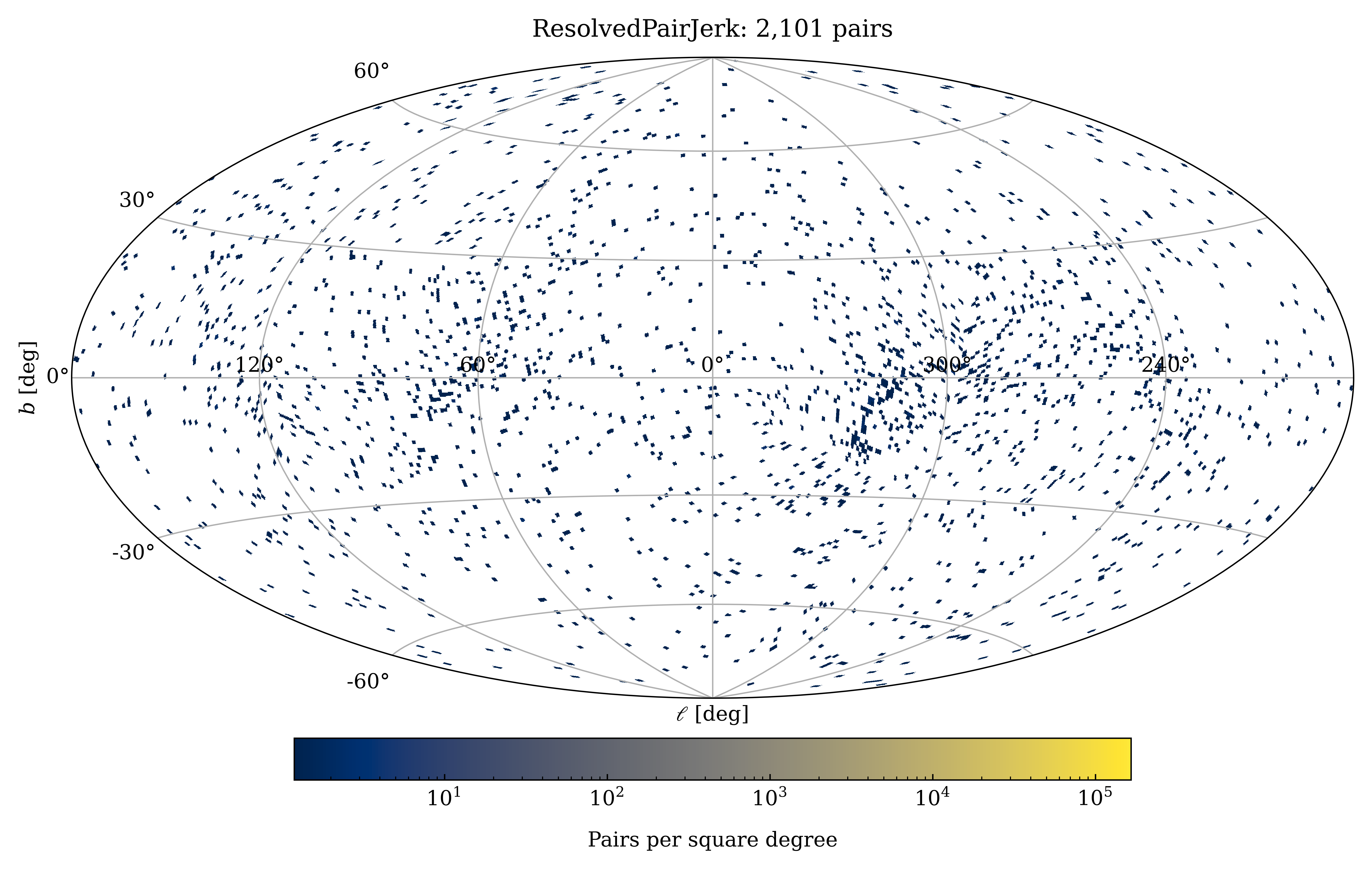}
\includegraphics[width=0.32\textwidth]{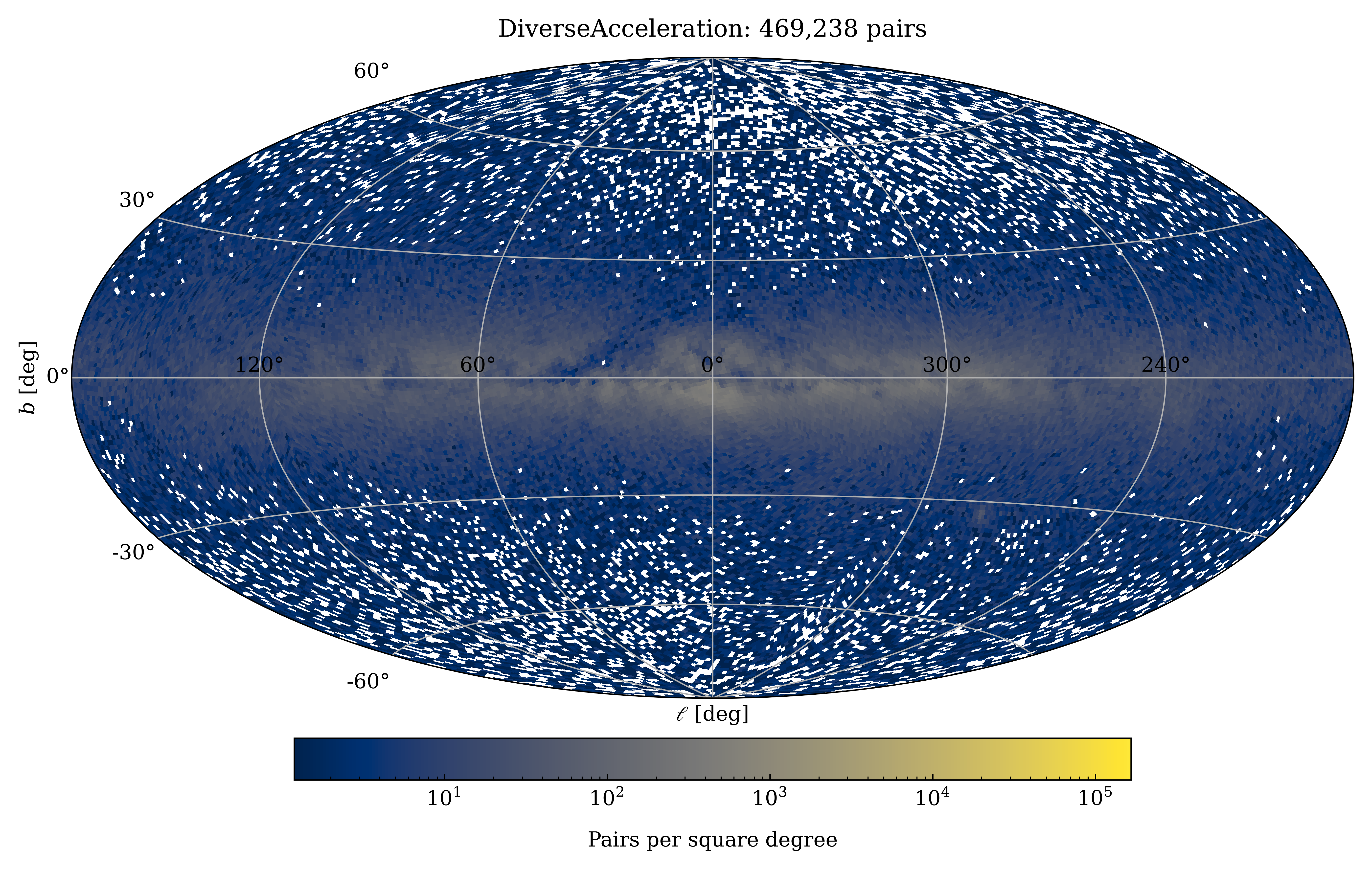}
\includegraphics[width=0.32\textwidth]{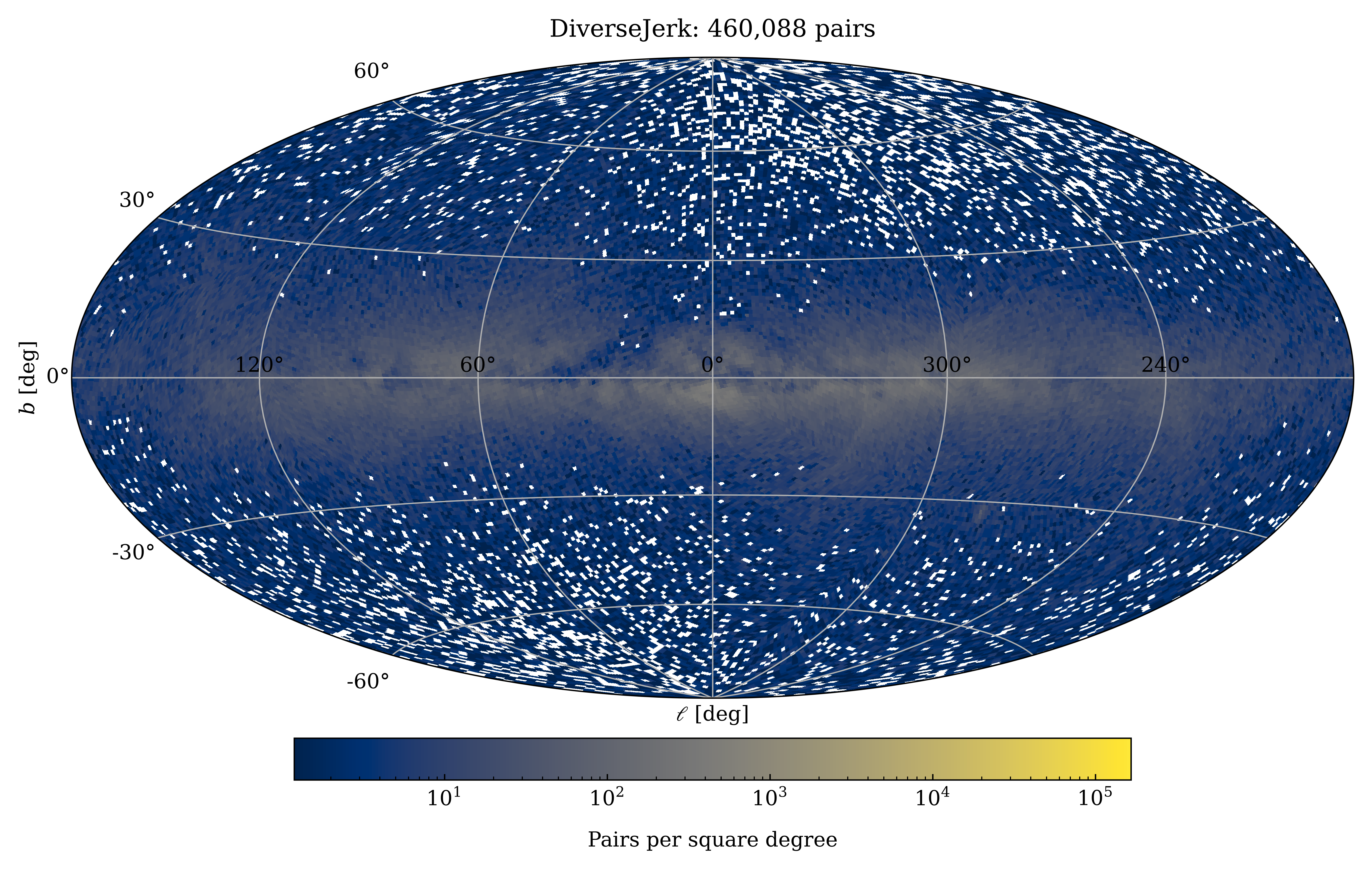}
    \caption[]{Sky density (HEALpix) of the resolved pairs in Galactic coordinates, for \fx, \linear, \ac, \jk, \da, and \djk\ solutions (from left to right and top to bottom), in Mollweide projection (grey: density in logarithmic scale; coloured markers are density-independent). The \fx\ distribution traces the Galactic disc and bulge, with prominent concentrations in the bulge and towards the Magellanic Clouds; the LMC spike is visible in the \fx, \ac, \da\ and \jk\ panels, and a globular-cluster-like population appears in the \da\ and \djk\ panels. The \linear, \da\ and \djk\ maps above the Galactic plane are, in contrast, markedly smoother than the \fx\ map.}
\label{fig:cu4nss_resolved_skymaps_model}
\end{figure*}

\begin{figure*}
\centering
\includegraphics[width=0.32\textwidth]{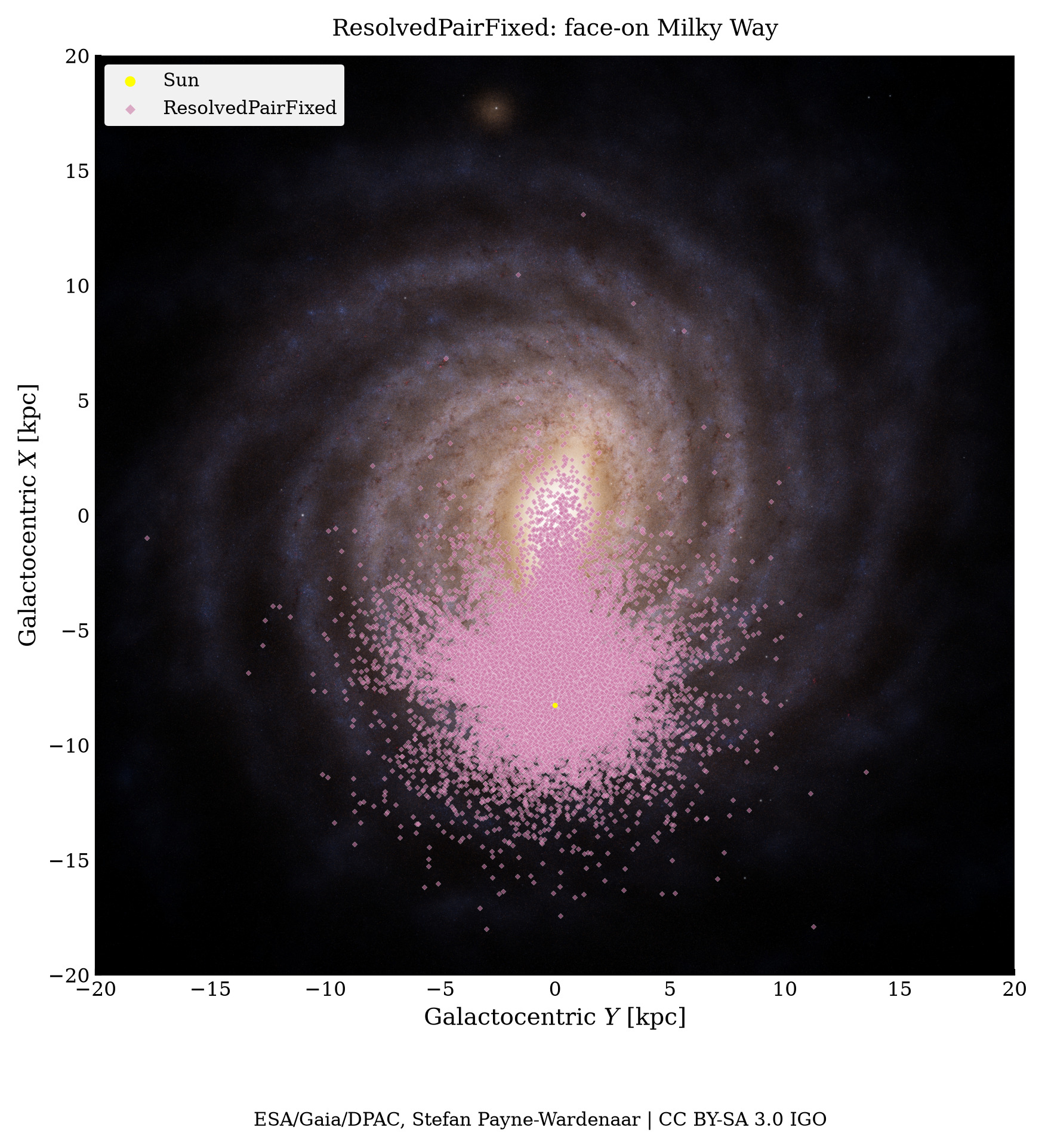}
\includegraphics[width=0.32\textwidth]{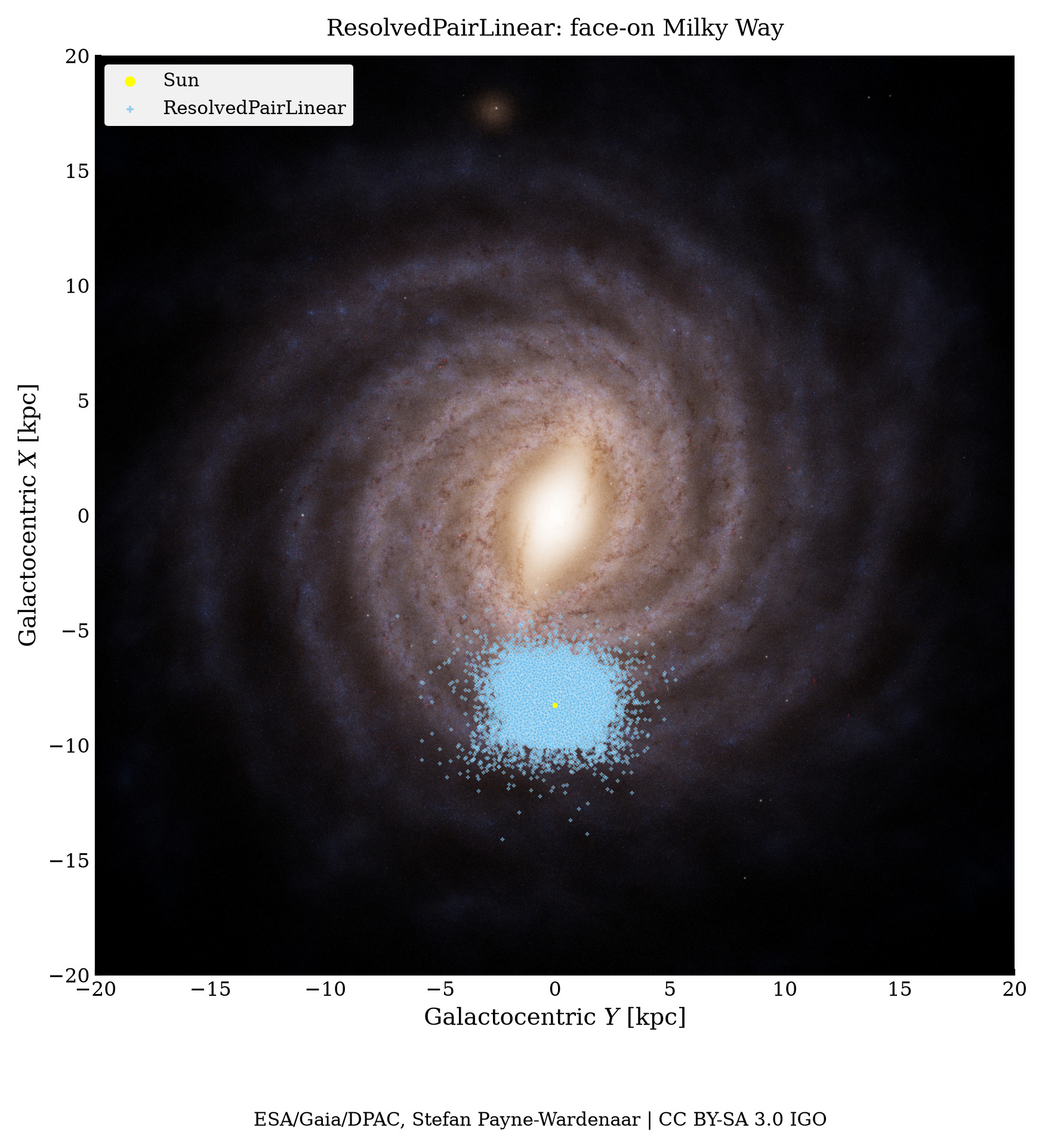}
\includegraphics[width=0.32\textwidth]{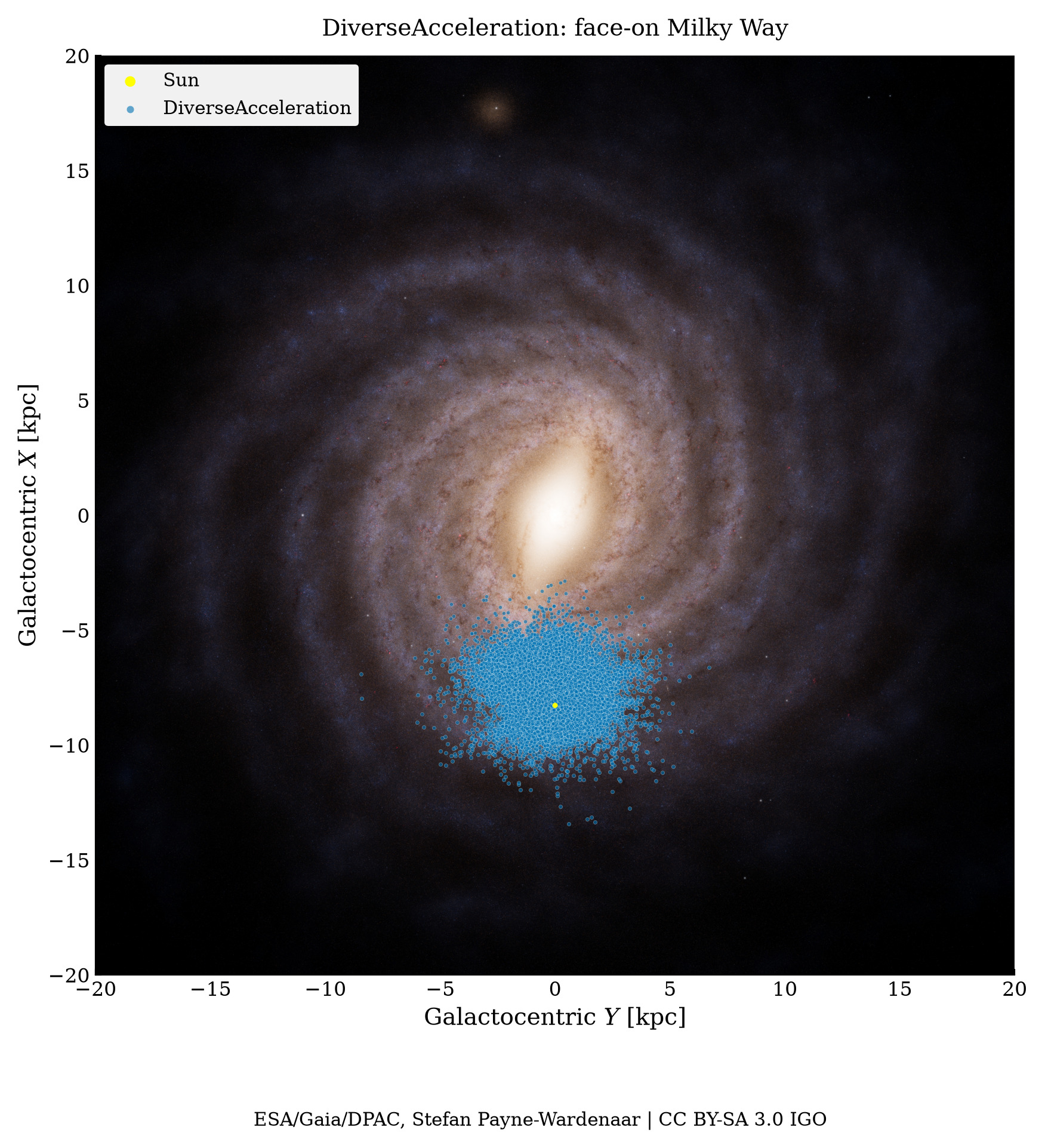}\\
\includegraphics[width=0.32\textwidth]{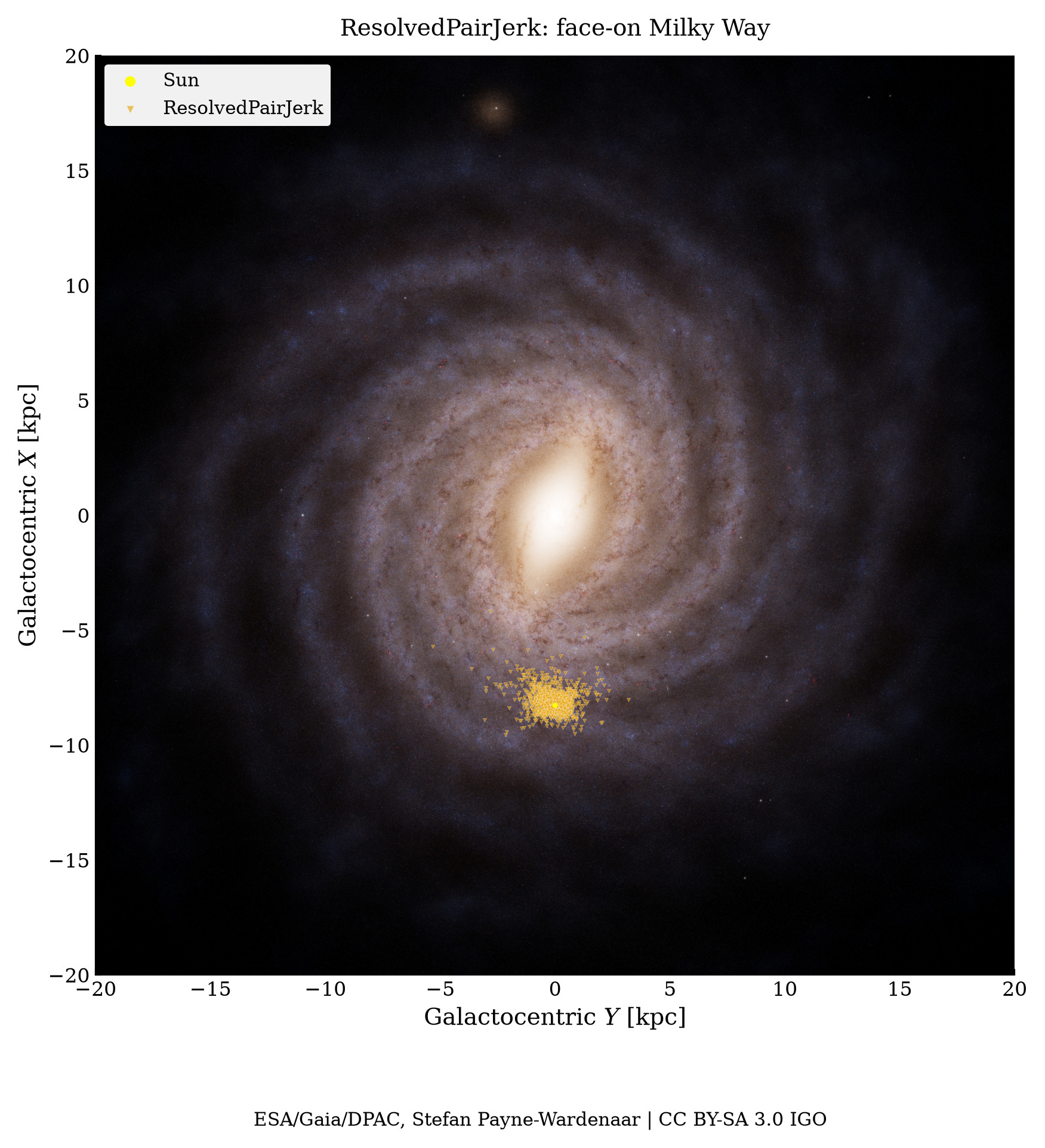}
\includegraphics[width=0.32\textwidth]{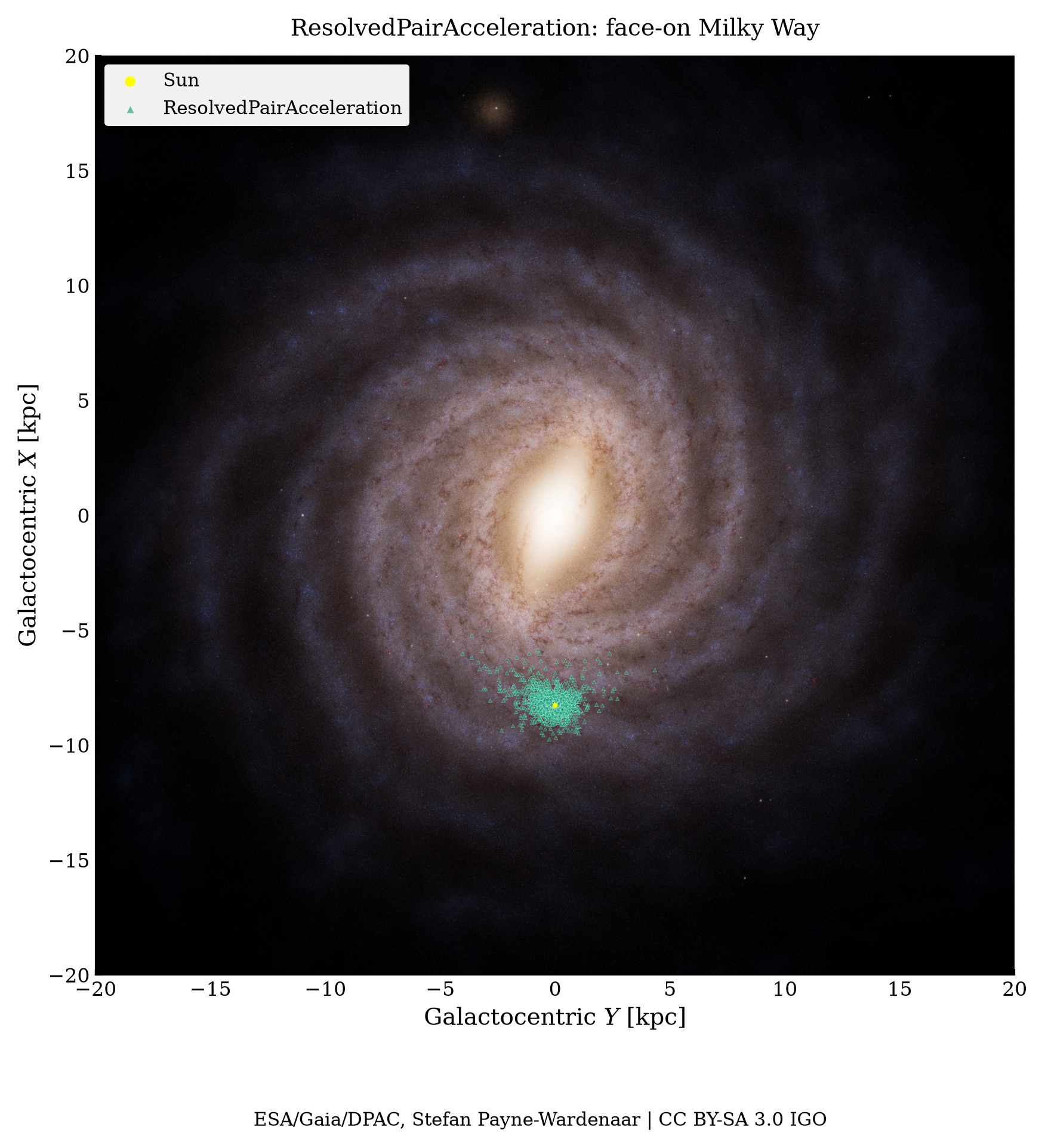}
\includegraphics[width=0.32\textwidth]{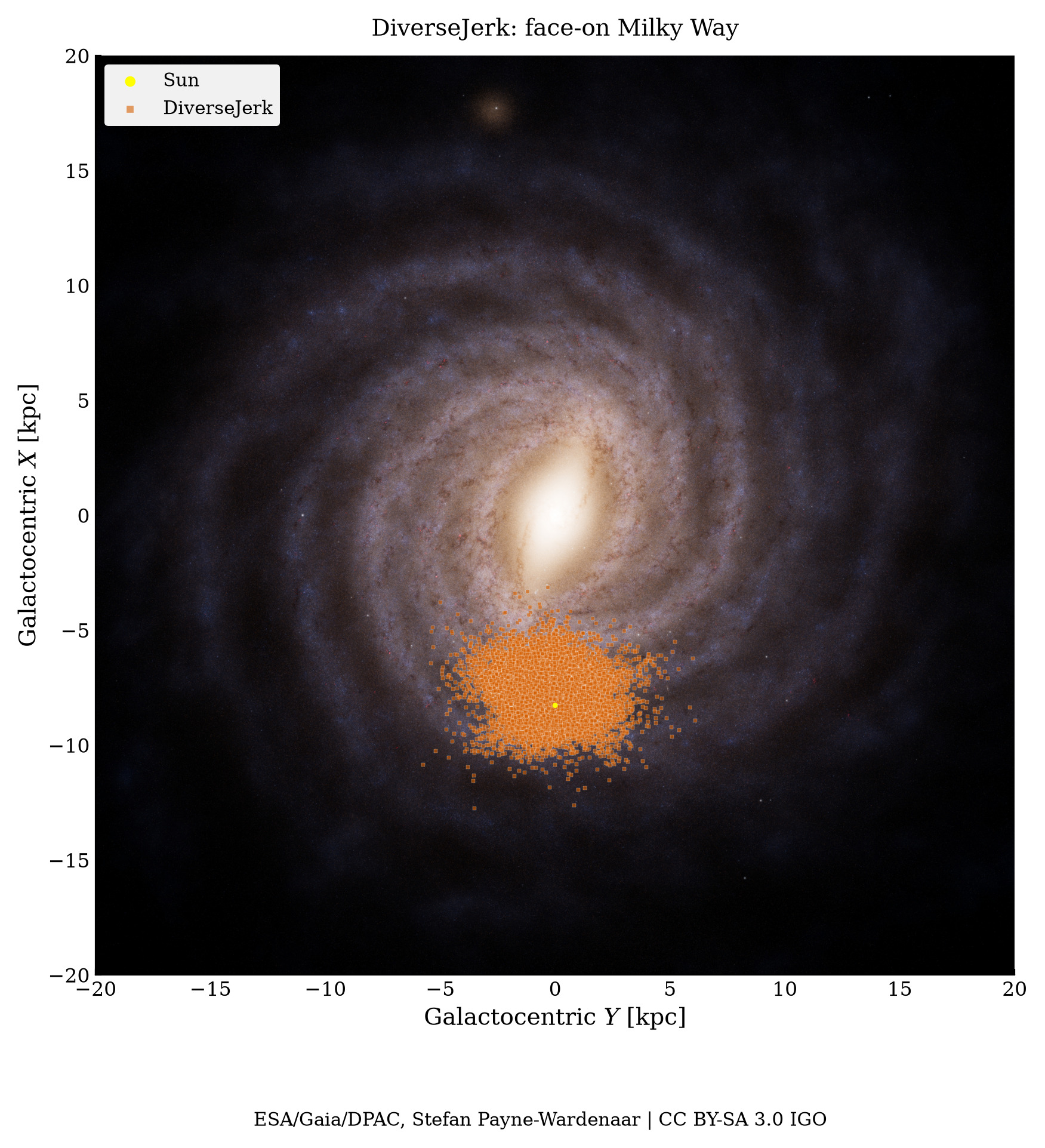}
    \caption[]{Location of the resolved pairs on the Galactic $(X,Y)$ plane (face-on view; representative subsample), for \fx, \linear, \da, \jk, \ac, and \djk\ pairs (from left to right and top to bottom). The Solar position is marked in yellow. All types concentrate within a few kpc of the Sun, as expected from the magnitude and parallax limits of the input selection; the reduced extent of the \ac, \da\ and \djk\ samples reflects their stricter parallax-significance requirement. Background image credit: ESA/Gaia/DPAC, S. Payne-Wardenaar (CC BY-SA 3.0 IGO).}
\label{fig:cu4nss_resolved_faceon_galaxy_model}
\end{figure*}

This appendix presents, for completeness, the sky densities (Fig.~\ref{fig:cu4nss_resolved_skymaps_model}) and the face-on Galactic distributions (Fig.~\ref{fig:cu4nss_resolved_faceon_galaxy_model}) of the resolved pairs, separately for each solution type. The corresponding combined distributions for the full post-processed sample are shown in Figs.~\ref{fig:cu4nss_resolved_skymaps_all} and \ref{fig:cu4nss_resolved_faceon_galaxy_all} of Sect.~\ref{sec:statistical_prop}.

\section{Full per-type parallax statistics}
\label{app:parallax_statistics}

Tables~\ref{tab:parallax_ratio} and \ref{tab:parallax_ratio_secondary} list, for every solution type, the median ratio of the pair parallax uncertainty to the single-star (AGIS) parallax uncertainty of the primary and secondary components, complementing the median bias differences of Table~\ref{tab:parallax_bias}. The numbers quoted in Sect.~\ref{sec:statistical_prop} are rounded from these tables.

\begin{table}[h]
\caption[]{Median ratio of the pair parallax uncertainty to the primary single-star (AGIS) parallax uncertainty, per solution type.\label{tab:parallax_ratio}}
\centering
\begin{tabular}{lrrr}
\hline\hline
\noalign{\smallskip}
Solution type & $n$ & Median ratio & $p_{16}$--$p_{84}$ \\
\noalign{\smallskip}
\hline
\noalign{\smallskip}
\da\ & 318\,361 & 1.34 & 1.03--2.12 \\
\djk\ & 364\,036 & 1.61 & 1.12--2.80 \\
\ac\ & 4\,439 & 1.53 & 1.02--3.05 \\
\fx\ & 19\,889\,785 & 1.25 & 0.96--1.94 \\
\jk\ & 1\,826 & 1.61 & 1.00--2.96 \\
\linear\ & 1\,805\,684 & 1.41 & 1.01--2.60 \\
\hline
\end{tabular}
\end{table}

\begin{table}[h]
\caption[]{Median ratio of the pair parallax uncertainty to the secondary single-star (AGIS) parallax uncertainty, per solution type.\label{tab:parallax_ratio_secondary}}
\centering
\begin{tabular}{lrrr}
\hline\hline
\noalign{\smallskip}
Solution type & $n$ & Median ratio & $p_{16}$--$p_{84}$ \\
\noalign{\smallskip}
\hline
\noalign{\smallskip}
\da\ & 459\,382 & 0.16 & 0.05--0.66 \\
\djk\ & 452\,717 & 0.23 & 0.06--0.74 \\
\ac\ & 4\,750 & 1.08 & 0.50--1.75 \\
\fx\ & 19\,901\,948 & 0.72 & 0.32--1.25 \\
\jk\ & 2\,006 & 0.69 & 0.24--1.33 \\
\linear\ & 1\,808\,323 & 0.85 & 0.40--1.49 \\
\hline
\end{tabular}
\end{table}

\section{Full derivation of the astrophysical selection criteria}
\label{sec:derivation_astrophysical_criteria}

This section presents the full derivation of the astrophysical criteria that complement the statistical criteria described in Sect.~11.4.4.2 of the \gdr{4} documentation \citep{2026gdr4.reptE..11A}.

\subsection{Orbital velocities}\label{sssec:cu4nss_resolved_physical_criteria}

It was shown in Sect.~11.4.4.3 of the \gdr{4} documentation that
the criterion applied to identify optical (and optical with acceleration) pairs by evaluating  whether the parallaxes for the two components are significantly different (note that there is no covariant term between parallaxes of \op\ pairs since their parallaxes were derived fully independently from each other): 
\begin{equation}
    \frac{|\varpi_1 - \varpi_2|}{(\sigma^2_{\varpi,1} + \sigma^2_{\varpi,2})^{1/2}} \ge 3
\label{equ:cu4nss_resolved_varpi_sig_criterion}
\end{equation}
is no longer efficient for distant pairs, because their parallaxes are too imprecise. In that case, the pair is classified as a \linear\ pair since the simpler model (\linear\ with 9 parameters) is preferred over the more complex model (\op\ with 10 parameters).  
These optical pairs then fall into the \linear-solutions bucket (because the \linear\ model has just one free parameter less than an \op\ model), resulting in a pollution of 
\linear\ solutions by these unrecognised \op\ solutions.

For this reason, it is important to use an astrophysical criterion to check the plausibility of \linear\ solutions. 
Identifying \op\ pairs wrongly classified as \linear\ solutions may be done using a threshold on the orbital velocity, which in turn relates to the system mass. 
The relative orbital velocity $v_{\rm orb}$ (in au~yr$^{-1}$) obeys the following relation:
\begin{equation}
\label{Eq:cu4nss_resolved_vorb}
v_{\rm orb} = 2 \pi \frac{a}{P}=2 \pi\left(\frac{M_1+M_2}{a}\right)^{1/2},
\end{equation}
where $a$ is the semi-major axis (in au), $P$ the orbital period (in yr), $(M_1+M_2)$ is the system mass (in M$_\odot$).   The relative orbital velocity (in km~s$^{-1}$) may be expressed as 
\begin{eqnarray}
\label{Eq:cu4nss_resolved_vorb_v2}
v_{\rm orb}   &= & \left(\left(\frac{(V_{r,1}-V_{r,2})}{\sin i}\right)^2\right. \nonumber\\ 
 && + \left. 
\frac{4.74^2}{\varpi^2\; \cos^2 i} \left[(\mu_{\alpha*_1}-\mu_{\alpha*_2})^2+ (\mu_{\delta_1}-\mu_{\delta_2})^2\right]\right)^{1/2}, 
\end{eqnarray}
where $i$ is the inclination of the orbital plane on the sky plane, or 
as lower bound for the orbital velocity when the radial velocities are not known:
\begin{equation}
\label{Eq:cu4nss_resolved_vorb_v3}    
v_{\rm orb} \geq \frac{\left[(\mu_{\alpha*_1}-\mu_{\alpha*_2})^2+ (\mu_{\delta_1}-\mu_{\delta_2})^2\right]^{1/2} }{ \varpi} \equiv \Delta \mu / \varpi,
\end{equation} with $v_{\rm orb}$ again in au~yr$^{-1}$. Similarly, $a \sim \rho / \varpi$, for $a$ in au, $\rho$ and $\varpi$ in mas. Equations~\ref{Eq:cu4nss_resolved_vorb} and \ref{Eq:cu4nss_resolved_vorb_v3} may then be rewritten as:
\begin{equation}
\label{Eq:cu4nss_resolved_vorb2}
\Delta \mu\le 2\pi \; (M_1+M_2)^{1/2} \; \frac{\varpi^{3/2}}{\rho^{1/2}},
\end{equation}
to avoid 
the bias caused by the division by a quantity (in this case, the small parallaxes of far-away pairs) with large uncertainties (i.e., when $\varpi/\sigma_\varpi < 3$).

\begin{figure}
\includegraphics[width=0.99\linewidth]{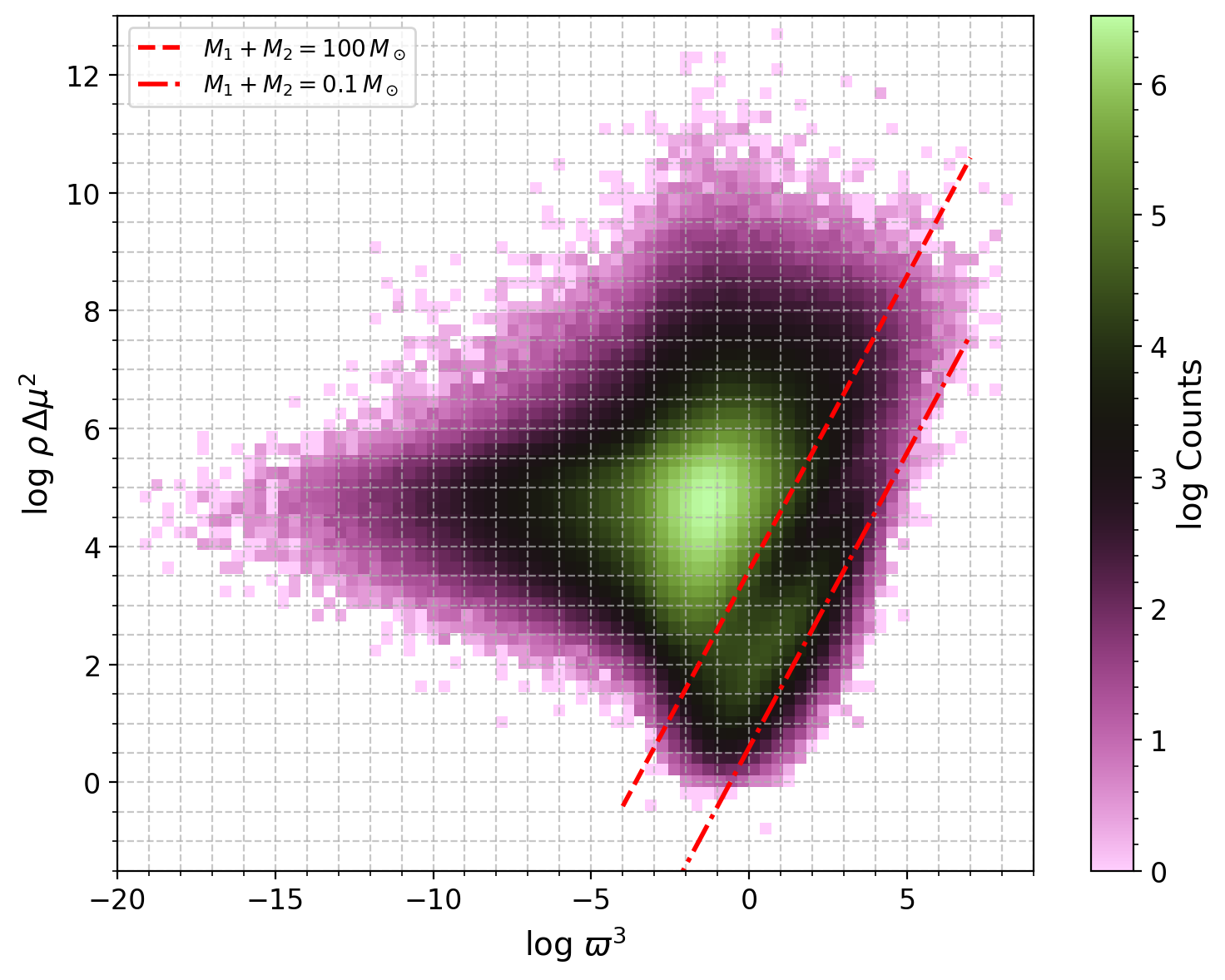}
\includegraphics[width=0.99\linewidth]{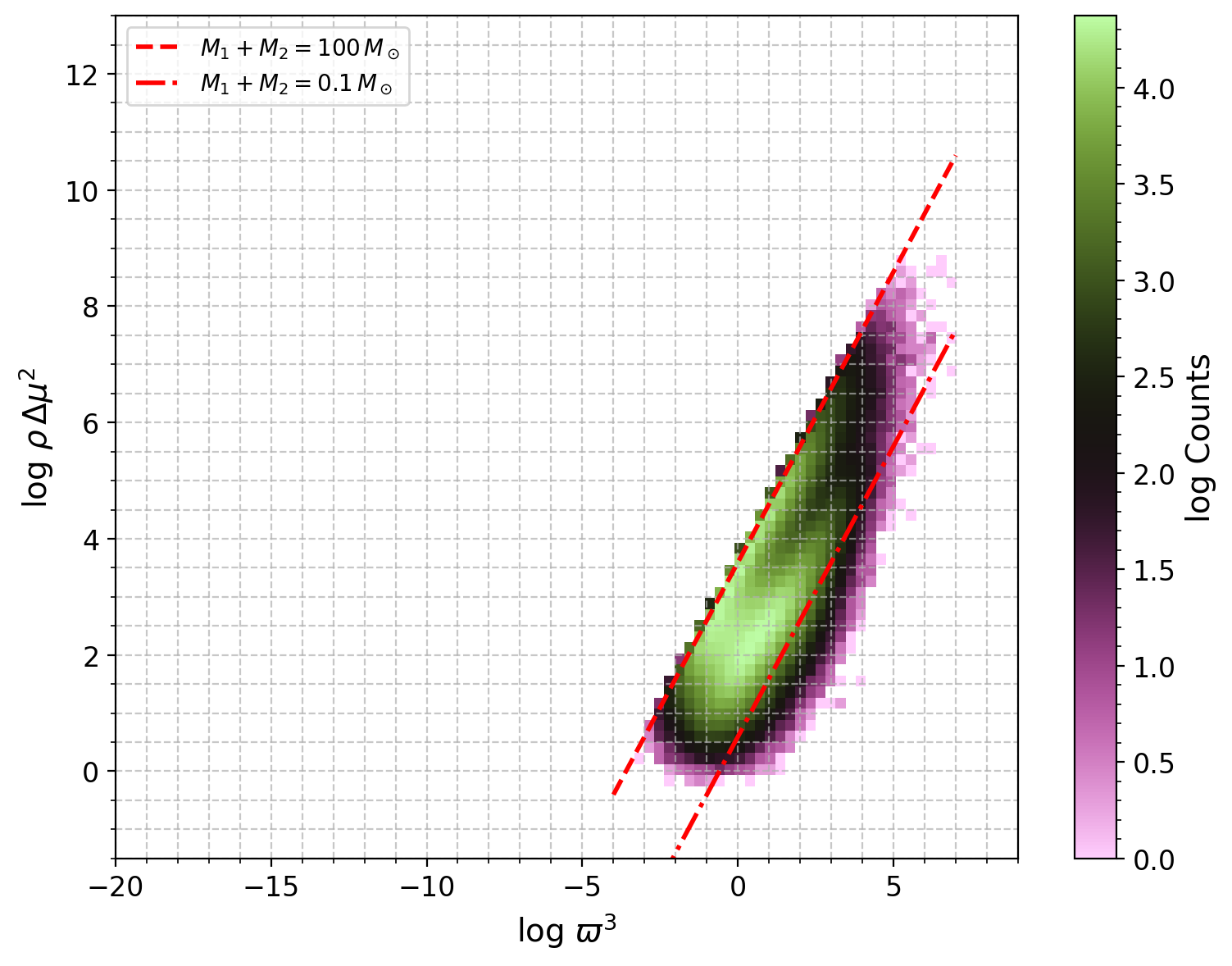}
\caption[]{
Distribution of \linear\ solutions in the bias-free plane before (top panel) and after (bottom panel) the post-processing cut rejecting pairs with estimated orbital velocities such that $M_1+M_2 > 100$~M$_\odot$.
\label{fig:cu4nss_resolved_post-proc_linear}
}
\end{figure}

Figure~\ref{fig:cu4nss_resolved_post-proc_linear} shows the application of Eq.~\ref{Eq:cu4nss_resolved_vorb2} to the sample of \linear\ pairs before (top panel) and after (bottom panel) the post-processing cut rejecting pairs with estimated orbital velocities such that $M_1+M_2 > 100$~M$_\odot$.
The top panel of Fig.~\ref{fig:cu4nss_resolved_post-proc_linear} shows that the rejected \linear\ pairs are obviously those with very small parallaxes, as expected. 

\begin{figure}
\includegraphics[width=0.95\linewidth]{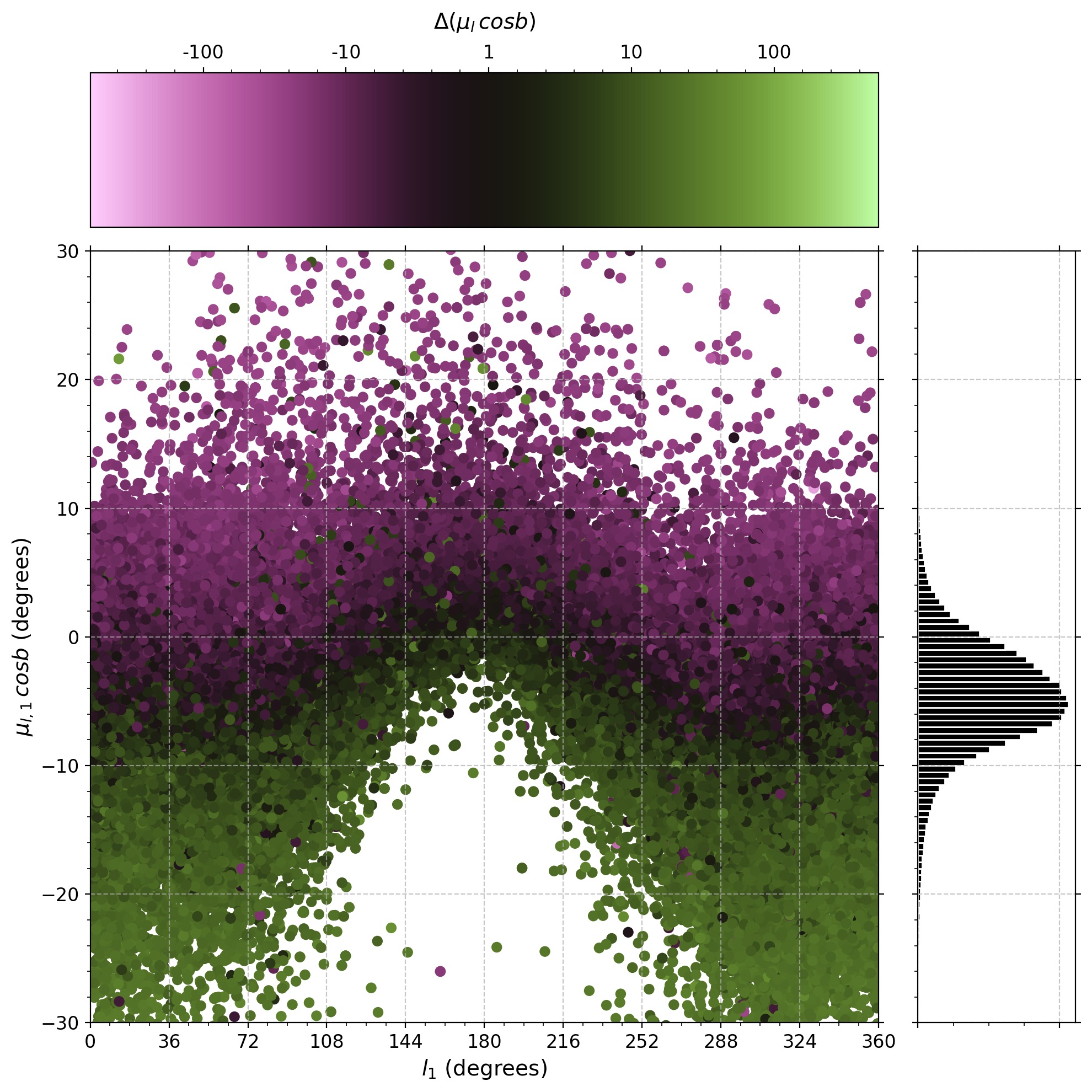}    
\caption[]{Evolution of the proper motion $\mu_{l,1}$ along the Galactic plane with Galactic longitude $l_1$, for the primary component of rejected \linear\ pairs.  
The colour codes the difference between the longitude proper-motion components of the two components, i.e., $(\mu_{l,1} \cos b_1 - \mu_{l,2} \cos b_2)$, as in Eq.~\protect\ref{Eq:cu4nss_resolved_vorb_v3}. 
\label{fig:galactic_proper_motion_line_of_sight}
}
\end{figure}

The large clump of stars filtered out, as seen in the top panel of Fig.~\ref{fig:cu4nss_resolved_post-proc_linear}, results from two possible causes. 
First, as written above in relation with  Eq.~\ref{equ:cu4nss_resolved_varpi_sig_criterion}, many of the distant \linear\ pairs are, in fact, misclassified \op\ pairs that were not classified as such whenever the significance of the difference in parallax between the two components no longer reaches the required 3$\sigma$ threshold. 

Second, in such situations where the two pair components are at different (unspecified) distances along the line of sight, two processes related to the kinematics of the Galaxy cause a dispersion of proper motions along any given line of sight. The first is the distance-dependent solar reflex motion (vanishing for very distant stars), and the second is related  to gravitational scattering heating old populations, as seen in the so-called `velocity ellipsoid'. The best illustration of the effect we are concerned with is provided by the wavy pattern characterising the evolution of the proper motion $\mu_l$ along the Galactic plane with Galactic longitude $l$: for B stars, see for instance Fig.~32 of \cite{Creevey2023}, and for G stars Fig.~9\footnote{available from https://www.cosmos.esa.int/documents/29201/8898486/\\GaiaDR3StoryProperMotion\_G\_star\_pml\_vs\_galon.png/eadcb93b-29ae-0837-125f-33119328060e} from the Gaia DR3 story 'Wavy proper motion patterns and the rotation of the Milky Way disk'\footnote{available at https://www.cosmos.esa.int/web/gaia/dr3-where-do-the-stars-go-or-come-from}. A \gdr{4} version of the same plot is presented in Fig.~\ref{fig:galactic_proper_motion_line_of_sight} for the primary component
of the rejected \linear\ pairs.
The important feature in the ($l, \mu_l \cos b$)  plot is the width of the wavy pattern at a given $l$, which increases when considering older populations. For instance, the standard dispersion is about 5~mas~yr$^{-1}$ for B stars and about 20~mas~yr$^{-1}$ for old G stars, as can be seen on the figures quoted above. If we now assume that the two components of a spurious \linear\ pair have their respective proper motions distributed with a scatter that may take any value between 5 and 20~mas~yr$^{-1}$ (Fig.~\ref{fig:galactic_proper_motion_line_of_sight}), it is possible to evaluate their location in the [$\log(\Delta\mu\;\rho^{1/2}), \log \varpi^{3/2}$] plane of Fig.~\ref{fig:cu4nss_resolved_post-proc_linear}. For instance, adopting $\varpi = 0.3$~mas (corresponding to the mode of the parallax distribution in Fig.~\ref{fig:cu4nss_resolved_post-proc_linear} for rejected \linear\ pairs, i.e., a distance of about 3~kpc yielding $\log \varpi^{3/2} = -0.78$), $\rho = 3000$~mas, and $\Delta\mu = 5$~mas~yr$^{-1}$ (B stars) or 20~mas~yr$^{-1}$ (old G stars), one finds $\log(\Delta\mu\;\rho^{1/2}) = 2.4$ or 3.1, respectively, when $\log \varpi^{3/2} = -0.78$. These values do indeed fall within the clump of (non-orbital) \linear\ solutions in Fig.~\ref{fig:cu4nss_resolved_post-proc_linear}, supporting the present hypothesis that the clump of rejected \linear\ pairs are in fact rather distant optical pairs misclassified as \linear\ with their differential $\Delta\mu$ resulting from the scatter of velocities along a given line-of-sight.

Finally, we stress that the presence 
of higher-multiplicity systems among \linear\ pairs can also disturb the rejection criterion based on the orbital velocity of the outer pair, as will be discussed in Sect.~\ref{sec:cu4nss_resolved_linear_with_inner_binary}

Among the pairs that were rejected by the above criteria, worth mentioning are the two ones involving \gaia BH3 \citep[Gaia DR4 4318465066420528000 denoted A;][]{Panuzzo2024}. The \gaia BH3 system indeed appears to have two distant companions: 4318465066420629376 (B with $G = 19.35$) at 3.2~arcsec and 4318465066420528640 (C with $G = 18.75$) at 3.8~arcsec. 
Before being filtered out, these two pairs ended up with \linear\ solutions and a parallax about half the `single-star' AGIS one for \gaia BH3 ($1.96\pm0.52$~mas; the supposedly physical pair AB has a parallax of $0.84\pm0.67$~mas whereas AC has a parallax of $0.83\pm0.54$~mas, close to the 6p single-star parallaxes of B and C, $0.72\pm0.52$~mas and $0.46\pm0.52$~mas, respectively, but far from the single-star parallax of A, $1.96\pm0.52$~mas). The rejection of the AB and AC pairs from the \rp{} Table seems thus fully justified.

\subsection{Orbital accelerations}
\label{ssec:cu4nss_resolved_Cardano}

In this section, 
 we show that the orbital acceleration in \ac\ and \da\ pairs (and similarly for \jk\ and \djk\ pairs) may also be used to filter out unphysical solutions. 
For \ac\ or \jk\ models, the situation is very similar to that described in Sect.~\ref{sssec:cu4nss_resolved_physical_criteria} in relation with orbital velocities and will be discussed first. For the \da\ and \djk\ solutions, the situation is a bit more complex and is developed next.

\subsubsection{\ac\ or \jk\ solutions}

For \ac\ or \jk\ solutions, the relation with the masses is straightforward, since one may write
\begin{equation}
\label{Eq:cu4nss_resolved_mass}
    g\; [{\rm au/yr^2}] = 4\,\pi^2 \frac{M_1+M_2}{r^2},
\end{equation}
where $g$ is the full spatial acceleration in the relative motion, which may be rewritten in terms of the on-sky projected modulus of the relative acceleration $\Delta \dot{\mu}$ 
\begin{equation}
    \frac{1}{4\pi^2}
    \left(\rho / \varpi\right)^2\;\frac{\Delta \dot{\mu}}{\varpi}\; [{\rm au^3/yr^2}] \le (M_1+M_2)\; [\rm M_\odot].
\label{eq:cu4nss_resolved_orbAccelMass}
\end{equation}
It must be noted that Eqs.~\ref{Eq:cu4nss_resolved_vorb2} and \ref{eq:cu4nss_resolved_orbAccelMass} are consistent with each other, since the (on-sky) centripetal relative acceleration $\Delta \dot{\mu}$ is related to the (on-sky) relative orbital velocity $\Delta \mu$ through the relation $\Delta \dot{\mu} = \Delta \mu^2/\rho$, where $\rho$ is the separation on the sky between the two resolved components. 
Similarly as for the orbital velocity, one may define the following mass proxy insensitive to the bias that would be caused by largely uncertain parallaxes:
\begin{equation}
    \frac{1}{(M_1+M_2) } \; [\rm M^{-1}_\odot] \le \frac{4\pi^2\;\varpi^3}
    {\rho^2\;\Delta \dot{\mu}}\; [{\rm yr^2/au^3}],
    \label{eq:cu4nss_resolved_var_orbAccelMass}
\end{equation}
where, as for the orbital velocity, the acceleration solution have been filtered on the acceleration significance so that there should not be any significant bias introduced by the acceleration term appearing at the denominator, as long as possibly small parallaxes remain at the numerator.

\subsubsection{\da\ or \djk\ solutions}

For \da\ pairs, 
computing the accelerating mass $M_{b}$ from an observed acceleration of course faces the difficulty that the accelerated visible mass $M_a$ needs to be known. Let us for the moment simply assume that this is the case, possibly from Table~\texttt{nss\_masses}. 

In what follows, $M_a$ should therefore be interpreted as the mass of the visible accelerated component of the \da\ pair (thus $M_{1a}$ or $M_{2a}$) whereas the mass of the invisible accelerating component is denoted $M_b$ in what follows, but in the context of resolved pairs \da, this mass is denoted as either $M_{1b}$ or $M_{2b}$.

For simplicity we furthermore \emph{restrict the calculation to circular orbits seen face-on}. Assuming a dark mass $M_{b}$ accelerating a bright primary companion with mass $M_a$, the instantaneous (spatial) centripetal acceleration will be 
$\dot v = \omega^2 a_a$, where $a_a$ is the radius of $M_a$'s orbit around the center of mass of the system, $\omega=2\pi/P$ is the angular velocity, and $P$ is the orbital period. The observable average acceleration over half an orbit, $\hat{\dot v}$, will be only $2/\pi$ times the instantaneous one. Thus 
\begin{equation}
\hat{\dot v} = (2/\pi) \dot v = 8\pi a_a/P^2
\label{equ:cu4nss_resolved_acceleration-linear}  
\end{equation}
gives the general relation between observable acceleration, orbital radius and orbital period. This can be inverted to give the orbital radius for any given period as function of the observable acceleration, viz.
\begin{equation}
a_a  = \hat{\dot v} P^2 /(8\pi).
\label{equ:cu4nss_resolved_a1-linear}  
\end{equation}
However, \gaia does not observe linear but angular accelerations, $|\dot\mu|$. 
Using solar-terrestrial units (i.e.~astronomical units -- au -- and years), the general relation between linear acceleration and angular acceleration is very simply $|\dot\mu| = \hat{\dot v}\, \varpi$ if the usual \gaia units (mas and mas/yr$^2$) are used for parallax $\varpi$ and angular acceleration $|\dot\mu|$.
This yields the angular analogue for the linear Eq.~\ref{equ:cu4nss_resolved_a1-linear}:
\begin{equation}
a_a= |\dot\mu| P^2/(8\pi)/\varpi,
\label{equ:cu4nss_resolved_a1-angular}  
\end{equation}
with $a_a$ expressed in au.

Again using solar-terrestrial units, the dynamical relation between the orbital radius $a_a$, the orbital period $P$ and the masses $M_a, M_b$ is given by Kepler's third law, 
\begin{equation}
    \label{equ:cu4nss_resolved_Kepler}
    (a_a+a_b)^3/P^2=(M_a+M_b),
\end{equation}
 in connection with the momentum conservation law, i.e., $M_a \; a_a=M_b\; a_b$. 
\begin{figure}
    \centering
\includegraphics[width=0.95\linewidth]{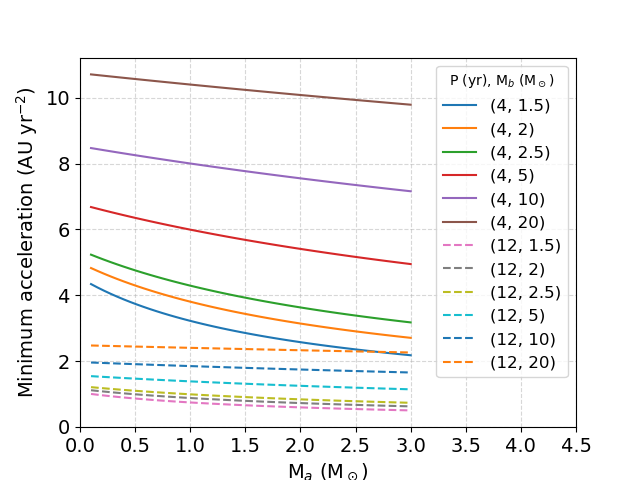}
    \caption{The minimum acceleration in au yr$^{-2}$ as a function of the primary and secondary masses as well as the orbital period, based on Eq.~\ref{equ:cu4nss_resolved_accel_au_yr}.
\label{fig:cu4nss_resolved_accel_au_yr2}
    }
\end{figure}

In the present context, Kepler's third law leads to a third-order equation for $M_b$ for any given $M_a$, $a_a$ and period or, equivalently, for any given observed acceleration and period. Specifically, and again in solar-terrestrial units, Kepler's third law yields
\begin{equation}
a_a=(M_a\; P^2)^{1/3}\frac{q}{(1+q)^{2/3}},
\label{equ:cu4nss_resolved_a1-case-3}  
\end{equation} 
where $q$ is the (unknown) ratio between $M_b$ and $M_a$. This expression -- an implicit third-order equation for $q$, i.e.~for $M_b = q\; M_a$ -- can be solved using Cardano's formula. Before doing so, we rewrite it for clarity and for ease of handling.
The same logic as before turns Eq.~\ref{equ:cu4nss_resolved_a1-case-3} into its angular equivalent, again a third-order implicit equation for $q$, namely
\begin{equation}
\frac{|\dot\mu|}{\varpi} = 8\pi\;  M_a^{1/3}\;\frac{q}{(1+q)^{2/3}}\;P^{-4/3}.
\label{equ:cu4nss_resolved_M2-case-3} 
\end{equation}
By re-inserting $M_b=q\;M_a$, Eq.~\ref{equ:cu4nss_resolved_M2-case-3} can be rewritten as
\begin{equation}
|\dot\mu| = 8\pi\,\varpi\; M_b\;(M_a+M_b)^{-2/3}P^{-4/3}
\label{equ:cu4nss_resolved_muDot-case-3-1}  
\end{equation}
which after introducing the abbreviations $K=8\pi\varpi P^{-4/3}$ and $z=\sqrt{1/M_b}$ can be turned into 
\begin{equation}
|\dot\mu|^{-3/2} = K^{-3/2}(M_a\; M_b^{-3/2}+M_b^{-1/2})=K^{-3/2}(M_a z^{3}+z),
\label{equ:cu4nss_resolved_muDot-case-3-2}  
\end{equation}
which after further introducing $C=|\dot\mu|^{-3/2}K^{3/2}$ and some rearranging turns into
\begin{equation}
f(z)=M_a z^3+z-C=0,
\label{equ:cu4nss_resolved_muDot-case-3-3}  
\end{equation} 
i.e., into the already mentioned third-order equation for $z=\sqrt{1/M_b}$, and thus for $M_b$ itself.
The solution of this equation, based on Cardano's formula\footnote{see 
{\tt https://en.wikipedia.org/wiki/Cubic\_equation}},
reads:
\begin{eqnarray}
z=&\left(\frac{C}{2M_a}+\sqrt{\left(\frac{C}{2M_a}\right)^2+\frac{1}{27M_a^3}}\right)^{1/3}\nonumber\\ & +
\left(\frac{C}{2M_a}-\sqrt{\left(\frac{C}{2M_a}\right)^2+\frac{1}{27M_a^3}}\right)^{1/3}.
\label{equ:cu4nss_resolved_Cardano}
\end{eqnarray}
In the given context, this solution always exists and is unique.
To fix the ideas, Eq.~\ref{equ:cu4nss_resolved_muDot-case-3-1} rewritten as
\begin{equation}
    \frac{|\dot\mu|}{\varpi}  = 8\pi\; M_b\;(M_a+M_b)^{-2/3}\;P^{-4/3}
\label{equ:cu4nss_resolved_accel_au_yr}
\end{equation}
yields $|\dot\mu| /\varpi \sim 0.6$, 1.4 or 1.8~au/yr$^2$ for $P = 12$~yr, $M_a = 1$~M$_\odot$, and $M_b =1, 5$ or 10~M$_\odot$, respectively, as illustrated on Fig.~\ref{fig:cu4nss_resolved_accel_au_yr2}.

\subsection{Limitations of the orbital-velocity criterion in the case of unresolved binary components}
\label{sec:cu4nss_resolved_linear_with_inner_binary}

The post-processing condition based on the orbital velocity (Eq.~\ref{Eq:cu4nss_resolved_vorb2}) may no longer be valid if the resolved pair includes a component member of an inner unresolved binary, causing an extra velocity component due to the inner binary and adding to the orbital velocity of the outer binary, possibly leading to the unduly rejection of the \linear\ pair.

\begin{figure}
    \centering
\includegraphics[width=0.5\textwidth]{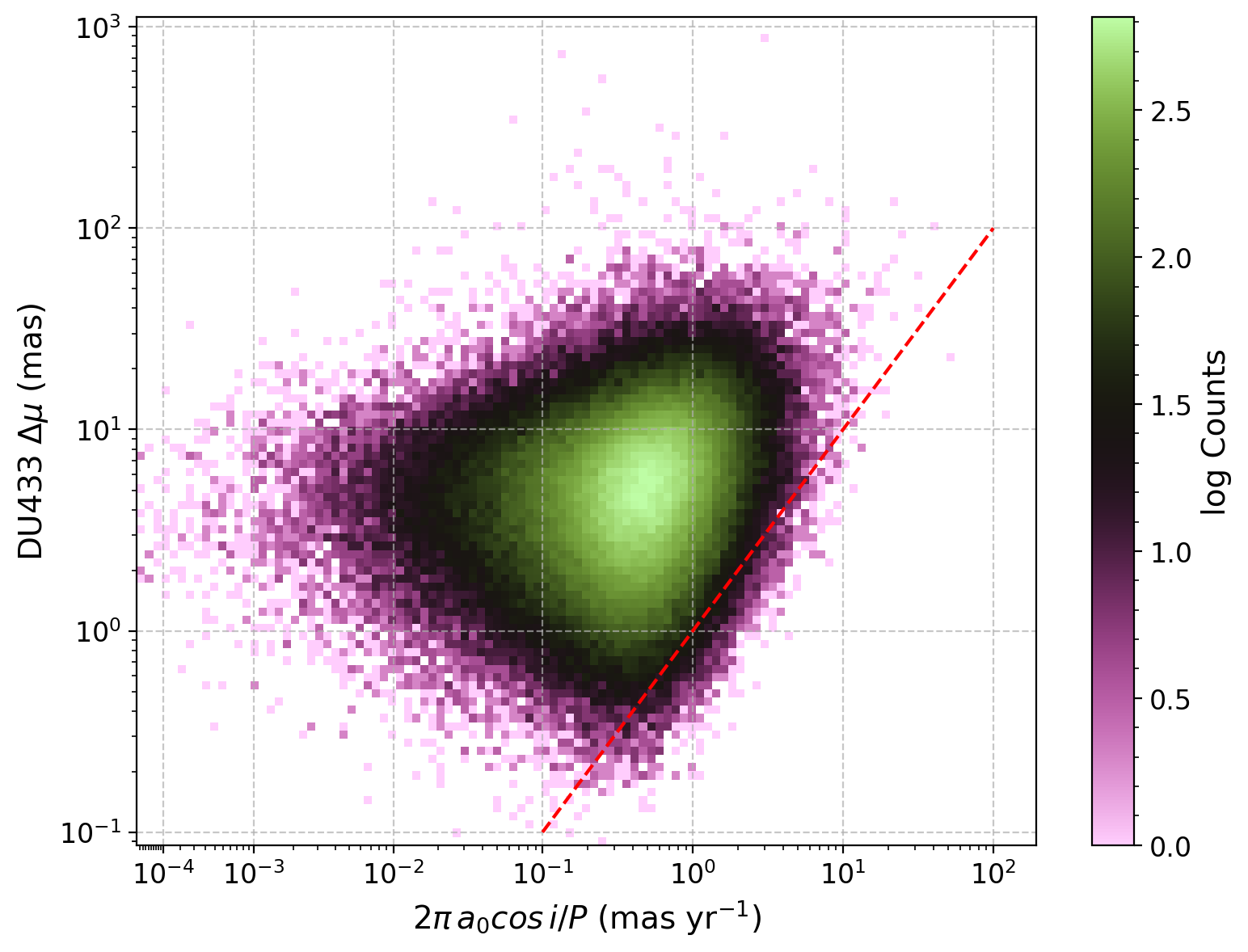}
\caption{Comparison between the sky-projected orbital velocity of the photocentre of the inner astrometric binary [$\mu_{\rm inner\; orb\; photocentre} = 2\pi\;a_0 \;\cos i/ P$, with parameters from the \tbo{} Table cross-matched with the rejected \linear\ pairs] with the $\Delta\mu$ estimate of the orbital velocity for the outer pair. The red dashed line is the 1:1 diagonal.}
    \label{fig:inner_vs_outer_orbital_velocities}
\end{figure}

To quantify the impact of the inner binary, it is necessary to further develop the equations set in Sect.~\ref{ssec:cu4nss_resolved_Cardano}. With the notations of that section, the orbital velocity of the visible component around its unresolved companion writes
\begin{equation}
\label{Eq:cu4nss_resolved_vorb_a}
v_{\rm inner\; orb} = 2 \pi \frac{a_a}{P},
\end{equation}
yielding $v_{\rm inner\; orb}$  in mas~yr$^{-1}$ (equivalent to $\mu_{a, \rm inner\; orb}$) if $a_a$ is expressed in mas, which may be re-expressed in terms of orbital period and masses:
\begin{equation}
\frac{|\mu_{a,\mathrm{inner\;orbit}}|}{\varpi} = 2\pi\;  \frac{M_b}{(M_a+M_b)^{2/3}}\;P^{-1/3},
\label{equ:cu4nss_resolved_vorb_case2} 
\end{equation}
with $P$ expressed in yr.
Clearly, for an inner binary with an orbital period on the order of the \gaia DR4 time span (about 5.5~yr), the orbital contribution to the proper motion will average to zero. The largest contribution is therefore expected when the orbital period is about twice the \gaia DR4 time span or 11~yr. Then $|\mu_{a,\mathrm{inner\; orbit}}|$ will be on the order of 0.14~mas~yr$^{-1}$, adopting as above $\varpi = 0.3$~mas and $M_a = 1$~M$_\odot$, $M_b = 0.2$~M$_\odot$. The contribution of such an unresolved inner astrometric binary to the outer pair orbital velocity $\Delta\mu\; \,\rho^{0.5}$ entering Eq.~\ref{Eq:cu4nss_resolved_vorb2} and Fig.~\ref{fig:cu4nss_resolved_post-proc_linear} is then at most 9.1~mas$^{3/2}$~yr$^{-1}$, considering the maximum possible separation $\rho$ of 4000~mas, or 0.96 in logarithmic scale. Given that for the adopted parallax value of 0.3~mas,  this logarithmic value is about the same as the contribution of a 12-yr-long inner orbit, this orbit may indeed just push this pair (in fact a triplet!) into the rejection area. A number of such interesting triplets (outer resolved pair plus inner astrometric binary) could 
thus have been rejected by the condition  (\ref{Eq:cu4nss_resolved_vorb2}) not being satisfied, but this situation is quite marginal, as confirmed by Fig.~\ref{fig:inner_vs_outer_orbital_velocities}. We stress that this conclusion weakens as the parallax increases since the inner velocity $|\mu_{a,\mathrm{inner\; orbit}}|$ increases as $\varpi$ whereas the relative orbital velocity of the outer pair varies as $\varpi^{1.5}$, in a steeper way thus. This is illustrated in Fig.~\ref{fig:inner_vs_outer_orbital_velocities}. In other words, there is no causal connection between the rejection of \linear\ resolved pairs at post-processing and the presence of an inner astrometric binary.

Quantitatively, among the $\sim110\, 10^6$ rejected \linear\ solutions, there are 217\,409 pair components flagged as orbital astrometric solutions, 16\,353 OrbitalPoorlyConstrained, and 9\,899 AstroSpectroSB1. Among them, about 57~000 are duplicates, i.e., astrometric binaries collected twice because they are involved in more than one pair.

To conclude this discussion, we evaluate the associated orbital acceleration $|\dot{\mu}_a|$ using Eq.~\ref{equ:cu4nss_resolved_accel_au_yr} (note that the numerical factor in this expression results from an averaging process as explained in Sect.~\ref{ssec:cu4nss_resolved_Cardano}): 
\begin{equation*}
    \frac{|\dot{\mu}_{a,\mathrm{inner\;orbit}}|}{\varpi}  = 8\pi\; \frac{M_b}{(M_a+M_b)^{2/3}}\;P^{-4/3},
\hspace{\fill}(\ref{equ:cu4nss_resolved_accel_au_yr})
\end{equation*}
resulting in an acceleration of 0.025~mas~yr$^{-2}$ adopting the same parameters as above. This value is small enough not to transform the \linear\ pair into a \da\ pair. 

Nevertheless a closer look at the rejected \linear\ pairs reveals that some fraction of them originated from the decision tree not retaining \ac\ or \jk\ solutions because of an insufficient parallax significance. This situation is further described in Sects.~\ref{sec:rejected_linear_pairs} and \ref{sect:misclassified_AC_JK}.

\section{Algorithm creating the input-pair list}
\label{sec:algo-desc}

\subsection{General concept}
\label{sec:algo-concept}
The naive approach for checking whether the angular separation criterion $\rho \le 4$~arcsec (with $\rho$ derived from Eq.~\ref{equ:cu4nss_resolved_Haversine}) is satisfied for all possible source pairs is an $O(N^2)$ operation that is too expensive for the $N \approx 1.2 \times 10^9$ sources of the input list.

Instead, a feasible approach can be obtained by noting that if the $N$ sources are ordered by declination, e.g. as $\delta_1 \le \delta_2 \le \dots \le \delta_i \le \dots \le \delta_N$, then all the neighbours (within $\rho_{\rm\max}$) of the $i$-th source, which has declination $\delta_i$, will be among the $n$ sources coming immediately after that source, having declinations $\delta_{i+1}, \delta_{i+2}, \dots, \delta_{i+n}$ with $i+n \le N$, where $n$ is the largest possible that satisfies $\delta_n-\delta_i < \rho_{\rm\max}$\footnote{The sources $i-1, i-2, \dots, i-n$ are also within $\rho_{\rm\max}$ or the $i$-th source, but they were considered when processing the $(i-n)$-th source.}. Equation~\ref{equ:cu4nss_resolved_Haversine} can then be applied between the $i$-th source and only these nearest $n$ sources in declination, in order to take into account the right ascension coordinates and determine whether $\rho < \rho_{\rm\max}$; and, if so, to add the pair formed by these two sources to the input list. On the other hand, sources with declinations after $\delta_{i+n}$ are \emph{guaranteed} to be more than $\rho_{\rm\max}$ away from the $i$-th source under consideration, and no further calculation is needed. In this way, only $n$ sources need be considered at a time (where, of course, $n$ varies with $i$), and the list of pairs can be constructed by scanning only once, in a sequential fashion, through the input list of single sources.

It is worth noting that this simple procedure does not work if the list of single sources is ordered by right ascension instead of declination. Indeed, as can also be seen from Eq.~\ref{equ:cu4nss_resolved_Haversine}, it is possible to have arbitrarily small separations for arbitrarily large $\Delta\alpha$ near the poles, a consequence of right ascension circles other than the equator not being great circles, unlike declination. Therefore, the simple criterion $\Delta\delta < \rho_{\rm\max}$ cannot be used with $\Delta\alpha$ ($\rho_{\rm\max}$ would have to be $\delta$-dependent). Incidentally, this is also why the small-angle approximation $\rho^2 \approx \Delta\delta^2 + (\cos\delta \, \Delta\alpha)^2$ fails near the poles, since it relies on $\Delta\alpha$ being small, which is not necessarily the case for small separations near the poles. This is why it is important to use the exact formula, i.e. Eq.~\ref{equ:cu4nss_resolved_Haversine}.

Another, practical reason why ordering by right ascension would degrade performance is that sources near the limiting values of this coordinate (i.e., near $0^\circ$ and $360^\circ$) can have small separations between them. Accounting for this fact would not only render the code more complex but might also degrade the efficiency of the memory-mapping approach described in the next section because pages from the beginning and the end of the memory-mapped file would need to be alternately mapped to memory, incurring the penalty of repeated I/O operations.
\subsection{Implementation of the algorithm}

The detailed procedure that was used is the following:

\begin{enumerate}

\item The input list was provided in the form of a CSV file, {\tt input.csv}, with columns:
    {\tt sourceId, $\alpha$, $\delta$, $G$-mag} \footnote{Additional columns were provided but only the ones required to describe the algorithm are listed here.}

\item The CSV file was sorted in order of increasing declination using the {\tt sort} command bundled in the GNU {\tt coreutils} package:
    
    {\tt \% sort -g -k 3,3 -t, input.csv > output.csv}

\item The resulting sorted CSV file,
{\tt output.csv}, 
was converted to binary format for more efficient access. This was accomplished by creating a memory-mapped file of the entire CSV file, which was represented as a single array. Besides improving I/O efficiency, memory-mapping the file simplifies programming by accessing it as an array rather than by calling I/O functions.

\item Finally, a programme written in C performs the pair-matching by following the procedure outlined in Sect.~\ref{sec:algo-concept}. The \texttt{sourceId}s of the detected pairs with separations $\rho < \rho_{\rm\max}$ were saved in a CSV file, following the convention that the brighter source is listed first.

\end{enumerate}

The C programme is CPU-bound and is quite easy to parallelise thanks to its sequential, read-only access to the memory-mapped file. However, the serial code executes overnight as it is, so it was not deemed necessary to parallelise it.

\section{Instrumental artifacts shaping the distribution of separation on the sky}
\label{sect:separation_instrumental_features}

This section describes the instrumental artifacts appearing 
on the separation distribution displayed in Fig.~\ref{fig:cu4nss_resolved_separation_flux}. 
They are directly related to the properties of the data acquisition windows, which depend on the star magnitude (see Sects.~1.1.3.13.2 and 3.3.7, Table~1.2 and Fig.~1.3 in \gdr{4} documentation, \citealt{2026gdr4.reptE...1D,2026dr4reptE...3C}):
\begin{itemize} 
\item[(i)] For $G_1 > 16$, stars have 1D AF2-9 windows of $12 \times 12$ pixels, i.e., 0.7" $\times$ 2.12". The DIPD\footnote{DIPD  stands for 'Detection and Image Parameter Determination'}/ClosePairs capability of IDU leads the game for small separations (because the transit for the secondary is strongly truncated, and thus, most probably not usable by astrometric pipelines).
DIPD can resolve quite well a secondary peak up to, approximately, one sample from the window edge -- which means barely $\sim300$~mas. This is the reason why a high detection efficiency is observed for pairs with a separation around 300~mas and with a primary magnitude in the range $16 < G \le 20$. 
From this `nearly-guaranteed capability', the pair density progressively decreases because the secondary transits which are
not `aligned' with the primary in the AL direction (i.e., those which have some separation -- on the order of the 3 or 4 pixels from the window centre in the AC direction) are less and less easily detectable as the separation of the pair increases. 
That allows to progressively reach (with fewer and fewer detected cases) up to $\sim 5\,\times\, 3$ pixels from the centre, i.e., corresponding to a separation of $(295^2 + 531^2)^{1/2} \sim 600$~mas. 
Then, around 700~mas, the barely-truncated (or not truncated at all) windows kick in. Starting from that point, the two 1D windows (for primary and secondary components) barely overlap (for two 1D windows
perfectly aligned along the AL direction).
Thus, the dip seen around $600 - 700$~mas is due to a `regime change': the secondary source is a bit too far for DIPD to resolve it, but still a bit too close to get a
non-truncated (or clean enough) window
(in cycle 5, allowing for a little bit of transit truncation might allow to fill this gap).

\item[(ii)] In the range $13 < G_1 \le 16$, the same situation prevails but for windows of size $18 \times 12$ pixels (1.06" $\times$ 2.12"). Thus, 
DIPD can work well up to ~470~mas, then progressively misses cases up to $\sim700-800$~mas, and at $\sim1$~arcsec or even a bit before\footnote{because with these larger windows the DIPD can still work well with a small truncation at the edge; with larger windows, the `core' is better
covered even with a small truncation.}, the non-truncated windows enter the game.
The reason why the dip at $\sim600-700$~mas (for the previous magnitude range $16 \le G_1 \le 20$) is not as prominent as the one seen here at $\sim800 - 850$~mas is, simply, the much higher number of sources in the $G>16$ regime 
than in the $13 < G_1 \le 16$ regime.
\item[(iii)] For $G_1 \le 13$, since 2D windows are used, there is no truncation (at least for the primary). However, there still seems to be some `dip' at similar
separations as in the $13 < G_1 \le 16$ regime. The cause of this is not elucidated (it is perhaps caused by some sort of filtering at some stage, e.g., of `double detections' or `yielding peaks', or to some DIPD/ClosePairs performance issues at separations $800 - 1000$~mas).
\end{itemize}

\section{Supplementary pairs with $G_1 < 7$ not included in the \gaia archive \rps{} }
\label{sec:appendix_missing_bright_pairs}
    
    The 273 pairs with $G_1<7$ are listed in Table~\ref{Tab:supplementary_pairs_G1_lt_7}, whereas Table~\rps{} in the \gaia archive lists the solutions (for the range $10 \le G \le 13$) that were modified by the use of the correct transit filter.

\begin{table}[h]
\caption[]{
\label{Tab:supplementary_pairs_G1_lt_7}
\gdr{4} \texttt{source\_id} for  supplementary pairs with $G_1 < 7$ not included in the \gaia archive \rps{}. 
}
\begin{tabular}{rrc}
\hline
\multicolumn{1}{c}{sid1} & \multicolumn{1}{c}{sid2} & \multicolumn{1}{c}{solution\_type}\\
\hline\\ 
12730974556890624 & 12730974556890496    & DA\\ 
49177620354353152 & 49177620355211008    & LN\\ 
61033001403579392 & 61033001403579264    & LN\\ 
83369717557815296 & 83369713262776960    & LN\\ 
146483849658128384 & 146483849658128256  & LN\\ 
218954825710238592 & 218954825710238464  & LN\\
300312157810876544 & 300312157810876160  & DJ\\ 
... & ...\\
\hline
\end{tabular}
\tablefoot{The full Table is available as on-line material.}

\end{table}

\section{Other resolved triples}
\begin{figure*}
\includegraphics[width=\textwidth]{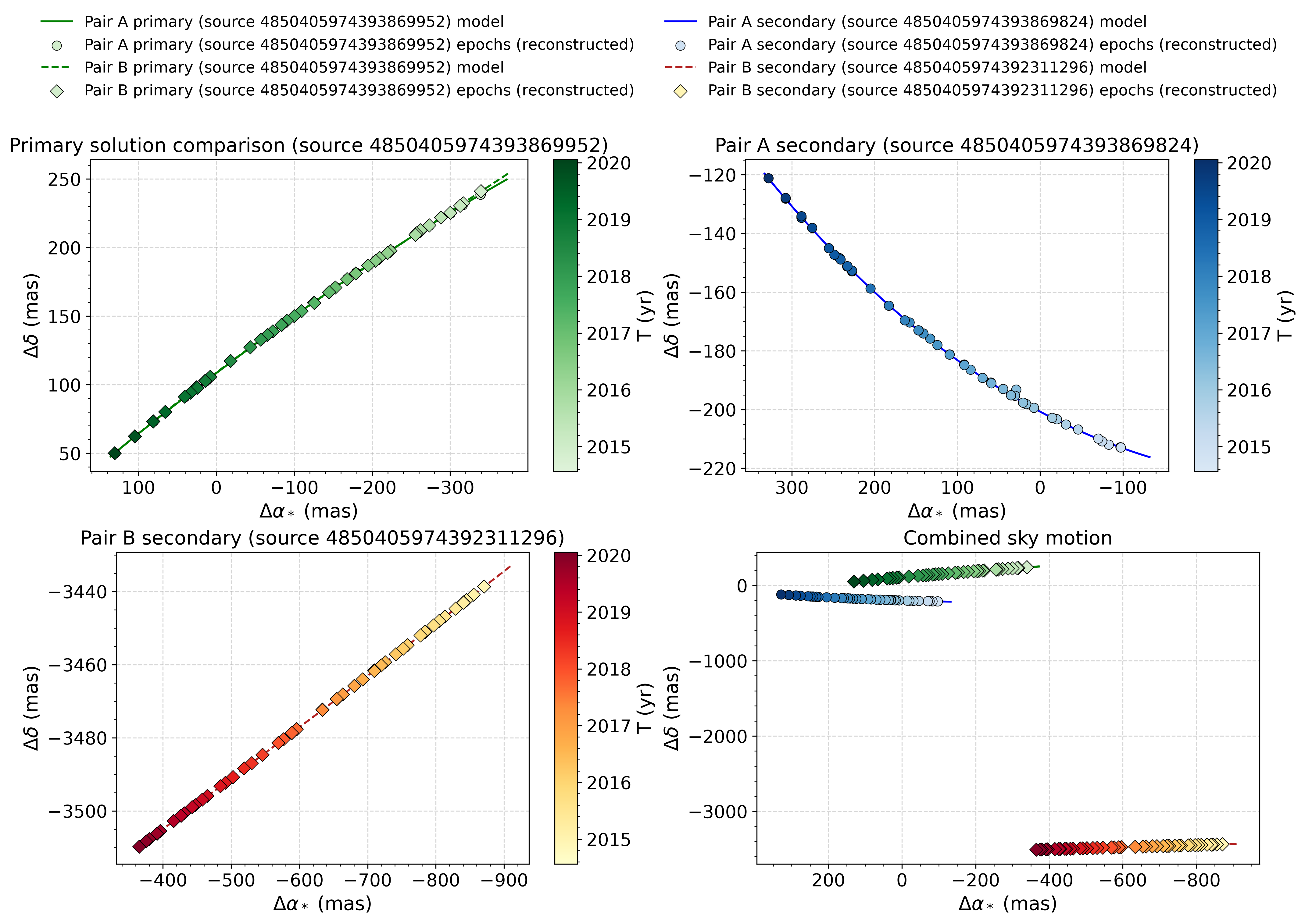}
\caption{The triple system HD\,20121, where all combinations of pairs provide consistent astrometric parameters, validating the triple nature of this system.}
\label{fig:triplet_4850405974393869952_4850405974393869824_4850405974392311296}
\end{figure*}

Figures \ref{fig:triplet_4850405974393869952_4850405974393869824_4850405974392311296} and \ref{fig:triplet_1748093367834925824_1748093372132422400_1748093440852292224} below present the (parallax-subtracted) sky motions for two triple systems mentioned in Sects.\,\ref{sect:spurious_accelerations} and \ref{ssec:resolved_triplets}. While all combinations of pairs within these triples are present in the data, only the comparison of two combinations (AB and AC) is shown below.

\begin{figure*}
\includegraphics[width=\textwidth]{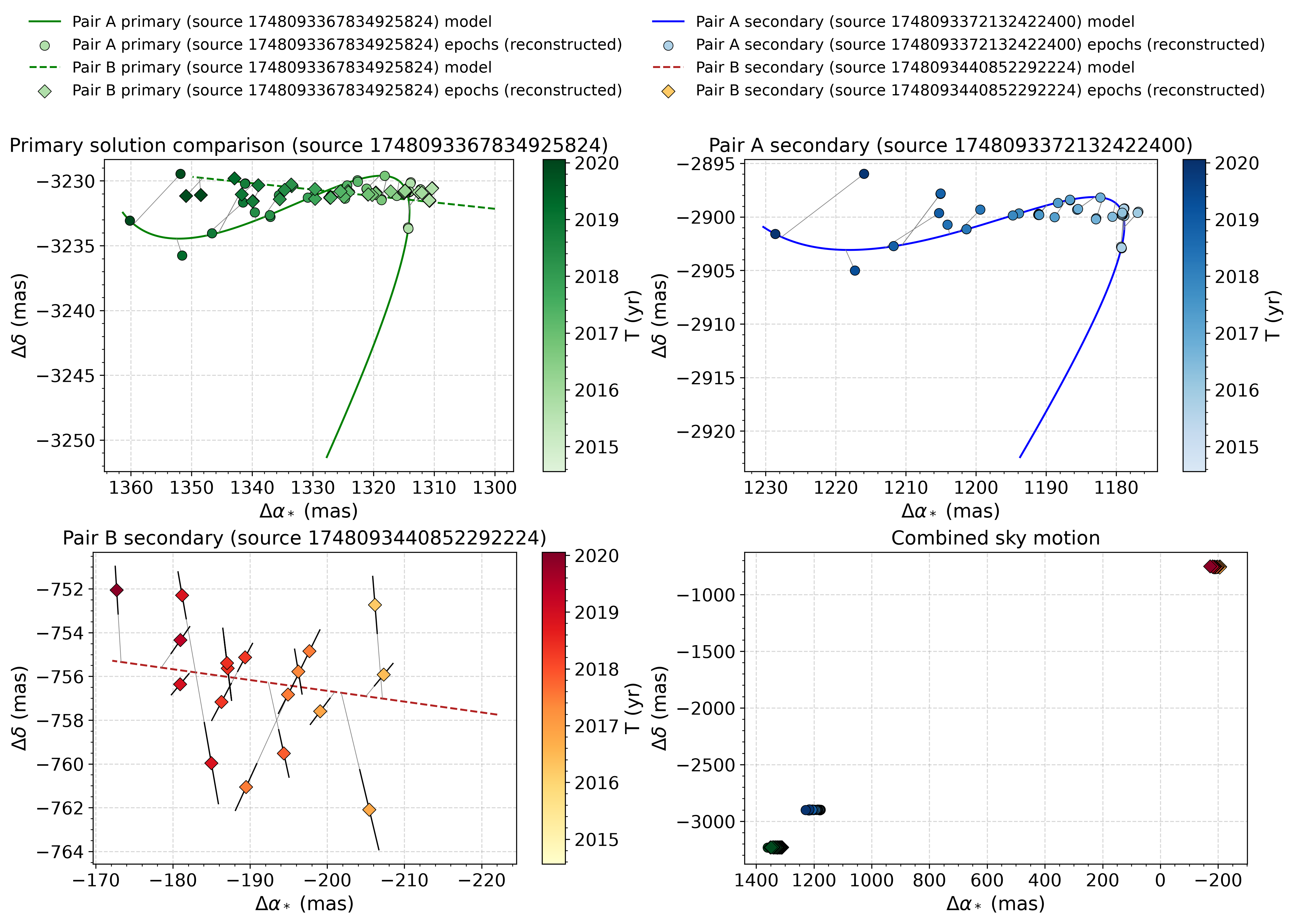}
\caption{Another triple candidate, highlighting a potential issue in the outlier selection and model classification, as the pairs are classified as \djk\ (AB) and \fx\ (AC).}
\label{fig:triplet_1748093367834925824_1748093372132422400_1748093440852292224}
\end{figure*}
\end{document}